\documentclass[10pt,aps,prd,superscriptaddress,nofootinbib,nobibnotes,longbibliography,floatfix, twocolumn]{revtex4-2}

\usepackage{bm}
\usepackage{mathtools,
amsmath,
amssymb,
amsfonts,
mathrsfs,
chngcntr,
multirow}

\let\cc\corresponds
\let\corresponds\relax
\usepackage{mathabx}
\let\corresponds\cc

\usepackage[utf8]{inputenc}
\usepackage[T1]{fontenc}
\usepackage[dvipsnames]{xcolor}
\usepackage[unicode]{hyperref}
\hypersetup{colorlinks=true, citecolor=MidnightBlue,
            linkcolor=MidnightBlue, urlcolor=MidnightBlue, linktocpage=true}
\usepackage[normalem]{ulem}
\usepackage{orcidlink}
\usepackage[capitalize]{cleveref}
\usepackage{float}
\usepackage{comment}

\usepackage{orcidlink}

\newcommand{\orcid}[1]{\href{https://orcid.org/#1}{\includegraphics[width=10pt]{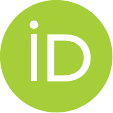}}}

\newcommand{\qm}[1]{``#1''}

\begin{document}

\title{Near-horizon instabilities in parametrized beyond-Teukolsky equations}

\author{Ciro De Simone \orcid{0009-0004-0610-1686}}
\email{ciro.desimone@unina.it}
\affiliation{Dipartimento di Fisica \qm{E. Pancini}, Universit\`a di Napoli \qm{Federico II}, Complesso Universitario di Monte Sant' Angelo, Via Cinthia Edificio 6, I-80126 Napoli, Italy}
\affiliation{Istituto Nazionale di Fisica Nucleare, Sezione di Napoli, Complesso Universitario di Monte Sant' Angelo, Via Cinthia Edificio 6, 80126 Napoli, Italy}
\affiliation{Institut f\"{u}r Theoretische Physik, Goethe Universit\"{a}t, Max-von-Laue-Str. 1, 60438 Frankfurt am Main, Germany}

\author{Sebastian H.\,V\"olkel \orcid{0000-0002-9432-7690}}
\email{sebastian.voelkel@uni-tuebingen.de}
\affiliation{Theoretical Astrophysics, IAAT, University of T\"ubingen, D-72076 T\"ubingen, Germany}

\author{Kostas D.\,Kokkotas \orcid{0000-0001-6048-2919}}
\email{kostas.kokkotas@uni-tuebingen.de}
\affiliation{Theoretical Astrophysics, IAAT, University of T\"ubingen, D-72076 T\"ubingen, Germany}

\author{Salvatore Capozziello \orcid{0000-0003-4886-2024}}
\email{capozziello@na.infn.it}
\affiliation{Dipartimento di Fisica \qm{E. Pancini}, Universit\`a di Napoli \qm{Federico II}, Complesso Universitario di Monte Sant' Angelo, Via Cinthia Edificio 6, I-80126 Napoli, Italy}
\affiliation{Istituto Nazionale di Fisica Nucleare, Sezione di Napoli, Complesso Universitario di Monte Sant' Angelo, Via Cinthia Edificio 6, 80126 Napoli, Italy}
\affiliation{Scuola Superiore Meridionale,  Via Mezzocannone 4, I-80134 Napoli, Italy}

\author{An\i l Zengino\u{g}lu \orcid{0000-0001-7896-6268}}
\email{anil@umd.edu}
\affiliation{Institute for Physical Science and Technology, University of Maryland, College Park, Maryland 20742, USA}

\begin{abstract}
We show that the parametrized beyond-Teukolsky framework can give rise to a novel class of near-horizon instabilities of tachyonic nature once its deviation parameters exceed a threshold. 
The unstable frequencies depend on the horizon angular frequency and surface gravity, the spin weight $s$ and azimuthal number $m$, and the horizon value of the deformed potential. They coalesce at the Kerr horizon-mode frequency when the deformation vanishes. $(2+1)$-dimensional scattering experiments with Gaussian wave packets exhibit growing signals, whose onset and growth rate depend on the magnitude of the deformation to the Teukolsky potential. We implement an exterior hyperboloidal layer for the modified Teukolsky equation and extract waveforms directly at future null infinity. In the frequency domain, we identify the unstable modes with three methods that are in remarkable agreement with the time-domain simulations, and we further motivate them with a modified Regge-Wheeler equation in the spherically symmetric case. We identify these frequencies as square-root branch points of the Green's function. For generic compact exterior data, the unstable branch contribution at future null infinity grows exponentially with a $u^{-3/2}$ prefactor, where $u$ is retarded time. Its amplitude can be computed explicitly from the initial data. At late times, the hyperboloidal waveform agrees with the branch integral to a relative difference below $10^{-5}$, and the power-law correction explains the slow convergence of the growth rates extracted from the simulations.
\end{abstract}

\maketitle

\section{Introduction}

The linear response of a black hole (BH) to perturbations is commonly decomposed into a prompt response, propagating close to the light cone~\cite{Leaver:1986gd,Andersson:1996cm}, the quasinormal mode (QNM) ringing~\cite{Vishveshwara:1970zz,Kokkotas:1999bd,Berti:2009kk}, associated with the photon sphere, and a late-time power-law tail~\cite{Price:1971fb,Gundlach:1993tp,Ching:1995tj}, set by the large-distance behavior of the perturbation potential. In the complex frequency plane, the QNMs and the tail correspond to the poles and to the branch cut at zero frequency of the Green's function~\cite{Leaver:1986gd,Andersson:1996cm}, while the frequency-domain description of the prompt response is still under active investigation~\cite{Su:2026fvj,DeAmicis:2026tus,Kuntz:2025gdq}.

Characterizing a BH from its perturbative response is the main objective of the BH spectroscopy program~\cite{Detweiler:1980gk,Dreyer:2003bv,Berti:2025hly,Destounis:2023ruj}. Since QNM frequencies of astrophysical BHs are determined by their intrinsic parameters mass and angular momentum, they constitute the ideal candidate to test the no-hair theorem~\cite{Carter:1971zc,Cardoso:2016ryw} and test potential deviations from general relativity (GR)~\cite{Berti:2015itd}. 

A systematic way to model such deviations is to deform the equations governing the perturbations. For rotating BHs, effective field theories (EFTs) of gravity lead to modified Teukolsky equations~\cite{Cano:2020cao,Hussain:2022ins,Li:2022pcy,Cano:2023tmv,Cano:2024ezp,Maenaut:2024oci}, which have motivated parametrized beyond-Teukolsky frameworks, where the deformation of the radial potential is expanded in a small set of coefficients~\cite{Cano:2024jkd}, and their implementation in the time domain~\cite{DeSimone:2026waz}. The interpretation of such deformations requires care, since the QNM spectrum is spectrally unstable: small modifications of the potential can strongly affect the overtones~\cite{Nollert:1996rf, Leung:1999iq,Barausse:2014tra,Jaramillo:2020tuu,Jaramillo:2020tuu,Cheung:2021bol,Cardoso:2024mrw}, even though time-domain waveforms remain stable over long times~\cite{Nollert:1996rf,Berti:2022xfj}.

Deformations of the perturbation potential can also lead to unstable, exponentially growing solutions. For instance, well-known instabilities are connected with massive fields~\cite{Zouros:1979iw,East:2023nsk,Brito:2013wya}, BH scalarization~\cite{Dima:2020yac,Silva:2017uqg,Doneva:2020nbb,Berti:2020kgk,Herdeiro:2020wei} and superradiance~\cite{Press:1972zz,Dolan:2012yt,East:2017ovw}. Similarly, for spherically symmetric BHs, it has been found that negative cavities in the perturbation potentials can also lead to instabilities~\cite{Lan:2025brn,Ma:2026eaf,Ma:2026qgw,Mai:2025mim,Konoplya:2008ix,Cuyubamba:2016cug}. Even though those solutions are not proper QNMs, they still contribute to the BH perturbative response.

If a BH linear response to perturbations does not admit exponentially growing modes, it is said to be mode stable~\cite{Chandrasekhar:1985kt}. This property can be proven by finding a suitable energy function that is positive definite and conserved over time~\cite{Chandrasekhar:1985kt}. In GR, Whiting proved mode stability for Kerr perturbations~\cite{Whiting:1988vc} governed by the Teukolsky equation~\cite{Teukolsky1972}. Beyond GR, mode stability can depend on the deformation of the potential~\cite{Konoplya:2008ix}.

In this paper, we show that deformations of the Teukolsky potential in the near-horizon region can make Kerr BHs unstable through a qualitatively different mechanism. We consider the parametrized beyond-Teukolsky equations of Ref.~\cite{Cano:2024jkd}. When the horizon value of the potential does not vanish, the near-horizon wavenumber acquires a constant shift, acting as a negative squared mass in the tortoise coordinate. This term induces a pair of square-root branch points of the Green's function, which are neither QNMs nor bound states. Moreover, their location depends only on the orbital velocity and surface gravity of the event horizon, the spin weight $s$ of the field and the horizon value of the deformed potential.

We first illustrate the mechanism with a modified Regge-Wheeler toy model. Here, the potential can exhibit either a negative cavity that extends up to the event horizon or a complex contribution to mimic the Teukolsky case. The toy model clearly shows that the unstable modes are connected to the depth of the negative potential region and provides a straightforward way of understanding the instabilities developed by the modified Teukolsky equation. We then study the modified Teukolsky equation~\cite{Cano:2024jkd} in the time and frequency domains. We evolve Gaussian wave packets~\cite{Vishveshwara:1970zz} in $(2+1)$-dimensions~\cite{Krivan:1997hc, DeSimone:2026waz} and extract the waveforms both at finite distance and, using an exterior hyperboloidal layer~\cite{Zenginoglu:2007jw,Zenginoglu:2010cq,Zenginoglu:2008uc,Bernuzzi:2011aj,Zenginoglu:2011zz,Harms:2013ib,Harms:2014dqa,PanossoMacedo:2019npm}, at future null infinity. 

The growing signals have an onset and growth rate controlled by the horizon value of the deformation, and their frequencies agree with the branch points obtained from the near-horizon limit of the radial equation, or equivalently from a Frobenius analysis at the horizon. Using the Green's function, we show that for compactly supported initial data the branch-point contribution at null infinity grows exponentially with a $u^{-3/2}$ prefactor, with $u$ the retarded time. At late times, the hyperboloidal waveform agrees with this prediction to a relative difference below $10^{-5}$. Finally, we show that the instability persists when the deformation is switched off near the horizon. In this case, the branch cut is replaced by discrete unstable poles, analogous to the bound states discussed above, which approach the branch point as the deformed region extends toward the horizon. The robustness of the analysis is further tested by considering several values of angular momentum, spin of the field and deformations of the Teukolsky equation. 

These results have direct implications for parametrized beyond-Kerr models. The near-horizon branch points occur for a nonzero horizon limit of the deformed potential, which makes the modified Teukolsky equation singular at the future horizon in horizon-penetrating coordinates. The smooth tapers studied here support discrete unstable modes when they leave a sufficiently extended region of strong deformation in the tortoise coordinate. Away from extremality, the near-horizon branch instability has an order-unity threshold for real positive deformations with $s<0$. This threshold vanishes for $s=0$. Moreover, the threshold depends on the field variable in which the deformation is introduced. Stability therefore constrains the near-horizon behavior of the deformation in parametrized models, beyond the requirement of small QNM shifts.

The rest of this work is organized as follows. In Sec.~\ref{Sec: II}, we introduce the toy model based on a modified Regge-Wheeler equation. In Sec.~\ref{Sec: III}, we present the modified Teukolsky equation in the frequency and time domains, together with the simulations at finite distance and at future null infinity. In Sec.~\ref{Sec: IV}, we derive the near-horizon branch points, characterize their contribution to the Green's function and to the late-time signal, and study deformations that vanish near the horizon. We draw our conclusions in Sec.~\ref{Conclusions}. In Appendix~\ref{AppendixA}, we relate the near-horizon frequencies of the metric and curvature formalisms; in Appendix~\ref{AppendixB}, we discuss the convergence of the growth rates extracted from the simulations; and in Appendix~\ref{AppendixC}, we show snapshots of the field evolution. We adopt units $G=c=1$ and $M=0.5$ unless stated otherwise.

\section{Toy model}
\label{Sec: II}

In order to investigate the properties of the unstable modes, let us first consider a simplified problem based on a modified Regge-Wheeler (RW) equation~\cite{Regge:1957td}. This provides a variety of advantages over the Teukolsky case: the time domain problem is much simpler than the rotating case due to spherical symmetry. The equation evolves metric perturbations with a frequency-independent potential.

\subsection{Global shift}

For the purposes of our discussion, it suffices to consider the following modified RW equation:
    \begin{equation}
            \frac{d^2\Psi}{dr_*^2}+\left[\omega^2-V_{\rm gl}(r)\right]\,\Psi=0\,,
    \end{equation}
where the tortoise coordinate is defined as in the Schwarzschild case $dr/dr_*=1-2M/r$ and the potential is given by
\begin{equation}\label{Toymodel2}
    V_{\rm gl}(r)=V_{\rm RW}(r)-h\,,
\end{equation}
where $h>0$ is an arbitrarily small positive constant and the RW potential is given by 
    \begin{equation}
        V_{\rm RW}(r)=\left(1-\frac{2M}{r}\right)\left[\frac{\ell(\ell+1)}{r^2}+\frac{2M(1-s^2)}{r^3}\right]\,,
    \end{equation}
for a given multipole $\ell$ and spin $s$ of the perturbing field. Since the RW potential in the tortoise coordinate representation is positive definite and approaches zero at large distance and near the horizon, $V_{\rm gl}$ will always exhibit a negative region in the same limits.

The crucial feature of this toy model is that the perturbation equation can be cast as a generalized spheroidal wave equation as in the Regge-Wheeler case~\cite{Leaver:1986gd} by a suitable frequency redefinition. In units $2M=1$, this gives
    \begin{equation}
        r(r-1)\frac{\partial^2\Psi}{\partial r^2}+\frac{\partial\Psi_{}}{\partial r}-\left[\frac{r^3\bar p^2}{r-1}+\ell(\ell+1)-\frac{s^2-1}{r}\right]\Psi=0\,.
    \end{equation}
Here, $\bar p^2=p^2-h$, where $p=-i\omega$ is connected to the frequency $\omega$ of the RW equation. Notice also that, by introducing the $\bar p$ variable, the equation has now exactly the same form as the RW equation, with a potential that approaches zero near the horizon and at large distance. The solutions of this equation at large distance can be written from the analogy with the GR case~\cite{Leaver:1986gd}
    \begin{align}
        \Psi_{\pm\infty}=&(2i\bar{p})^{\pm \bar{p}}e^{\pm i\phi_\pm}(1-1/r)^{\bar{p}}\nonumber\\&\times\sum_{L=-\infty}^\infty b_L[G_{L+\nu}(\eta,\rho)\pm iF_{L+\nu}(\eta,\rho)]\,,
    \end{align}
where $G_{L+\nu}(\eta,\rho)$ and $F_{L+\nu}(\eta,\rho)$ are the Coulomb wavefunctions in terms of $\eta=-i\bar{p}$ and $\rho=i\bar{p}r$, with renormalized angular momentum $\nu$, normalization phases $\phi_\pm$, and expansion coefficients $b_L$. The Coulomb solution has a logarithmic branch point at $\bar p=0$, with a cut along the negative real $\bar p$ axis. For $h=0$, $\bar p=-i\omega$ on the retarded sheet and this cut lies along the negative imaginary $\omega$ axis. The map $\bar p=\sqrt{-\omega^2-h}$ also introduces square-root branch points at
    \begin{equation}\label{inst_toy}
        \omega=\pm i\sqrt{h}\,.
    \end{equation}
These square-root branch points occur even in the absence of a Coulomb tail. For $h>0$, the upper endpoint can give rise to a growing signal.

The modified RW equation has been solved numerically via the algorithm described in~\cite{Gundlach:1993tp} based on light-cone coordinates and also via a central in time and space finite difference scheme~\cite{Thomopoulos:2025}. In both cases, the initial data correspond to an ingoing Gaussian wave packet and the real part of the potential exhibits a negative region that extends up to the event horizon. The waveforms display an instability in all the cases where a negative region extends to the horizon. Moreover, those unstable modes are in very good agreement with the frequency scale fixed by Eq.~\eqref{inst_toy}. 

It turns out that the same instability scale can be derived from a simple argument, i.e., by taking the near-horizon limit of the perturbation potential
    \begin{equation}\label{NH_instability}
        \tilde\omega:\; \lim_{r_*\to-\infty}\left[\tilde\omega^2-V_{\rm gl}(r)\right]=0\,,
    \end{equation}
which leads to Eq.~\eqref{inst_toy}. In the original RW equation, this formula reduces to $\tilde\omega=0$, since the potential approaches zero near the horizon.

It is important to stress that the existence of unstable solutions for such modified potentials is not surprising in light of the existence of a negative region~\cite{Chandrasekhar:1985kt}. In particular, the mode stability of the Regge-Wheeler/Zerilli equation to external perturbations is supported by the positiveness of an energy integral. This is obtained by first multiplying the Regge-Wheeler (or Zerilli) equation by $\partial\Psi^*/{\partial t}$ and integrating by parts over the spatial domain
    \begin{equation}
        \int_{-\infty}^\infty\biggr(\frac{\partial\Psi^*}{\partial t}\frac{\partial^2\Psi}{\partial t^2}+\frac{\partial\Psi}{\partial r_*}\frac{\partial^2\Psi^*}{\partial t\,\partial r_*} +V_{\rm RW}(r)\Psi\frac{\partial\Psi^*}{\partial t}\biggr)dr_*=0
    \end{equation}
and then adding its complex conjugate, which leads to
    \begin{equation}\label{energy_integral}
        E_{\rm RW}=\int_{-\infty}^\infty\biggr(\biggr|\frac{\partial \Psi}{\partial t}\biggr|^2+\biggr|\frac{\partial \Psi}{\partial r_*}\biggr|^2+V_{\rm RW}(r)|\Psi|^2\biggr) dr_*=\rm const\,.
    \end{equation}
Since the Regge-Wheeler potential is positive over the entire tortoise coordinate domain, this integral sets a bound on the time-derivative of the field and thus removes functions that grow with time. As for the modified Regge-Wheeler equation, the negative region allows for a negative total energy and the existence of unbound solutions to the perturbation equation. While a similar integral can also be defined for the Teukolsky equation~\cite{Whiting:1988vc}, generalizing this result to the modified Teukolsky equation is significantly more challenging.

\subsection{Near-horizon shift}

\begin{figure*}[ht]
\includegraphics[width=\linewidth]{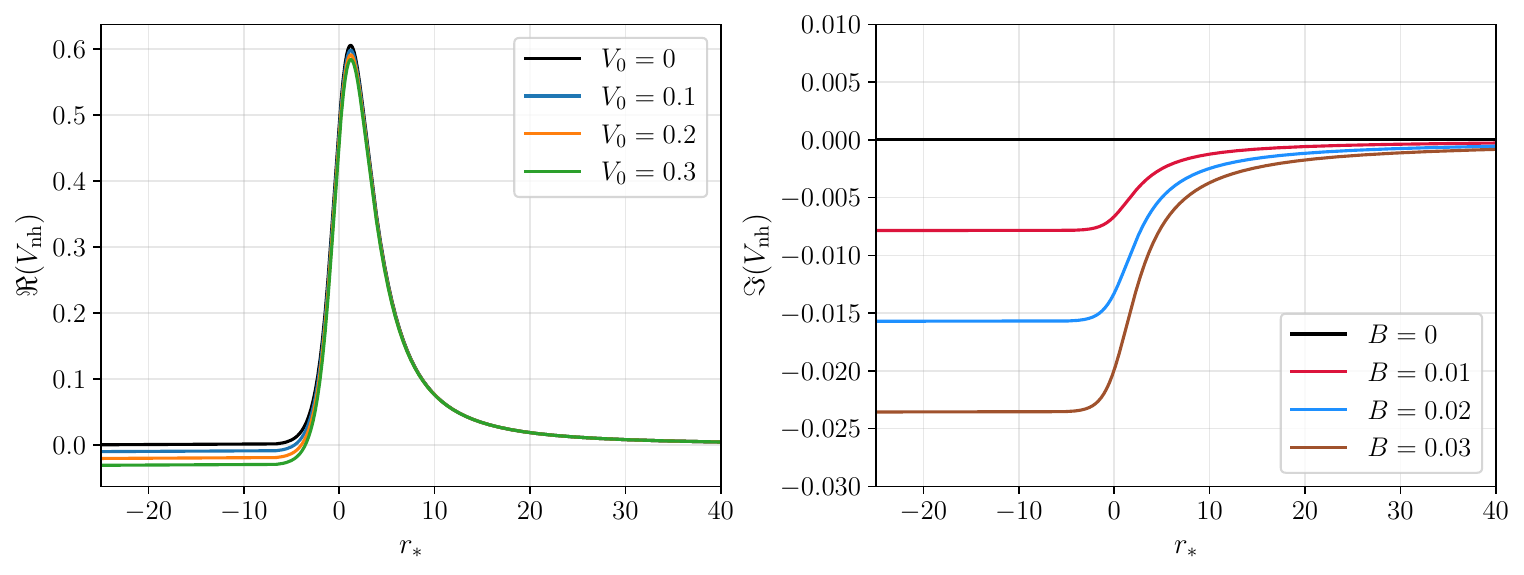}
\centering
\caption{Real and imaginary parts of the modified Regge--Wheeler potential for $2M=1$, $\ell=2$, $|s|=2$, $A=0.3$, and $C=5$. The left panel varies $V_0$ and the right panel varies $B$. The undeformed potential has $V_0=B=0$.}
\label{fig:Modified_RW}
\end{figure*}

Another type of toy model, more similar to the modified Teukolsky equation that will be studied later, can be obtained by adding a near-horizon deformation to the Regge-Wheeler equation
    \begin{align}\label{V_RW_mod}
        V_{\rm nh}(r)&=V_{\rm RW}(r)-\frac{V_0}{\cosh{[A(r+C)]}^2}\nonumber\\&+i B[\arctan(r)-\pi/2]\,,
    \end{align}
where the second term is a P\"oschl-Teller type of correction while the last term adds an imaginary contribution. The coefficients $V_0,A,C,B$ are real parameters used to fix the features of the modified potential. Figure~\ref{fig:Modified_RW} shows the resulting real and imaginary parts.

\begin{figure}[ht]
\includegraphics[width=\linewidth]{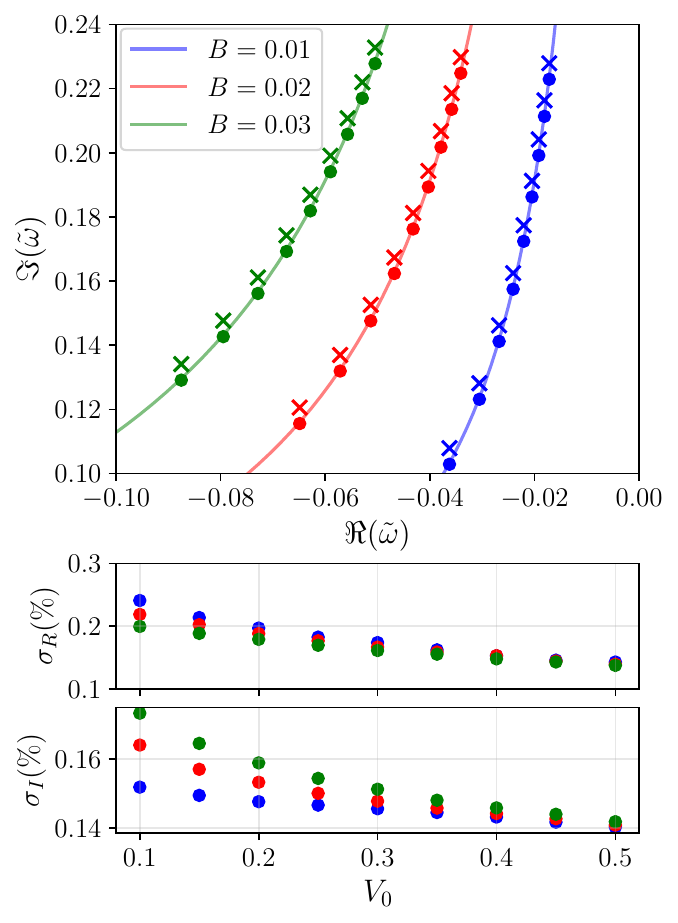}
\centering
\caption{Complex frequencies for $2M=1$, $\ell=2$, $|s|=2$, $A=0.3$, $C=5$, $V_0\in[0.1,0.5]$, and $B=0.01,0.02,0.03$. Dots are Prony estimates from fits ending at $t_f\simeq300$. Solid curves show $\tilde\omega-3i/(2t_f)$, with $\tilde\omega$ given by Eq.~\eqref{unstable_modes_RW}. Crosses add $3/(2t_f)$ to the fitted growth rates. The lower panels show the absolute relative differences between the corrected estimates and Eq.~\eqref{unstable_modes_RW}.}
\label{fig:Modes_Modified_RW}
\end{figure}

The choice of Eq.~\eqref{V_RW_mod} is motivated by the Teukolsky potential, since it is complex and the value at the horizon can change depending on the frequency of the perturbation and the angular momentum of the BH. With $2M=1$ and $r_+=1$, Eq.~\eqref{NH_instability} gives the root with $\Im\tilde\omega>0$ for $V_0,B>0$ 
    \begin{equation}\label{unstable_modes_RW}
        \tilde\omega=\frac{1}{2}i^{3/2}\sqrt{\pi B-4i V_0\,\textrm{sech}[A(1+C)]^2}\,.
    \end{equation}
The numerical frequencies in Fig.~\ref{fig:Modes_Modified_RW} come from evolutions of an ingoing Gaussian wave packet, followed by Prony fits~\cite{Berti:2007dg} ending at $t_f\simeq300$. Section~\ref{subsec:toy_solvable} gives the finite-time correction used in the comparison.

For small positive $V_0$, the time-domain signal initially shows QNM ringing. Increasing $V_0$ deepens the near-horizon depression, and the growing contribution overtakes the ringing earlier. The growing contribution is nonoscillatory for $B=0$ and oscillatory for $B\neq0$.

\subsection{Late-time law of a branch point}
\label{subsec:toy_solvable}

In order to gain further insights on the nature of the instabilities, let us notice that the frequency~\eqref{inst_toy} is the end point of a branch cut rather than a pole, so the growth it produces is not a pure exponential. The prefactor can be computed exactly in the limit in which the potential is a negative constant, $V=-\eta^2$, on a portion of the tortoise line, as in the near-horizon region of the global-shift model with $\eta^2=h$. In time domain the field then obeys
    \begin{equation}\label{toy_kg}
        \partial_t^2\chi=\partial_{r_*}^2\chi+\eta^2\chi\,,
    \end{equation}
a Klein-Gordon equation with negative squared mass. For initial data $\chi=0$, $\partial_t\chi=\delta_{\rm D}(r_*-r_*')$, the solution on the whole line is
    \begin{align}\label{G_line}
        G_{\rm line}&=\tfrac12\,\theta(t-|r_*-r_*'|)\,I_0\!\left(\eta\sqrt{t^2-(r_*-r_*')^2}\right)\nonumber\\
        &\simeq\frac{e^{\eta t}}{2\sqrt{2\pi\eta t}}e^{-\eta|r_*-r_*'|^2/(2t)}\,,
    \end{align}
where $I_0$ is the modified Bessel function~\cite{courant1962methods2}: an unbounded unstable medium grows as $e^{\eta t}t^{-1/2}$. The result changes if the unstable region is bounded on one side, as the near-horizon region is bounded by the potential barrier. Taking the negative region of the potential only at $r_*<0$, with boundary at $r_*=0$ where $\chi=0$, the method of images~\cite{Jackson:1998nia} gives $G_{\rm half}=G_{\rm line}(r_*-r_*')-G_{\rm line}(r_*+r_*')$. Substituting Eq.~\eqref{G_line}, the two leading terms cancel and
    \begin{equation}\label{G_half}
        G_{\rm half}\simeq\frac{r_*r_*'\,\eta^{1/2}}{\sqrt{2\pi}}\,\frac{e^{\eta t}}{t^{3/2}}\,.
    \end{equation}
In the global-shift model the constant $-h$ is reached at both ends of the tortoise line, and each end produces a branch point at $\omega=i\sqrt h$. At the far end the centrifugal term $\ell(\ell+1)/r_*^2$ suppresses the long-wavelength modes further and gives a $t^{-\ell-3/2}$ prefactor. The near-horizon contribution with its $t^{-3/2}$ prefactor dominates for $\ell\geq1$.

For the complex potential~\eqref{V_RW_mod}, we continue the half-line estimate~\eqref{G_half} with $\eta^2=-V_{\rm nh}(r_+)$ and $\Re\eta>0$. This gives the late-time model $t^{-3/2}e^{-i\tilde\omega t}$ with $\tilde\omega=i\eta$. The solid curves in Fig.~\ref{fig:Modes_Modified_RW} use its instantaneous frequency $\tilde\omega-3i/(2t)$ at $t=t_f$.

\section{Modified Teukolsky equation}
\label{Sec: III}

In this section, we outline the modified Teukolsky equation in frequency-~(Sec.~\ref{subsec: IIIA}) and time-domain~(Sec.~\ref{subsec: IIIB}) and provide some insights on the unstable solutions.

\subsection{Frequency domain}
\label{subsec: IIIA}

\begin{figure*}[ht]
    \centering
    \includegraphics[width=\linewidth]{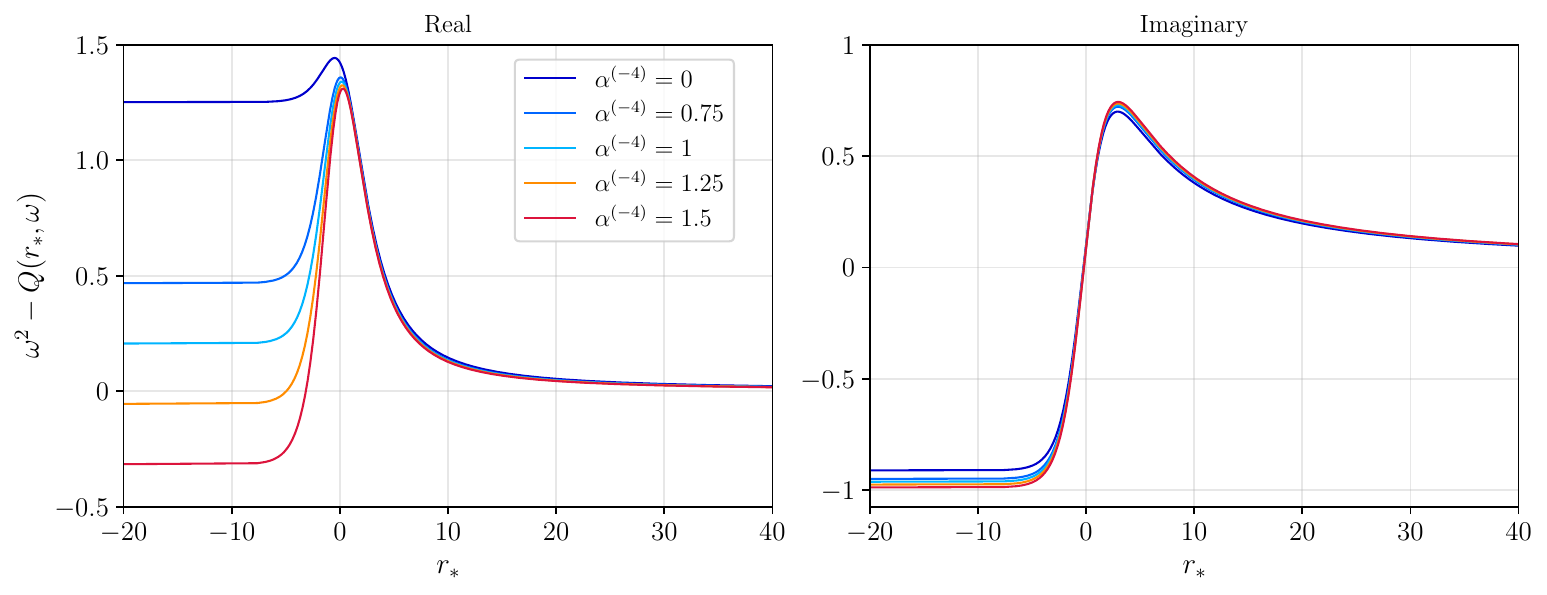}
    \caption{Real and imaginary parts of $\omega^2-Q$ for $M=0.5$, $a=0.25$, $\ell=m=2$, $s=-2$, and the indicated values of $\alpha^{(-4)}$. We evaluate $\omega$ using linear QNM estimates~\cite{Cano:2024jkd}. Equation~\eqref{omega_threshold} gives the branch instability threshold $\alpha^{(-4)}=0.75$.}
    \label{fig:potentials_instability}
\end{figure*}

The modified Teukolsky framework~\cite{Cano:2024jkd} is mainly motivated by EFT of gravity in the weak coupling approximation such as higher-derivative gravity~\cite{Cano:2024ezp}. In this limit, the Teukolsky equation retains its separability and the radial equation can be written as
    \begin{equation}\label{eq:Kerr_master_radial}
        \frac{1}{\Delta^sR(r)}\frac{d}{dr}\left[\Delta^{s+1}\frac{dR}{dr}\right]+V(r)+\delta V(r)=0\,,
    \end{equation}
where $\Delta=r^2-2Mr+a^2$, $V(r)$ is the standard complex and frequency-dependent Teukolsky potential 
\begin{equation}
    V(r) = 2is\frac{dK(r)}{dr}-\lambda_{\ell m}+\frac{1}{\Delta}\left(K(r)^2-isK(r)\frac{d\Delta}{dr}\right)\,,
\end{equation}
where
\begin{align}
    K(r)&=(r^2+a^2)\,\omega-am\,,\\
    \lambda_{\ell m} &= B_{\ell m}+a^2\omega^2-2am\omega\,,
\end{align}
are functions of the frequency $\omega$ and the separation constant $B_{\ell m}$. The deformation in the potential 
    \begin{equation}\label{potential_deformation}
        \delta V(r)=\frac{1}{\Delta}\sum_{k=-K}^{4}\alpha^{(k)}\left(\frac{r}{r_+}\right)^k\,,
    \end{equation}
depends on the outer horizon position $r_+=M+\sqrt{M^2-a^2}$, a positive integer $K$ and a set of coefficients $\alpha^{(k)}$ that can in principle be complex $\alpha^{(k)}=\alpha^{(k)}_R+i\alpha^{(k)}_I$. Since $\delta V(r)$ is dimensionless, $\alpha^{(k)}$ has dimensions of $[M]^2$. It can also be expressed as $\alpha^{(k)}=M^2\tilde\alpha^{(k)}$ in terms of the dimensionless coefficients $\tilde\alpha^{(k)}$ which, for theory-specific applications, must satisfy the condition $|\tilde\alpha^{(k)}|\ll1$. Notice that the angular part of the Teukolsky field is still governed by the spin-weighted spheroidal harmonic equation, even though the separation constant $B_{\ell m}$ is affected by the deformation parameter $\alpha^{(k)}$. Finally, the QNMs of the modified Teukolsky equation can be computed using Leaver's method~\cite{Leaver1985}, even at first order in the deformation parameter.

The modified Teukolsky equation can be written in terms of the tortoise coordinate 
\begin{equation}
    \frac{dr_*}{dr}=\frac{r^2+a^2}{\Delta}
\end{equation}
in the form~\cite{Tang:2025qaq}
\begin{equation}\label{ModTeu_tort}
    \frac{d^2Y}{d r_*^2}+\left[(V(r)+\delta V(r))\frac{\Delta}{(r^2+a^2)^2}-G^2-\frac{dG}{dr_*}\right]Y=0\,.
\end{equation}
with
\begin{align}
    Y&=\Delta^{s/2}(r^2+a^2)^{1/2}R(r),\label{YR_map}\\
    G&=\frac{s(r-M)}{r^2+a^2}+\frac{r\Delta}{(r^2+a^2)^2}\,.
\end{align}
The new potential
    \begin{equation}\label{Q_modified}
        Q(r,\omega)=(V+\delta V)\frac{\Delta}{(r^2+a^2)^2}-G^2-\frac{dG}{dr_*}
    \end{equation}
receives a correction proportional to $r^{k-4}$ at large $r$ from each coefficient $\alpha^{(k)}$. Thus $k=3$ modifies the $1/r$ term and $k=4$ adds a constant. We focus on $k\leq2$ and sample $k=-6,\ldots,2$ by choosing $K=6$ in Eq.~\eqref{potential_deformation}. 

Figure~\ref{fig:potentials_instability} shows $\omega^2-Q(r,\omega)$ evaluated at the linear QNM frequency estimates and the corresponding angular separation constants~\cite{Cano:2024jkd}. The angular term vanishes at the horizon, where the deformation enters the limiting potential linearly in $\alpha^{(k)}$ at fixed $\omega$ [Eq.~\eqref{Q_modified}].

The plotted real part of $\omega^2-Q$ can remain positive above threshold because the plot evaluates a complex, frequency-dependent potential at a QNM frequency estimate. In Sec.~\ref{subsec:instability_tortoise}, the threshold occurs when $\Im\tilde\omega_+=0$ for the branch frequency selected by the horizon condition~\eqref{horizon_limit}. The qualitative behavior is the same for all $k<3$: the real part of the potential peak decreases for larger values of $k$, while the opposite is true for the imaginary part. Furthermore, the zero angular momentum limit of the Teukolsky equation is the so-called Bardeen-Press equation, which differs from the Zerilli/Regge-Wheeler equations even though it is strictly connected to them~\cite{Chandrasekhar:1975nkd}. The correspondence between the equations is explored in detail in Appendix~\ref{AppendixA}. 

In principle, different mechanisms can trigger an instability. First, the deformed potential can lead to a QNM, either the fundamental mode or an overtone, with a positive imaginary part. This would appear in the time-domain simulations as an exponentially growing signal. Moreover, for $m\neq0$ two classes of modes are excited in the time-domain evolutions~\cite{DeSimone:2026xnz}, the prograde and retrograde ones, and both are affected by the deformed potential. One of those modes can be destabilized, thus contaminating the waveform. It is also possible that another component of the linear perturbative BH response is destabilized, related for instance to the prompt BH response or to the late time tail. 

\subsection{Time domain}
\label{subsec: IIIB}

In time domain, the modified Teukolsky equation for a spin $s$ field $\psi(t,r,\theta,\phi)$ has the general form~\cite{Teukolsky1972, Krivan:1997hc}:
    \begin{align}\label{master_equation_Kerr}
        &\left[\frac{(r^2+a^2)^2}{\Delta}-a^2\sin^2\theta\right]\frac{\partial^2\psi}{\partial t^2}+
        \left[\frac{a^2}{\Delta}-\frac{1}{\sin^2\theta}\right]\frac{\partial^2\psi}{\partial \phi^2}+ \nonumber\\& \frac{4Mar}{\Delta}\frac{\partial^2\psi}{\partial t\partial\phi}-2s\left[\frac{M(r^2-a^2)}{\Delta}-r-ia\cos\theta\right]\frac{\partial \psi}{\partial t}+
\nonumber\\&-\frac{1}{\sin\theta}\frac{\partial}{\partial \theta}\left(\sin\theta\frac{\partial\psi}{\partial\theta}\right)-2s\left[\frac{a(r-M)}{\Delta}+\frac{i\cos\theta}{\sin^2\theta}\right]\frac{\partial \psi}{\partial \phi}+\nonumber\\
        & -\Delta^{-s}\frac{\partial}{\partial r}\left(\Delta^{s+1}\frac{\partial \psi}{\partial r}\right)
        +[s^2\cot^2\theta-s-\delta V(r)]\psi=0\,,
    \end{align}
Moreover, the time- and frequency-domain equations are related via the ansatz $\psi=e^{-i\omega t} e^{im\phi}S(\theta)R(r)$ based on the separability of the Teukolsky equation. The deformed potential appears only in the last term and multiplies the field $\psi$. 

\subsubsection{Finite-domain evolution}\label{subsec:finite-domain}

The numerical integration of this equation has been performed using the modified Lax-Wendroff method~\cite{Krivan:1997hc} and additional details on the numerical implementation can be found in Ref.~\cite{DeSimone:2026waz}. For the purposes of this paper, it is important to highlight that the field evolved in the numerical simulations has the following near-horizon behavior $\psi\sim \Delta^{-s}$ which is singular at the horizon for positive values of $s$. The finite-domain instability survey with this field uses $s\leq0$. 

Since the underlying spacetime is axisymmetric, the field can be decomposed as
    \begin{equation}\label{field_decomposition}
        \psi(t,r_*,\theta,\tilde\phi) = \Psi(t,r_*,\theta)\,e^{im\tilde\phi}\,,
    \end{equation} 
where $\tilde\phi$ is the Kerr azimuthal coordinate $d\tilde\phi=d\phi+a\Delta^{-1}\,dr$. For those simulations we adopt ingoing Gaussian initial data modulated by the spin-weighted spherical harmonics specified by the Wigner $d$-functions $d^{(s)}_{\ell m}(\theta)$~\cite{Campbell:1971rm}
    \begin{align}
        \Psi|_{t=0}&=\sqrt{\frac{2\ell+1}{4\pi}}  d^{(s)}_{\ell m}(\theta) \,e^{-(r_*-r_*^0)^2/w^2}\,,\\
        \Pi|_{t=0}&=[1+b(r,\theta)]\partial_{r_*}\Psi|_{t=0}\,,
    \end{align}
where 
\begin{align}
    \Pi &= \partial_t\Psi+b(r,\theta)\,\partial_{r_*} \Psi,\\
    b(r, \theta) &= \frac{r^2+a^2}{\Sigma}\,,\\
    \Sigma^2 &= (r^2+a^2)^2-a^2\Delta\sin^2\theta\,.
\end{align}

We quote times and tortoise coordinates for the finite-domain runs in units of $2M$. The initial Gaussian wave packet is centered at $r^0_*=12$ and has a width $w=3$. Furthermore, we take $N_r=7000$ points along the radial direction $r_*\in[-100,500]$ and $N_\theta =32$ along $\theta\in[0,\pi]$. This choice removes any spurious effect associated to the boundary conditions over the time interval considered in the simulations. The signal is extracted at $r_*=30,\,\theta=\pi/2$. This is relevant to the time-domain evolutions since it fixes the time scale at which the QNM ringing sets in: the wave packet must first reach the potential peak $(r_*\approx 0)$ before scattering and propagating out to the observer. The convergence of the code has been tested by considering three values for the radial resolution $N_r=7000, 10000, 12000$, which do not lead to relevant modifications in the waveform profiles or mode extraction.

The waveforms exhibit unstable, exponentially growing modes over a wide range of deformation parameters. For all values of $k \in [-6,2]$, the numerical simulations show that there exists a sufficiently large value of $\alpha^{(k)}$ that triggers the instability. While unstable modes are found also for $k=3$ and $k=4$, they do not satisfy the same criteria. In the following, we will focus on the near-horizon instabilities. A single growing exponential fits the waveform over a finite interval. The growth rate extracted by the Prony fit depends on the time window (Appendix~\ref{AppendixB}).

\begin{figure}[ht]
    \centering
    \includegraphics[width=0.48\textwidth]{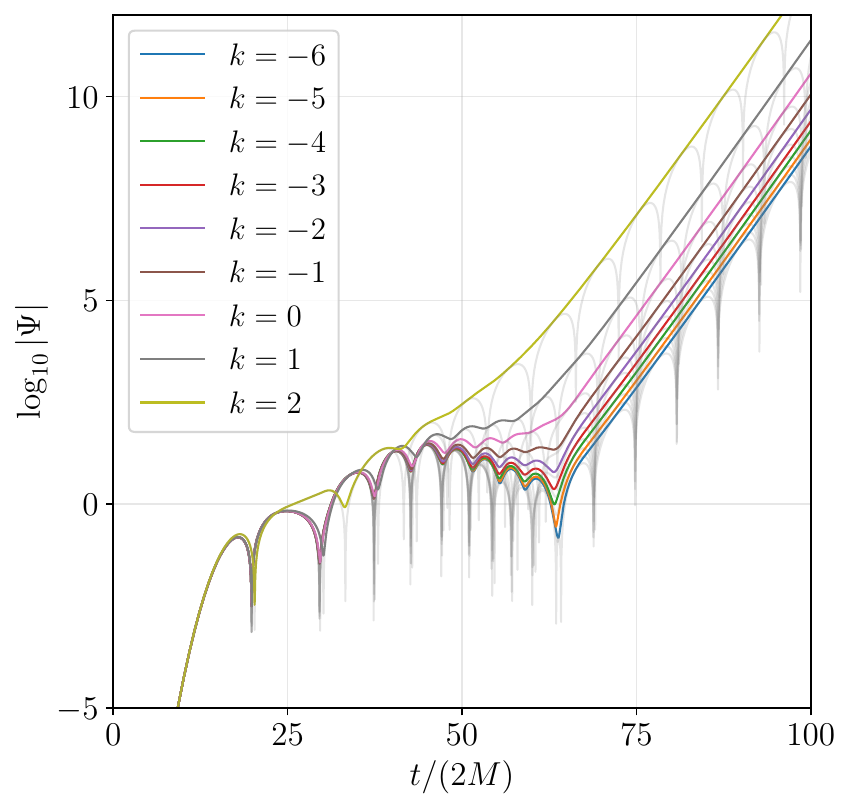}
    \caption{Waveforms obtained for $M=0.5,\,a=0.25,\, \ell=2,\,m=2,\,\alpha^{(k)}=2$ and $k\in[-6,2]$. The gray profiles correspond to the real part of the field. }
    \label{fig:unstable_waveforms}
\end{figure}

The numerical simulations also show that the unstable profiles are independent of the index $k$ as long as $k<3$. This is displayed for a specific multipole and angular momentum in Fig.~\ref{fig:unstable_waveforms}. Even though the time onset of the instability changes for large values of $k$, the unstable profiles are very similar in all the cases. 

\subsubsection{Hyperboloidal-layer evolution}
\label{subsec:hyperboloidal-layer}

For an independent evolution of Eq.~\eqref{master_equation_Kerr}, we use scri fixing~\cite{Zenginoglu:2007jw} in an exterior hyperboloidal layer~\cite{Zenginoglu:2010cq}. This idea has been successfully applied to Schwarzschild~\cite{Zenginoglu:2008uc,Bernuzzi:2011aj} and Kerr spacetimes~\cite{Zenginoglu:2011zz,Harms:2013ib,Harms:2014dqa,PanossoMacedo:2019npm}, with recent applications to ringdown, self-force, gravitational-wave lensing and extraction~\cite{Zhu:2023mzv,Bernuzzi:2025hhu,He:2026mio,Cownden:2026msq}. 
We use the coordinates
\begin{equation}
    r=\frac{\mathcal R(\rho)}{\Omega(\rho)}\,,\qquad
    \tau=t-r_*(r)+\rho \,,
    \label{eq:hyperboloidal-layer-map}
\end{equation}
where $\mathcal R(\rho)$ is the inverse tortoise map. In the Cauchy interior ($\rho\leq\rho_{\rm L}$), $\Omega=1$, $\rho=r_*$, and $\tau=t$. In the layer we use $\Omega=1-I(\zeta)/I(1)$, with $I(\zeta)=\int_0^\zeta e^{-1/v^2}\,dv$ and $\zeta=(\rho-\rho_{\rm L})/(S-\rho_{\rm L})$. This choice is smooth at $\rho_{\rm L}$ and has a simple zero at $S$.

For $s=-2$, we evolve the rescaled field $U=\Psi/r^3$, with $\Psi$ defined by Eq.~\eqref{field_decomposition}. The outer endpoint $\rho=S$ is future null infinity $\mathscr{I}^{+}$, where the coefficients are regular and no radial characteristic enters the domain. We extract the spin-weighted spherical $(2,2)$ component of $U$ there at retarded time $u=t-r_*=\tau-S$. The inner boundary remains at finite $r_*$. We discretize the characteristic equations with twelfth-order finite differences in the bulk, fourth-order inflow closures, fourth-order Runge--Kutta time integration, and radial Kreiss--Oliger dissipation.

For the growth-law test in Sec.~\ref{subsec:amplitude}, we set $2M=1$, $a/M=0.7$, $s=-2$, and $\alpha^{(-4)}=0.64$, with all other deformation coefficients zero. We prescribe $U|_{\tau=0}= 0.1\exp[1-1/(1-z^2)]\,{}_{-2}Y_{22}(\theta,0)$ for $|z|<1$, where $z=(r_*-12)/5$, and set $U=0$ outside this interval. The initial time derivative vanishes. We evolve to $u/M=5000$ with $8601$ radial points ($\Delta\rho=0.4M$) and $33$ angular points. In code units ($2M=1$), the grid starts at $r_*^{\min}=-1600$ and the layer extends from $\rho_{\rm L}=40$ to $S=120$. At the coarser spacing $\Delta\rho/M=0.8$, moving the inner boundary to $r_*^{\min}=-1900$ in code units gives identical waveform samples at $\mathscr{I}^+$ through $u/M=5000$.

Direct extraction at $\mathscr{I}^{+}$ using the hyperboloidal layer method lets us compare the amplitude and phase of the unstable radiation with frequency-domain predictions in retarded time. The long evolution that compactification enables helps us resolve the $u^{-3/2}$ modulation of exponential growth (Sec.~\ref{subsec:amplitude}). For the growing tapered cases, the waveforms agree with the predicted pole sums (Sec.~\ref{subsec:regular-horizon-instability}).

\section{Instabilities from the modified Teukolsky equation}
\label{Sec: IV}

In this section, we propose three methods to model the instabilities from a frequency domain perspective. First, in Sec.~\ref{subsec:instability_tortoise}, taking the limit of the modified Teukolsky equation in the tortoise coordinate representation. Second, from the Frobenius analysis near the horizon singular point in Boyer-Lindquist coordinates in Sec.~\ref{subsec:instability_Frobenius}. Third, using the Green's function method in Sec.~\ref{subsec:instability_Green}. Finally, in Sec.~\ref{subsec:amplitude} and~\ref{subsec:regular-horizon-instability} we discuss additional properties of the unstable solutions and the underlying instability mechanism.

\subsection{Tortoise coordinate representation}
\label{subsec:instability_tortoise}

The properties of the unstable profiles can be well described by particular solutions of the Teukolsky equation in frequency domain. Considering the general form of Eq.~\eqref{ModTeu_tort}
    \begin{equation}\label{Teukolsky_tort}
        \frac{d^2Y}{dr_*^2}+Q(r_*,\omega)Y=0\,,
    \end{equation}
the unstable frequencies $\tilde\omega$ correspond to the zeros of the Teukolsky potential in the horizon limit, i.e., they satisfy the equation
    \begin{equation}\label{horizon_limit}
        \lim_{r_*\to -\infty}Q(r_*,\omega)\biggr|_{\omega=\tilde\omega}=0\,.
    \end{equation}
This condition gives, with $\alpha\equiv\sum_k\alpha^{(k)}=\alpha_R+i\alpha_I$,
    \begin{equation}\label{omega_unstable}
        \tilde\omega_\pm=m\,\Omega_H+is\kappa\pm i\frac{\sqrt{\alpha}}{2Mr_+}\,,
    \end{equation}
where $s$ is the spin weight of the perturbing field, $\Omega_H$ the orbital frequency of the horizon and $\kappa$ the surface gravity
    \begin{equation}
        \Omega_H=\frac{a}{2Mr_+}\,, \;\;\;\;\;\;\;\;\;\;\;\; \kappa=\frac{r_+-r_-}{2(r_+^2+a^2)}\,,
    \end{equation}
and $r_-=M-\sqrt{M^2-a^2}$ is the inner Kerr horizon. We use the principal square root in Eq.~\eqref{omega_unstable}. For real positive $\alpha$, the last term shifts only the imaginary parts of the two frequencies. The pair satisfies
    \begin{equation}
        \Im(\tilde\omega_++\tilde\omega_-)=2s\kappa \leq0, \;\;\;\;\; \textrm{for } \;\;\;\;\; s<0,
    \end{equation}
so at most one endpoint has a positive imaginary part. Our gravitational evolutions use $s=-2$, which gives the outgoing radiation field at large distance. 

At the frequencies~\eqref{omega_unstable}, the Teukolsky equation in the near-horizon limit becomes
    \begin{equation}
        \frac{d^2Y}{dr_*^2}=0\,,
    \end{equation}
and assuming regularity of the field at the horizon, the more general solution $Y(t,r_*) = (B r_* + A)\,e^{-i\tilde\omega t}$ is not possible because of the near-horizon behavior $r_* \rightarrow -\infty$. Setting $B=0$, the solution can be expressed as 
    \begin{equation}
        Y(t,r_*)=A\,e^{-i\tilde\omega t}\,,
    \end{equation}
where $A$ is a constant. The angular component of the field is determined by the spin-weighted spheroidal harmonics evaluated at the unstable frequencies.

For $s<0$ and real positive $\alpha$, $\Im\tilde\omega_+$ changes sign at
    \begin{equation}\label{omega_threshold}
        \alpha_*=s^2(M^2-a^2)\,.
    \end{equation}
For a single nonzero coefficient with $k\leq2$, the dimensionless threshold is $\tilde\alpha_*=s^2(1-\chi^2)$, where $\chi=a/M$, and it tends to zero as $a\to M$ . Applying it to a specific theory in this limit requires that the small-coupling approximation remain valid near the horizon.

For complex $\alpha$ and $s<0$, $\Im\tilde\omega_+>0$ requires $\Re\sqrt{\alpha}>\sqrt{\alpha_*}$. Using $(\Re\sqrt{\alpha})^2=(|\alpha|+\alpha_R)/2$, the onset curve is \[\alpha_I^2=4\alpha_*(\alpha_* - \alpha_R)\,,\] with growth for $\alpha_R+\alpha_I^2/(4\alpha_*)>\alpha_*$. For $s=0$, the upper endpoint gives exponential growth whenever $\Re\sqrt{\alpha}>0$, equivalently $\alpha\notin(-\infty,0]$. 

\begin{figure}[ht]
\includegraphics[width=\linewidth]{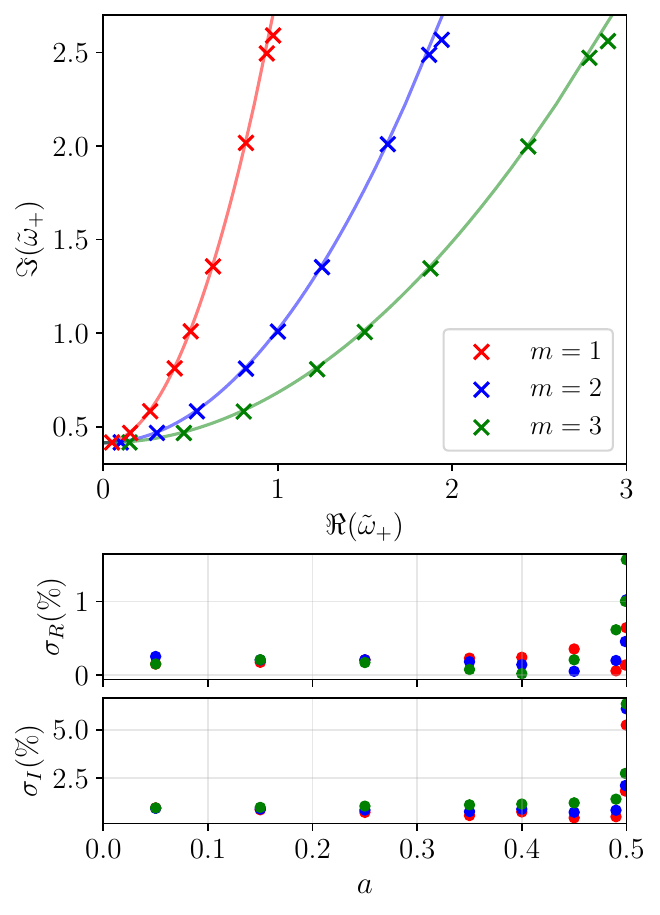}
\centering
\caption{Top panel: real and imaginary parts of the unstable modes obtained for $M=0.5,\,s=-2,\,k=-4,\,\alpha^{(-4)}=2$, multipole number $\ell=2$ for $m=1,2$ and $\ell=3$ for $m=3$, as a function of the BH angular momentum. From left to right, the crosses correspond to values of $a\in[0.05,0.15,0.25,0.35,0.4,0.45,0.49,0.499,0.4999]$ with Prony fits ending at $t_f/(2M)\approx300$. The bottom panels report the relative error $\sigma_R$ and $\sigma_I$ on the real and imaginary part.}
\label{fig:instabilities_frequency}
\end{figure}

The unstable modes~\eqref{omega_unstable} are in very good agreement with the numerical simulations. Figure~\ref{fig:instabilities_frequency} shows the real and imaginary part extracted from the unstable waveforms for different harmonics $\ell$ and $m$ from a slow spinning BH to an almost extremal case. The estimate for the real part of the frequency is significantly more accurate than the imaginary part. Moreover, the accuracy is also quite consistent over the entire range of angular momentum, with relevant deviations only in the near-extremal case. For complex values of $\alpha^{(k)}$, the modification affects both the real and imaginary part of the unstable mode and the results are compatible with Eq.~\eqref{omega_unstable}.

\begin{figure}[ht]
    \centering
    \includegraphics[width=\linewidth]{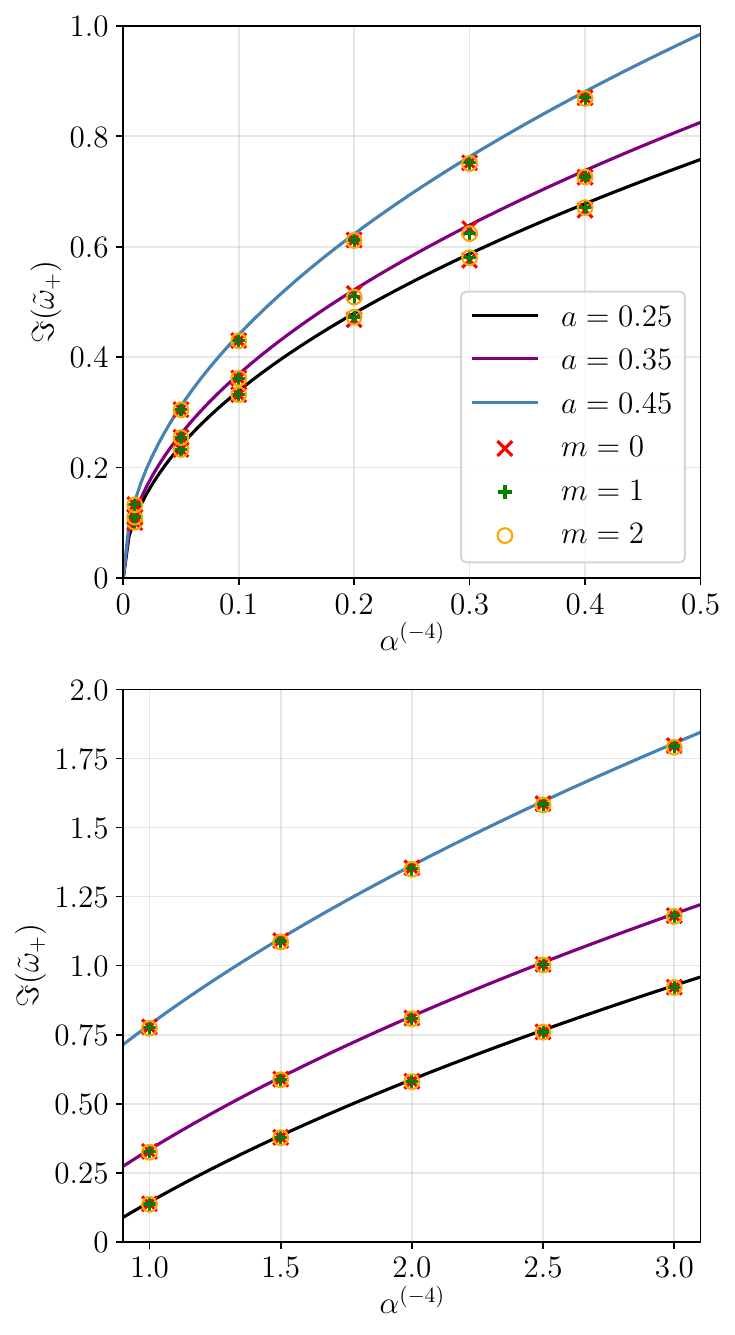}
    \caption{Imaginary part of the unstable modes for scalar $s=0$ (top panel) and gravitational $s=-2$ (bottom panel) perturbations at $ a=0.25,0.35, 0.45$ for the multipole $\ell=2,m=0,1,2$ and $k=-4$. The Prony fits end at $t_f/(2M)\approx300$ and the solid lines correspond to the model predictions from Eq.~\eqref{omega_unstable}.}
    \label{fig:slope_instability}
\end{figure}

Eq.~\eqref{omega_unstable} has been further tested in the case of scalar $(s=0)$ and electromagnetic $(s=-1)$ perturbations, and the scalar case is shown in Fig.~\ref{fig:slope_instability}. The results are compatible with Eq.~\eqref{omega_unstable} even for negative values of $m$. Similarly, the waveform can be extracted at different values of $\theta$ or at different radial positions. The results are again compatible with Eq.~\eqref{omega_unstable}, even though the amplitude of the field at different angular points can be different since it depends on the spin-weighted spheroidal harmonics corresponding to the unstable frequencies.

The case of scalar perturbations is of particular relevance. As discussed in Ref.~\cite{Krivan:1997hc}, the Teukolsky equation for arbitrary $s$ contains a first order time derivative of the field multiplied by the spin of the field. This term effectively acts as a damping (or anti-damping) term proportional to $s$ which can give rise to nonphysical growing exponential behaviors in the time-domain simulations. In the scalar $s=0$ case, this term is clearly absent but the simulations are still in good agreement with Eq.~\eqref{omega_unstable}. As an additional test for the case of scalar perturbations, the modified Teukolsky equation has also been implemented numerically using a fourth order Runge-Kutta method~\cite{Pedrotti:2024znu, DeSimone:2026mkz} instead of modified Lax-Wendroff and the results are fully compatible.

The robustness of those predictions has been further tested by changing the boundary conditions near the horizon and at infinity. In particular, both advection equations boundary conditions~\cite{Pazos-Avalos2004} or setting the field to zero while enlarging the computational domain~\cite{Krivan:1997hc} do not modify the behavior of the unstable modes. Similarly, changing the position of the event horizon from $r_*=-100$ to $r_*=-50$ or  $r_*=-200$ leaves the unstable modes unaffected.

As a stress test of this model, we have also considered a case where the radial domain is extended to $r_*=-200$ in the near-horizon region and the boundary conditions are completely nonphysical, for instance by setting the fields $\Psi$ and $\Pi$ to be equal to $1$ at the horizon. By extracting 3D snapshots of the field evolution over the computational domain, as in Appendix~\ref{AppendixC}, we have been able to monitor how the field propagates from the boundary conditions (since this happens at a finite speed) and verify that the unstable modes are present also in this case, well before the field from the boundary has had sufficient time to propagate to the observer. 

\subsection{Frobenius analysis}
\label{subsec:instability_Frobenius}

The frequency $\tilde\omega_\pm$ can also be obtained from the modified radial Teukolsky equation in Boyer-Lindquist coordinates given by Eq.~\eqref{eq:Kerr_master_radial}. First, we consider the case of the original Teukolsky equation since the expressions are more concise. In particular, the frequencies~\eqref{omega_unstable} are derived by studying the behavior of the field $R^{(s)}_{lm}(r)$ near $r_+$ via the Frobenius method~\cite{Teukolsky:1973ha}. 

In the near-horizon limit, $\Delta(r)\approx(r_+-r_-)(r-r_+) \sim(r-r_+)$ and the field $R^{(s)}_{lm}(r)$ can be expressed via the Frobenius ansatz
    \begin{equation}\label{Frobenius_ansatz}
        R^{(s)}_{lm}(r)=(r-r_+)^\rho\sum_{n=0}^\infty a_n(r-r_+)^n\,, \;\;\;\;\;\;a_0=1\,,
    \end{equation}
where $\rho$ is the Frobenius index. By substituting this ansatz in Eq. \eqref{eq:Kerr_master_radial} and considering only the lowest order terms in $(r-r_+)$, we obtain the indicial polynomial equation
    \begin{equation}
        \rho^2+s\rho+\frac{K(r_+,a)^2-is\,K(r_+,a)(r_+-r_-)}{(r_+-r_-)^2}=0\,.
    \end{equation}
The roots of this polynomial correspond to 
    \begin{align}
        \rho_1&=i \frac{K(r_+,a)}{r_+-r_-},\\
        \rho_2&=-s-i \frac{K(r_+,a)}{r_+-r_-}\,, \label{rho2}
    \end{align}
where 
\begin{equation}
    \sigma_{GR}\equiv\frac{K(r_+,a)}{r_+-r_-}=\frac{\omega-m\Omega_H}{2\kappa}\,.
\end{equation}
Since $K(r,a)$ is a function of $\omega$, it is possible to identify a specific frequency such that the two roots coincide. By setting $\rho_1=\rho_2$ one obtains
    \begin{equation}\label{omega_F}
        \omega=m\Omega_H+ i\kappa s\,,
    \end{equation}
which coincides with the Kerr limit of Eq.~\eqref{omega_unstable}. The corresponding Frobenius index is $\rho_1=\rho_2=-s/2$. Notice also that if one considers the more general class of modes identified in Ref.~\cite{Zimmerman:2011dx} for $s=-2$, $\omega=m\Omega_H-2in\kappa$ with $n \in \mathbb{N}$, the Frobenius exponents become
    \begin{equation}\label{Frob_int}
        \rho_1=n \qquad \textrm{and} \qquad  \rho_2=2-n\,,
    \end{equation}
such that they always differ by an integer and $\rho_1+\rho_2=2$. 

At the repeated root $\rho_1=\rho_2=\rho$, the general solution near $r_+$ is
    \begin{equation}
        R^{(s)}_{\ell m}(r)=c_1\,y_1(r)+c_2\,y_2(r)\,,
    \end{equation}
where $y_1(r)$ coincides with the ansatz Eq.~\eqref{Frobenius_ansatz}, while $c_1$ and $c_2$ are arbitrary constants. The solution $y_2(r)$ is instead given by
    \begin{equation}\label{y2_Frobenius}
        y_2(r)=y_1(r)\ln|r-r_+|+(r-r_+)^{1+\rho}\sum_{j=0}^{\infty}b_j(r-r_+)^j\,,
    \end{equation}
where the recursion fixes all coefficients $b_j$, including $b_0$~\cite{Konoplya:2011qq}. If we assume regularity of the field near the horizon then $c_2=0$ and the field at leading order behaves like
    \begin{equation}
        R^{(s)}_{\ell m}(r)\sim(r-r_+)^\rho \sim \Delta^\rho\,.
    \end{equation}
It is important to notice that $R^{(s)}_{\ell m}(r)$ is related to the field $Y$ via Eq.~\eqref{YR_map}, thus the corresponding leading order is 
    \begin{equation}
        Y \sim \rm{const}\,,
    \end{equation}
because $\rho=-s/2$ and, since $R^{(s)}_{\ell m}(r) \sim \Delta^\rho$, the two terms in $\Delta$ compensate. The only remaining term is $(r^2+a^2)^{1/2}$ which is finite at the horizon.

For the Kerr BH, the solution at the horizon corresponds to the Frobenius exponent in Eq.~\eqref{rho2} and thus the field satisfies~\cite{Krivan:1997hc}
    \begin{equation}
        \lim_{r_*\to-\infty} |R^{(s)}_{\ell m}(r)|\sim \Delta^{-s}\,,
    \end{equation}
which is regular at the horizon for $s=-2$ and singular there for $s=+2$. In GR, the apparent growth seen when evolving the $s=+2$ field in this form is a consequence of its singular horizon weight.

In GR, a regular hyperboloidal bridge crosses the future event horizon and reaches $\mathscr{I}^{+}$~\cite{Zenginoglu:2007jw, Zenginoglu:2025sft}. On this foliation, with
the ingoing Kerr azimuth $\tilde\phi$, one can evolve $r\Delta^s\Psi$. The factor $\Delta^s$ cancels the ingoing horizon weight, while $r\Delta^s\sim r^{2s+1}$ gives a finite outgoing field at $\mathscr{I}^{+}$. The GR Teukolsky equation in this field is regular at both radial endpoints for either sign of $s$~\cite{Zenginoglu:2011jz, Harms:2013ib,Harms:2014dqa}. For the deformed equation, smooth coefficients across the fixed nonextremal Kerr horizon also require $\sum_k\alpha^{(k)}=0$, since the rescaled equation still contains the potential term $\delta V$ of Eq.~\eqref{potential_deformation}. 

For the modified Teukolsky equation, the Frobenius exponents become~\cite{Cano:2024jkd}
    \begin{align}
        \rho_1&=-\frac{s}{2}+i\sqrt{\left(\sigma_{GR}-\frac{is}{2}\right)^2+\frac{1}{\beta^2}\sum_{k}\alpha^{(k)}}\,,\\
        \rho_2&=-\frac{s}{2}-i\sqrt{\left(\sigma_{GR}-\frac{is}{2}\right)^2+\frac{1}{\beta^2}\sum_{k}\alpha^{(k)}}\,,
    \end{align}
where $\beta^2=4M^2-4a^2$ and they coincide only when the quantity under the square root vanishes. This condition selects the frequency given by Eq.~\eqref{omega_unstable}, which can thus be considered as a generalization of the Kerr modes~\eqref{omega_F}.

\subsection{Green's function approach}
\label{subsec:instability_Green}

In this section, we show that the frequencies~\eqref{omega_unstable} can be characterized as singularities of the retarded Green's function of the modified Teukolsky equation. For Kerr, the near-horizon wavenumber of the ingoing solution is linear in $\omega$. Moreover, in the Kerr plunge calculation, the source-induced horizon-mode poles cancel in the asymptotic signal~\cite{Kubota:2026qjh}. A nonzero horizon limit of $\delta V$ introduces square-root branch points at $\tilde\omega_\pm$. Their contribution can reach distant observers and grows when the initial data excite an endpoint with positive imaginary part. For this derivation, we will mainly follow the approach presented in Ref.~\cite{Zimmerman:2011dx}, which can be readily generalized to the case of a modified Teukolsky equation, and we will focus on the case $s=-2$.

The crucial idea is to consider an initial perturbation that is non-zero only in the neighborhood of the event horizon, as one would expect soon after a binary BH merger or in the last stages of a particle plunging into the BH. The evolution of the field can thus be studied analytically at first order in the expansion parameter $\epsilon=(r-r_+)/r_+\ll1$, which measures the relative distance from the horizon position. In the near-horizon limit, this implies $\Delta\sim2Mr_+ \bar\sigma\epsilon $ here $\bar\sigma=\sqrt{1-a^2/M^2}$. It is important to stress that this approach applies also to the cases where the field is non-zero outside the near-horizon region, as long as it has support near the horizon. 
Let us recall that the field $\Psi_4$ can be expressed as 
    \begin{equation}\label{Psi4_Green}
        \Psi_4(t,r,\theta,\phi)=\rho^4\int d\omega\sum_{\ell m} e^{-i\omega t+im\phi}R_{\ell m \omega}(r)S_{\ell m\omega}(\theta)\,,
    \end{equation}
while the corresponding frequency domain Green's function $\tilde{G}_{\ell m \omega}(r, r')$ is given by
\begin{equation}
\tilde{G}_{\ell m \omega}(r, r')  =  
\frac{1}{W_{\ell m \omega}} \Biggl\{ 
\genfrac{}{}{0pt}{}{R^{\rm up}_{\ell m \omega}(r) \ R^{\rm in}_{\ell m \omega}(r')\,, \qquad r' < r\,,}{R^{\rm in}_{\ell m \omega}(r) \ R^{\rm up}_{\ell m \omega}(r')\,, \qquad r' > r\,,} 
\nonumber 
\end{equation}
as a combination of two homogeneous solutions of the Teukolsky equation: $R^{\rm up}_{\ell m \omega}(r)$, obtained by requiring no radiation incoming from past null infinity and $R^{\rm in}_{\ell m \omega}(r)$, corresponding to no radiation from the past horizon, and the Wronskian $W_{\ell m \omega}$. The asymptotic form of those functions are obtained from the limit of the Teukolsky equation near the horizon and large distance
\begin{align}
R^{\rm in}_{\ell m \omega}(r)  &\to 
 \Biggl\{  
{\genfrac{}{}{0pt}{}{B^{\rm trans}_{\ell m \omega} \Delta^2 e^{-i q r_*}\, 
\;\;\;\;\;\;\;\;\;\;\;\;\;\;\;\;\;\;\;\;\;\;\;\; r \to r_+} {B^{\rm ref}_{\ell m \omega} r^3 e^{i \omega r_*} + B^{\rm in}_{\ell m \omega} r^{-1} e^{-i \omega r_*} \;\;\;\;\;
r \to \infty}} \,,\label{R_in} \\ 
R^{\rm up}_{\ell m \omega}(r) &\to
 \Biggl\{ \genfrac{}{}{0pt}{}{C^{\rm up}_{\ell m \omega} e^{iqr_*} + C^{\rm ref}_{\ell m \omega} \Delta^2 e^{-iqr_*} \;\;\;\;\;\; r \to r_+}{C^{\rm trans}_{\ell m \omega} r^3 e^{i \omega r_*} 
\;\;\;\;\;\;\;\;\;\;\;\;\;\;\;\;\;\;\;\;\;\;\;\;\;\; r \to \infty} \,\label{R_up},
\end{align}
Here $W_{\ell m\omega}=\Delta^{-1}(R^{\rm in}\partial_rR^{\rm up}-R^{\rm up}\partial_rR^{\rm in})$. Evaluating it at large radius gives $W_{\ell m\omega}=2i\omega B^{\rm in}_{\ell m\omega}C^{\rm trans}_{\ell m\omega}$. 

It is important to notice that the near-horizon behavior of the field in the modified Teukolsky equation is different from GR. In particular, $R_{\ell m \omega}(r)$ is given by~\cite{Cano:2024jkd}
    \begin{equation}
        R_{\ell m \omega}\sim\Delta^{-s} (r-r_+)^{-i\sigma}\sim\Delta^{-s}e^{-2i\kappa\sigma r_*},
    \end{equation}
where $\kappa$ is the surface gravity of the Kerr BH, since the relation $(r-r_+)\sim e^{2\kappa r_*}$ is obtained from the tortoise coordinate, which is not affected by the deformed potential. This is compatible with Eq.~\eqref{R_in} if we define $q=2\kappa\sigma$, where $\sigma$ is given by~\cite{Cano:2024jkd}
    \begin{align}\label{sigma_modified}
        \sigma=\frac{is}{2}+\sqrt{\left(\sigma_{GR}-\frac{is}{2}\right)^2+\frac{1}{\beta^2}\sum_{k}\alpha^{(k)}}\,,
    \end{align}
which allows to express the near-horizon wavenumber as $q=is\kappa+k_H(\omega)$ where
    \begin{equation}
        k_H(\omega)=\sqrt{(\omega-\tilde\omega_+)(\omega-\tilde\omega_-)}\,,
    \end{equation}
with the retarded branch fixed by $k_H\sim\omega-m\Omega_H-is\kappa$ at large positive $\Im\omega$. In GR this gives $q_{\rm GR}=\omega-m\Omega_H$. Since $k_H$ is two valued, a sign must be chosen to define the integrand of Eq.~\eqref{Psi4_Green}. On the integration line ${\rm Im}\,\omega=c$, causality fixes $k_H\simeq\omega-m\Omega_H-is\kappa$, so that ${\rm Im}\,k_H>0$ and the ingoing solution of Eq.~\eqref{R_in} decays toward the horizon. We denote as retarded sheet the $\omega$ plane on which this choice is continued without crossing the cut joining $\tilde\omega_\pm$. Crossing the cut flips the sign of $k_H$ and leads to the second sheet, where the ingoing solution becomes the outgoing one of Eq.~\eqref{R_up}. 

In order to study the effect of the near-horizon deformation at large distance, it is crucial to look again at the modified Teukolsky equation from the perspective of the Green's function. First, we write the modified Teukolsky equation for spin $s = -2$ using the Kinnersley tetrad as $L[\psi] = \Delta^{-2} \,T$. Here, $L$ is the modified Teukolsky operator, $\psi=\Psi_4/\rho^4$ with $\rho=-(r-ia\cos\theta)^{-1}$ and $T$ depends on the stress-energy tensor and will be set to zero in the following. The modified Teukolsky operator is
\begin{align}
L & =  L_r + L_{\theta} + A_1 \partial_t^2 +  A_2 \partial_t+ A_3 \partial_t \partial_{\phi} \nonumber\\&+A_4 \partial_{\phi}^2 + A_5 \partial_{\phi} + A_6 \ , \\
L_r & =   - \partial_r( \Delta^{-1} \partial_r) \,, \\
L_{\theta} & = - \frac{1}{\Delta^2 \sin \theta} \partial_{\theta} (\sin \theta \partial_{\theta}) \,, \\
A_1 & =   \frac{(r^2+a^2)^2}{\Delta^3} - \frac{a^2 \sin^2 \theta}{\Delta^2} \,, \\
A_2 & =  \frac{4M(r^2 -a ^2)}{\Delta^3} - \frac{4(r + i a \cos \theta)}{\Delta^2} \,, \\
A_3 & =  \frac{4 M a r}{\Delta^3} \,, \\
A_4 & = \frac{a^2}{\Delta^3} - \frac{1}{\Delta^2 \sin^2 \theta} \,, \\
A_5 & =  \frac{4a(r-M)}{\Delta^3} + \frac{4i \cos \theta}{\Delta^2 \sin^2 \theta} \,, \\
A_6 & =  \frac{4 \cot^2 \theta + 2}{\Delta^2} - \frac{\delta V(r)}{\Delta^2} \,.
\end{align}
This operator differs from the one used above by an overall factor $\Delta^{-2}$. With the bilinear pairing using $d^4x=\sin\theta\,dt\,dr\,d\theta\,d\phi$, the formal adjoint $L^*$ reverses $\partial_t$ and $\partial_\phi$. The radial derivative jump fixed by the displayed Wronskian gives $L_{x'}G=L_x^*G=-\delta^4(x'-x)$, with the delta distribution normalized in this measure. 

Since the only modification is in the coefficient $A_6$, which does not contain any derivative, it is possible to follow the same argument as for the Teukolsky equation, leading to 
\begin{align}
\psi(x'^{\mu}) &= -\int d^4 x \  \psi(x^{\mu}) \ L^*[G(x'^{\mu};x^{\mu})] \,,
\nonumber\\&=  \int d^4 x \  \psi(x^{\mu}) \ \delta^4(x'^{\mu} - x^{\mu})\,,
\end{align}
where the integration is performed over the domain $t\in[0,\infty),\,r\in(r_+,\infty),\, \theta\in [0,\pi]$ and $\phi \in [0,2\pi]$. As for the Teukolsky equation, this integral only depends on $A_1,A_2$ and $A_3$, so it is independent of the modified potential
\begin{align}
\psi(x'^{\mu})  &=  \int d^3 x \  A_1 \,\partial_{t} G(x'^{\mu};x^{\mu}) \psi(x^{\mu}) \bigg|_{t=0} \nonumber\\&- \int d^3 x \  A_1 \, G(x'^{\mu};x^{\mu})\partial_{t} \psi(x^{\mu})\bigg|_{t=0} \nonumber \\ 
&-\int d^3x \ A_2 \, G(x'^{\mu};x^{\mu}) \psi(x^{\mu})\bigg|_{t=0}\nonumber \\&+\int d^3x \  A_3 \, \partial_{\phi} G(x'^{\mu};x^{\mu}) \psi(x^{\mu})\bigg|_{t=0}\,.
\end{align}
For each Fourier mode in Eq.~\eqref{Psi4_Green}, the source derivatives $\partial_t$ and $\partial_\phi$ acting on $G$ give $+i\omega$ and $-im$, respectively. The near-horizon radial integral is then
\begin{align}
R_{\ell m \omega} (r) &=  - \int_{r_+}^{r_+(1+\xi)} dr' \biggl[ \frac{\beta_{\ell m \omega}(r') - i \omega \alpha_{\ell m \omega}(r') }{2 M r_+ (\bar\sigma \epsilon)^3} 
\nonumber\\&+ \frac{(2 M \bar\sigma + i m a) \alpha_{\ell m \omega}(r')}{2(M r_+)^2 (\bar\sigma \epsilon)^3} \biggr] \tilde{G}_{\ell m \omega}(r,r')\,.
\end{align}
Here, the functions $\alpha_{\ell m \omega}(r)$ and $\beta_{\ell m \omega}(r)$ are obtained by projecting the initial perturbation $\psi$ and its time derivative $\partial_t\psi$ onto the frequency-dependent spin-weighted spheroidal harmonics. Since we are assuming that the perturbation has support only in the near-horizon region, $\alpha_{\ell m \omega}(r)$ and $\beta_{\ell m \omega}(r)$ are non-zero only in the interval $r\in[r_+,(1+\xi)\,r_+]$, where $\xi \ll1$.

The field at large distance can be studied by taking the Green's function $\tilde{G}_{\ell m \omega}(r,r')$ obtained from the expressions of $R^{\rm in}_{\ell m\omega}$ and $R^{\rm up}_{\ell m\omega}$ as $r\to\infty$ 
\begin{equation}
R_{\ell m \omega}(r\to \infty) \approx \frac{B^{\rm trans}_{\ell m \omega}}{2 i \omega B^{\rm in}_{\ell m \omega}} r^3 e^{i \omega r_*} Z_{\ell m \omega} \,, \label{R_large_distance}
\end{equation}
\begin{align}\label{Z_lmn}
Z_{\ell m\omega} &= - \frac{2}{\bar\sigma}
\int_{r_+}^{(1+\xi)r_+} dr \ \epsilon^{-1} e^{-i q r_*}
\biggl[Mr_+ \beta_{\ell m\omega}(r) 
\nonumber \\&+ (-i M \omega\, r_+ +2 M \bar\sigma + i m a ) \,\alpha_{\ell m\omega}(r)\biggl] \,. 
\end{align}

The expressions of $\alpha_{\ell m\omega}(r)$ and $\beta_{\ell m\omega}(r)$ depend on the leading order of the initial data in $\epsilon$. Taking the initial data as in Ref.~\cite{Zimmerman:2011dx}, one has $\alpha_{\ell m\omega}=\alpha^0_{\ell m\omega}\epsilon^n$ and $\beta_{\ell m\omega}=\beta^0_{\ell m\omega}\epsilon^n$. By solving the radial integral one finds
\begin{equation}\label{Z_lmw}
    Z_{\ell m\omega}\sim\frac{2\kappa}{2\kappa n-iq}e^{\left(n-\frac{iq}{2\kappa}\right)\ln\xi}\,,
\end{equation}
which has a pole for
    \begin{equation}\label{sigma_n}
        2\kappa n-iq= 0  \implies \sigma=-in\,.
    \end{equation}
For $n=1$, this equation coincides with
    \begin{equation}\label{inst_cond_MT}
        \sqrt{\left(\sigma_{GR}-\frac{is}{2}\right)^2+\frac{1}{4M^2-4a^2}\sum_{k}\alpha^{(k)}}=0\,,
    \end{equation}
which yields exactly $\omega=\tilde\omega_\pm$ given by Eq.~\eqref{omega_unstable}. This implies that $Z_{\ell m\omega}$ can be expressed as 
\begin{equation}\label{Z_branch}
Z_{\ell m\omega}\,\propto\,\frac{1}{k_H(\omega)}=\frac{1}{\sqrt{(\omega-\tilde\omega_+)(\omega-\tilde\omega_-)}}\,.
\end{equation}
This expression diverges at $\omega=\tilde\omega_\pm$, but these points are not poles. If one follows the denominator continuously along a closed loop around $\tilde\omega_+$ (or $\tilde\omega_-$), one returns to the same frequency with the opposite sign. Hence $Z_{\ell m\omega}$ is not single-valued in any neighborhood of $\tilde\omega_\pm$, and these frequencies are square-root branch points.

\begin{figure}[ht]
    \centering
    \includegraphics[width=\linewidth]{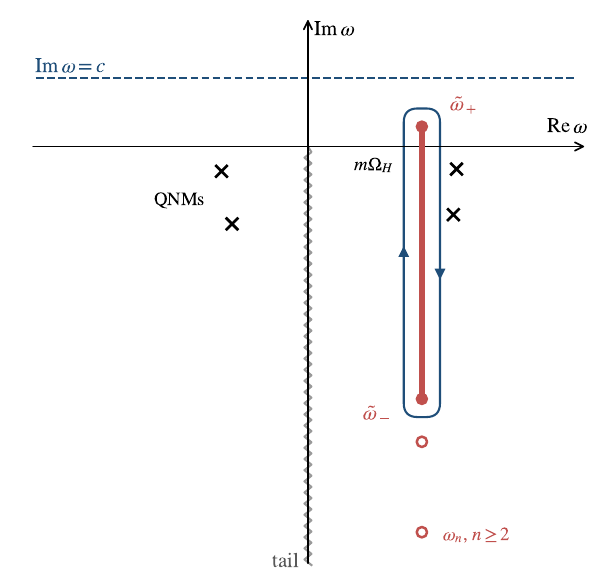}
    \caption{Singularities of the frequency-domain response in the complex $\omega$ plane for an unstable configuration. The integration line $\Im(\omega)=c$ lies above all singularities and, for $t>0$, is closed in the lower half plane, where it wraps around the branch cut joining $\tilde\omega_\pm$. The open circles are the higher-order frequencies in Eq.~\eqref{omega_n}, which can only add decaying contributions. The crosses mark QNMs, and the late-time tail cut starts at $\omega=0$.}
    \label{fig:complex_plane_singularities}
\end{figure}

Since $\tilde\omega_\pm$ are branch points rather than poles, the integration over $\omega$ in Eq.~\eqref{Psi4_Green} does not produce a residue. Instead, it produces a contribution from the associated branch cut (Fig.~\ref{fig:complex_plane_singularities}). For real positive $\alpha$, write $\tilde\omega_\pm=m\Omega_H+is\kappa\pm i\mu$ with $\mu=\sqrt{\alpha}/(2Mr_+)$. The cut can be parametrized as $\omega=\tilde\omega_+-iy$ with $0<y<2\mu$. This implies that the cut contribution can be expressed as
\begin{equation}\label{cut_integral}
    \Psi_4|_{\rm{cut}}\,\propto\, e^{-i\tilde\omega_+ t}\int_0^{2\mu} dy\,e^{-yt}\,D(y)\,,    
\end{equation}
where $D(y)$ is the difference between the values of the frequency-domain response on the two sides of the cut. A pole would give a pure exponential $e^{-i\tilde\omega_+t}$, while for a branch point the exponential is multiplied by an integral that at late times receives contributions only from $y\lesssim1/t$, i.e., close to the upper branch point. If $D(y)\,\propto\, y^\nu$ for $y\to0$, with $\nu>-1$, then $\int_0^\infty y^\nu e^{-yt}dy=\Gamma(\nu+1)\,t^{-\nu-1}$ and the higher powers of $y$ give a series in $1/t$
\begin{equation}\label{psi4_dw}
\Psi_4\sim\frac{1}{r}\sum_{\ell m}\tilde{Z}_{\ell m\tilde\omega_+}\,\frac{e^{-i\tilde\omega_+(t-r_*)+im\phi}}{(t-r_*)^{\nu+1}}\,S_{\ell m\tilde\omega_+}(\theta)\,.
\end{equation}
The unstable growth is therefore never a pure exponential: it carries a power-law prefactor, whose exponent is fixed by the behavior of the response at the branch point. Since $\sqrt{(\omega-\tilde\omega_+)(\omega-\tilde\omega_-)}=\pm\sqrt{y(2\mu-y)}$ on the two sides of the cut, Eq.~\eqref{Z_branch} gives $D\,\propto \,y^{-1/2}$, i.e.\ $\nu=-1/2$ and a prefactor $(t-r_*)^{-1/2}$, for the near-horizon initial data with $n=1$. The exponent depends, however, on the initial data: if the response depends on the square root linearly rather than inversely, then $\nu=1/2$ and the prefactor is $(t-r_*)^{-3/2}$. 

It is important to notice that $\tilde{Z}_{\ell m\tilde\omega_+}$ is a function of the initial data $\alpha^0_{\ell m\omega}$ and $\beta^0_{\ell m\omega}$, the multipole $(\ell,m)$, and the frequency. Moreover, it is defined up to a multiplicative factor that depends on the support of the initial data. The term in square brackets in Eq.~\eqref{Z_lmn}, which is related to the amplitude of the signal, also depends on $\tilde\omega_+$ and thus on the deformation parameter. Even though the initial data considered in the numerical experiments do not have support in the near-horizon region, we find that the instability is triggered only when the Gaussian reaches that region.

For $n\geq2$, squaring Eq.~\eqref{sigma_n} gives the candidate frequencies
    \begin{equation}\label{omega_n}
        \omega_n = m\,\Omega_H-2i\kappa\pm i\frac{\sqrt{\sum_k\alpha^{(k)}+4(M^2-a^2)(n-1)^2}}{2M r_+}\,,
    \end{equation}
such that, for the real positive $\alpha$ shown in Fig.~\ref{fig:complex_plane_singularities}, the condition $k_H=-2i\kappa(n-1)$ from Eq.~\eqref{sigma_n} holds at the lower root on the retarded sheet and can at most add contributions that decay over time. The upper root satisfies this condition on the other sheet, which is not reached by the integration contour. 

It is important to stress that the frequencies $\tilde\omega_\pm$ are not QNMs because they do not satisfy the appropriate boundary conditions. They constitute branch points and their location is fixed entirely by the near-horizon limit of the potential. In the Kerr limit, the two branch points merge at $\omega=m\,\Omega_H+is\kappa$ and the branch cut disappears. In this sense, $\tilde\omega_\pm$ can be regarded as the counterpart of the Kerr horizon modes in the modified Teukolsky equation. Recent works have shown~\cite{Oshita:2025qmn,Kubota:2026qjh,Kuntz:2026xep,DellaRocca:2026tvd} that horizon modes can be screened for an observer at large distance. In the Kerr plunge calculation, zeros of the transmission prefactor in Eq.~\eqref{R_large_distance} at the Matsubara frequencies cancel the source-induced horizon-mode poles. The same mechanism does not apply to $\tilde\omega_+$, since a pole--zero cancellation of this kind cannot remove a branch point. This is consistent with the time-domain simulations, where the unstable frequency is clearly visible to an observer at large distance. The barrier can still affect the amplitude of the unstable component and, since the near-horizon region is excited dynamically, it can introduce time-dependent modulations, as discussed in~\cite{Oshita:2025qmn} for the Kerr case.

For $s>0$ and $\alpha\ne0$, Eq.~\eqref{omega_unstable} places at least one branch point in the upper half-plane. Both lie there for sufficiently small $|\alpha|$ at fixed subextremal spin. A nonzero cut contribution from such an endpoint grows in the exterior. The rescaling $\tilde R=\Delta^s R$ shifts the Frobenius exponents by $s$ and leaves the branch frequencies unchanged. The term $\delta V$ still makes the deformed equation singular at the fixed future horizon. In the Kerr limit $\alpha=0$, the cut disappears.

\subsection{Amplitude and power-law correction}
\label{subsec:amplitude}

\begin{figure*}[t]
    \centering
    \includegraphics[width=\textwidth]{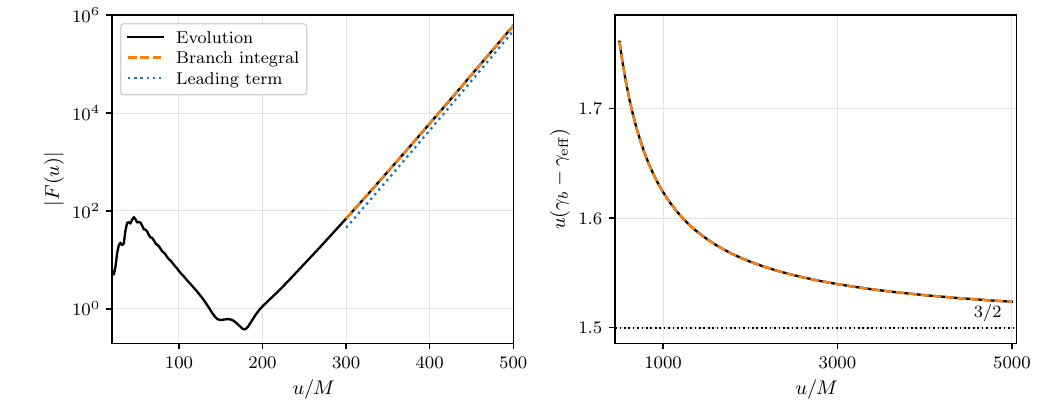}
    \caption{Radiation at future null infinity from the evolution (solid)
    and the branch integral (dashed). The left panel shows the waveform
    magnitude through $500M$ and the leading term of
    Eq.~\eqref{late_time_law} (dotted). The right panel shows the local
    power through $5000M$. The horizontal dotted line marks $3/2$.}
    \label{fig:hyperboloidal-local-power}
\end{figure*}

For initial data localized away from the horizon, the exponent and the amplitude of the prefactor in Eq.~\eqref{psi4_dw} can be computed explicitly. It is convenient to work with the field $Y$ of Eq.~\eqref{YR_map}, whose radial equation~\eqref{Teukolsky_tort} has no first-derivative term. With the causal transform $\hat Y(\omega)=\int_0^\infty e^{i\omega t}Y\,dt$, the initial data enter as a source $S_Y$,
    \begin{equation}\label{Y_source}
        \frac{d^2\hat Y}{dr_*^2}+Q\,\hat Y=S_Y\,.
    \end{equation}
Near the horizon the solutions behave as $e^{\pm kr_*}$, with
    \begin{equation}\label{k_def}
        k^2=-(\omega-\tilde\omega_+)(\omega-\tilde\omega_-)\,,
    \end{equation}
so the branch points are the zeros of $k$. Let $f\simeq e^{kr_*}$ be the solution that satisfies the ingoing condition at the horizon ($\Re\,k>0$ for large $\Im\,\omega$), and $g$ the solution that is outgoing at infinity, with Wronskian $W=f\,dg/dr_*-g\,df/dr_*$. Outside a compact source, $\hat Y=g\,T(\omega)$ with
    \begin{equation}\label{T_def}
        T(\omega)=\frac{1}{W}\int f\,S_Y\,dr_*\,,
    \end{equation}
and $T$ is the amplitude of the radiation at null infinity, $F(u)=\frac{1}{2\pi}\int e^{-i\omega u}\,T(\omega)\,d\omega$, with $u=t-r_*$. If the source vanishes near the horizon, $T$ depends on $k$ only through $f$ and $W$, which are analytic in $k$ near $k=0$. Hence, unlike Eq.~\eqref{Z_branch}, $T$ is regular at the branch point,
    \begin{equation}\label{T_series}
        T=a_0+a_1k+a_2k^2+a_3k^3+\dots
    \end{equation}
Writing $f=f_0+kf_1+O(k^2)$, $W=W_0+kW_1+O(k^2)$ and using the identity $f_1W_0-f_0W_1=g$ at $\omega=\tilde\omega_+$, differentiating Eq.~\eqref{T_def} gives the first order coefficient in Eq.~\eqref{T_series}
    \begin{equation}\label{a1}
        a_1=\frac{1}{W_0^2}\int g\,S_Y\,dr_*,\qquad W_0=W(f_0,g)\neq0\,,
    \end{equation}
i.e.\ the overlap of the initial data with the outgoing solution at the branch-point frequency. On the two sides of the cut $k=\pm i\sqrt{y(2\mu-y)}$ have opposite signs, so only the odd powers in Eq.~\eqref{T_series} contribute to the jump, $D=2a_1k+2a_3k^3+\dots\propto\, y^{1/2}$. This is the case $\nu=1/2$ of Eq.~\eqref{psi4_dw}, and Eq.~\eqref{cut_integral} gives
    \begin{equation}\label{late_time_law}
        F(u)\simeq\mathcal C\,e^{-i\tilde\omega_+u}\,u^{-3/2}\left[1+\frac{c_1}{u}+O(u^{-2})\right]\,,
    \end{equation}
    \begin{equation}\label{C0c1}
        \mathcal C=-\frac{\sqrt{2\mu}}{2\sqrt\pi}\,a_1,\qquad c_1=-\frac{3}{8\mu}-3\mu\,\frac{a_3}{a_1}\,.
    \end{equation}
The power $3/2$ does not depend on the initial data or on the observer, provided that $W_0\neq0$ and $a_1\neq0$. At a finite radius the same law holds in terms of $t$, with $c_1$ shifted by approximately $\frac32r_*$.

Equation~\eqref{late_time_law} explains the slow convergence of the growth rates extracted from the simulations. The local growth rate and frequency are
    \begin{align}\label{local_rate}
        \frac{d\ln|\Psi|}{dt}&=\Im\tilde\omega_+-\frac{3}{2t}-\frac{\Re c_1}{t^2}+O(t^{-3})\\
        -\Im\frac{d\ln\Psi}{dt}&=\Re\tilde\omega_++\frac{\Im c_1}{t^2}+O(t^{-3})\,,
    \end{align}
so a single exponential fitted around a time $\bar t$ underestimates $\Im(\tilde\omega_+)$ by about $3/(2\bar t)+\Re c_1/\bar t^2$, while the bias on $\Re(\tilde\omega_+)$ is only of order $1/\bar t^2$. This is why $\Im(\tilde\omega_\pm)$ approaches the prediction~\eqref{omega_unstable} only for long time windows, whereas $\Re(\tilde\omega_\pm)$ is accurate already for short ones (Appendix~\ref{AppendixB}). The dependence of the bias on the fitting window could be further quantified by applying the bias formula of linear-signal analysis~\cite{Flanagan:1997kp,Cutler:2007mi}. In a late-time window, one would use a single complex exponential as the model and take the waveform difference introduced by the $t^{-3/2}$ prefactor as the unmodelled contribution. See Ref.~\cite{Volkel:2025jdx} for related examples involving unmodelled contributions to ringdown spectroscopy.

The radiation from the hyperboloidal evolution of Sec.~\ref{subsec:hyperboloidal-layer} tests Eq.~\eqref{late_time_law} at $\mathscr{I}^{+}$ for a finite deformation with $\tilde\alpha^{(-4)}=2.56$. For the spherical $(2,2)$ prediction, we weight the spheroidal transfers by their overlaps with ${}_{-2}Y_{22}$ and use the outgoing normalization $g\sim r^2e^{i\omega r_*}$ in each channel. The branch integral uses $\ell=2,3$. The $\ell=4$ contribution to $\mathcal C$ is only $6\times10^{-15}|\mathcal C|$ in magnitude. For this pulse and units $2M=1$, Eq.~\eqref{C0c1} gives $\mathcal C\simeq0.02404747-0.00655956\,i$ and $c_1\simeq58.6181-19.0636\,i$. The left panel of Fig.~\ref{fig:hyperboloidal-local-power} compares the waveform magnitude with the branch integral and the leading term of Eq.~\eqref{late_time_law} over $300\leq u/M\leq500$.

We measure the local power $u(\gamma_b-\gamma_{\mathrm{eff}})$, where $\gamma_{\mathrm{eff}}=d\ln|F|/du$ and $\gamma_b=\Im\tilde\omega_+$ is fixed by Eq.~\eqref{omega_unstable}. Figure~\ref{fig:hyperboloidal-local-power} shows that the measured power follows the independent branch integral toward $3/2$, reaching $1.524$ at $u=5000M$. The approach reflects the $\Re c_1/u$ correction to the local power. Over $2500\leq u/M\leq5000$, the maximum pointwise relative difference between the complex waveform and the branch integral falls from $2.1\times10^{-4}$ at $\Delta\rho=0.8M$ to $8.7\times10^{-6}$ at $\Delta\rho=0.4M$. The two grids give waveforms that differ by at most $2.2\times10^{-4}$ in relative terms. Halving the timestep on the coarser grid changes it by at most $1.2\times10^{-6}$. Both tests change the local power by less than $7\times10^{-7}$.

\begin{figure}[ht]
    \centering
    \includegraphics[width=0.48\textwidth]{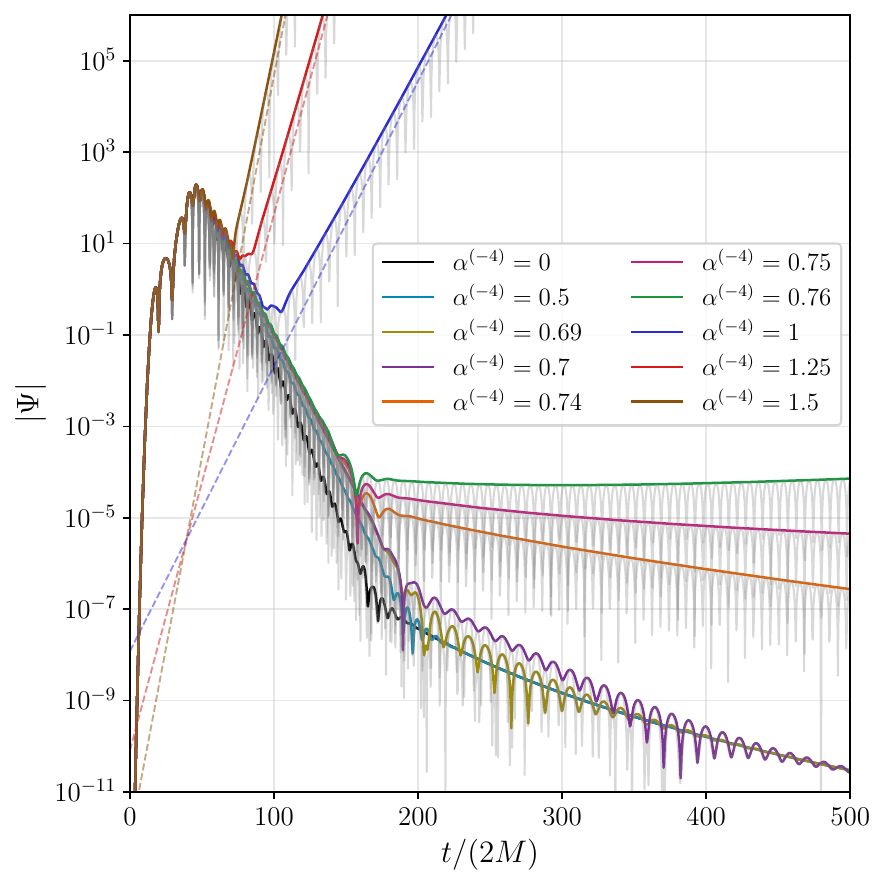}
    \caption{Waveforms obtained for $M=0.5,\,a=0.25,\, \ell=2,\,m=2, k=-4$ and several values of $\alpha^{(-4)}=\alpha^{(-4)}_R\in[0,1.5]$, extracted at $r_*/(2M)=30$ and $\theta=\pi/2$. The dashed lines show the extrapolated exponential fits and the gray profiles denote the real part of the field. Their intersections cluster around $\bar t$.}
    \label{fig:unstable_waveforms_alpha}
\end{figure}

Additional examples of unstable waveforms are shown in Fig.~\ref{fig:unstable_waveforms_alpha} over a wide range of deformation parameters. One can notice that the signal until $t\approx50$ is not significantly affected by the perturbation, because it corresponds to time needed for the Gaussian wave packet to interact with the BH and reach the observer. In those scattering experiments, the support of the initial data near the horizon depends also on the width of the Gaussian, with large values of $w$ leading to broader Gaussians that reach the horizon region at earlier times. Moreover, larger values of $\alpha^{(k)}$ correspond to faster exponentially growing modes and also the time onset of the unstable profiles decreases with $\alpha^{(k)}$.

Fig.~\ref{fig:unstable_waveforms_alpha} illustrates the different regimes found in the time evolutions for several values of the deformation parameter. For sufficiently small deformations (e.g., $\alpha^{(-4)}\sim0.5$) the waveforms are qualitatively similar to the GR case, with the QNM ringing followed by a late-time power-law tail. For larger values ($\alpha^{(-4)}=0.69$, $0.70$) the horizon branch point contribution becomes visible once the QNMs have decayed. At the extraction point it oscillates at the horizon frequency $m\Omega_H$, while the tail does not oscillate. 

As long as the two contributions have comparable amplitudes, their interference modulates $|\Psi|$ at frequency $m\Omega_H$, producing the sequence of sharp minima seen in the figure, until the tail eventually dominates. This is analogous to the QNM--tail transition in GR. The damping time of the branch point contribution decreases as $\alpha^{(-4)}$ grows, so the modulated phase lasts longer and the tail onset is progressively delayed. For $\alpha^{(-4)}=0.74$ the branch-point term exceeds the tail throughout the simulated window, and the signal decays slowly without visible modulation. The instability threshold~\eqref{omega_threshold} is reached at $\alpha^{(-4)}=0.75$ and beyond this value the profiles exhibit instabilities. 

The extrapolated exponential fits in Fig.~\ref{fig:unstable_waveforms_alpha} intersect over a short time interval. We denote a representative time in this interval by $\bar t$. In these evolutions, $\bar t$ increases with $a$. In the adopted tortoise coordinate, the prograde photon orbit shifts to smaller $r_*$ as $a$ increases. If the scattering region follows this shift, the ingoing and outgoing propagation distances in $r_*$ are longer for fixed pulse and observer positions.

\subsection{Instability with a regular horizon}
\label{subsec:regular-horizon-instability}

\begin{figure*}[t]
    \centering
    \includegraphics[width=\textwidth]{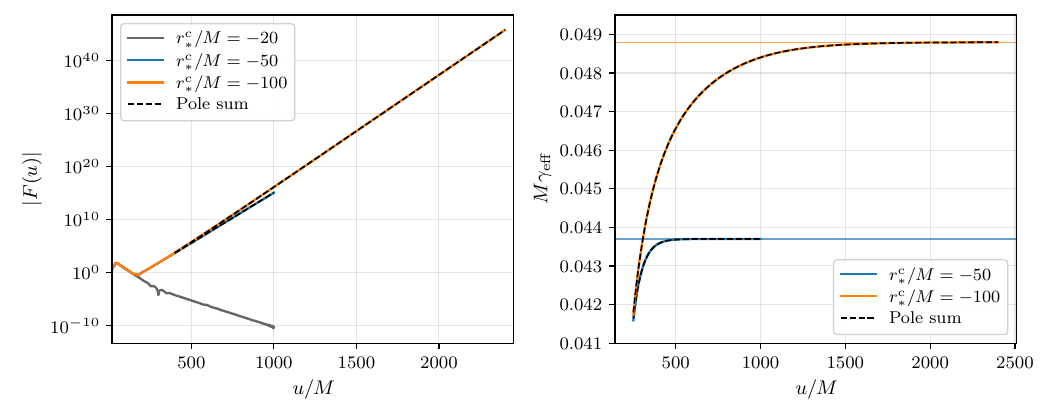}
    \caption{Waveform magnitude at $\mathscr{I}^{+}$ (left) and local
    growth rate for the growing cases (right). Dashed curves show the pole
    sums. Horizontal lines mark the leading-pole growth rates.}
    \label{fig:regular-horizon-growth}
\end{figure*}

Some of the deformations studied above, including the one in Fig.~\ref{fig:hyperboloidal-local-power}, have $\sum_k\alpha^{(k)}\ne0$. The added term $\delta V$ of Eq.~\eqref{potential_deformation} then diverges as $1/\Delta$ at the horizon in the ingoing formulation of Sec.~\ref{subsec:instability_Frobenius}. This observation raises the following question: Does the instability persist when the deformation vanishes near the horizon?

To answer this question, we introduce a tapered potential deformation  that vanishes near the horizon. We use the Kerr parameters and initial data of Sec.~\ref{subsec:hyperboloidal-layer}. With $z=(r_*-r_*^{\rm c})/w$ and $w=8M$, the tapered deformation is
\begin{equation}\label{eq:tapered-potential}
    \delta V_{\rm c}(r)=
    \begin{cases}
        0\,, & z\leq0\,,\\
        \delta V(r)\bigl[1+e^{1/z-1/(1-z)}\bigr]^{-1}\,, & 0<z<1\,,\\
        \delta V(r)\,, & z\geq1 \,.
    \end{cases}
\end{equation}
The taper restores the GR equation near the horizon. For $r_*^{\rm c}/M=-50$ and $-100$, the relative radial gaps $[r(r_*^{\rm c})-r_+]/r_+$ are $4.85\times10^{-10}$ and $4.35\times10^{-19}$, respectively. The corresponding dimensionless peaks of $\delta V_{\rm c}$ within the transition are $2.07\times10^8$ and $2.30\times10^{17}$. These examples therefore retain a large local deformation where the taper turns on. For combinations in Eq.~\eqref{potential_deformation} with $\sum_k\alpha^{(k)}=0$, $\delta V$ has a finite horizon limit and its contribution to $Q$ in Eq.~\eqref{Q_modified} decays as $O(e^{2\kappa r_*})$.

Moving $r_*^{\rm c}$ inward extends the interval where the radial equation is close to its original near-horizon form. Factoring out the rotation and spin shifts gives an effective squared mass close to $-\mu^2$ there. For an interval of tortoise width $L$, we estimate the lowest radial wavenumber as $\pi/L$. Equation~\eqref{k_def} then gives an estimated growth rate $s\kappa+\sqrt{\mu^2-(\pi/L)^2}$, positive for sufficiently large $L$ when $\Im\tilde\omega_+>0$.

The exterior-layer evolution at $r_*^{\rm c}/M=-20$ has a decaying envelope through $u=1000M$ (Fig.~\ref{fig:regular-horizon-growth}). The waveforms for $r_*^{\rm c}/M=-50$ and $-100$ grow at rates approaching $M\gamma_1=0.04370$ and $0.04880$, respectively. We obtain these rates from zeros of the radial Wronskian $W$, using the GR ingoing solution at the horizon and an outgoing solution at infinity. The residues of the transfer in Eq.~\eqref{T_def} determine the pole contributions to the waveform. We sum four poles at $r_*^{\rm c}/M=-50$ and twelve at $-100$, with equal counts from the $\ell=2,3$ spheroidal channels. The sums reproduce the complex waveforms with root-mean-square relative differences of about $10^{-5}$ over $500\leq u/M\leq 1000$ and $800\leq u/M\leq 2400$, respectively. Halving the radial spacing from $0.4M$ to $0.2M$ changes the growing waveforms by less than $2\times10^{-6}$ in relative terms
in the refinement tests.

For large $L$, matching the radial solutions gives $\tilde\omega_+-\omega_n\simeq i\pi^2n^2/(2\mu L^2)$ and excitation amplitudes $A_n\propto n^2/L^3$ for poles near the upper branch point. At late times with $u\ll 2\mu L^2/\pi^2$, replacing the sum over $n^2e^{-\pi^2n^2u/(2\mu L^2)}$ by an integral gives the $u^{-3/2}$ factor of Fig.~\ref{fig:hyperboloidal-local-power}. For each fixed cutoff, the leading pole eventually dominates (Fig.~\ref{fig:regular-horizon-growth}).

\section{Conclusions}
\label{Conclusions}

In this paper, we have investigated a new class of near-horizon instabilities that can arise in the parametrized framework for modified Teukolsky equations~\cite{Cano:2024jkd}. By considering a general class of modified Teukolsky equations inspired by EFTs in the small coupling approximation, we have studied how the deformed potential affects the Kerr horizon mode solution, ultimately leading to unstable profiles. 

In order to understand the general features of the instabilities found in the modified Teukolsky equation, we have first developed a toy model based on a modified Regge-Wheeler equation that resembles the kind of deformation introduced in the Teukolsky case. This approach shows that similar instabilities can be found also in this simplified scenario and suggests that they are connected to the BH mode stability problem. 

In the time domain, the finite-domain $2+1$ scattering experiments with a Gaussian wave packet show that, for a given angular momentum and spin of the field, a sufficiently large deformation of the potential triggers exponential growth. With the exterior hyperboloidal layer, we extract the waveform directly at future null infinity. The late-time signal agrees with the branch-cut prediction of exponential growth modulated by $u^{-3/2}$ (Fig.~\ref{fig:hyperboloidal-local-power}). When a smooth taper restores the GR horizon equation, the remaining deformation can still support discrete unstable modes visible at future null infinity. 

In the frequency domain, we have developed three methods to explain those instabilities, all leading to compatible results. First, a simple argument based on the near-horizon limit of the Teukolsky equation, which provides a formula for the unstable waveforms that is in good agreement with the numerical simulations. Second, we have found analogous results by means of a Frobenius analysis near the horizon singular point, where the instabilities correspond to frequencies such that the two Frobenius exponents coincide. Finally, we have also studied the unstable solutions from a Green’s function perspective using the same approach developed for studying the horizon modes in GR. This method shows that the instabilities can be triggered by initial perturbations that have support near the horizon. For the untapered deformations, the growing signal is associated with branch points of the Green’s function.

Applying the instability threshold to a specific theory, such as higher-derivative gravity~\cite{Cano:2024ezp}, requires a mapping to the parametrized equation that remains valid near the horizon in the regime of the instability. The Green’s function approach is also quite suitable to investigate explicitly the amplitude of these modes. For a particle plunging into a Kerr BH, the source-induced horizon-mode poles cancel at infinity~\cite{Kubota:2026qjh}. In the deformed model, the branch contribution reaches infinity when excited, and the potential barrier affects its amplitude. Evolving matter sources in the modified Teukolsky equation could show how a plunging particle or compact object excites this contribution~\cite{Oshita:2025qmn,Zenginoglu:2011zz,Burko:2016sfi,Sundararajan:2007jg}. 

From the perspective of mode stability, it would also be interesting to define a conserved energy for the modified Teukolsky equation~\cite{Whiting:1988vc}, which would provide an alternative criterion to justify the existence of the unstable solutions. Instabilities are found also for the cases $k=3,4$ but they do not belong to the same family discussed in this paper. This suggests a different mechanism determined by the potential at large distances. We leave their investigation to future work. 

The magnitude of $\alpha^{(k)}$ at which instabilities occur should also be discussed in the context of the range of validity of the EFT underlying the beyond-Teukolsky framework, as well as existing bounds from GW data. For $s<0$ away from extremality, the threshold for real positive deformations is of order unity in dimensionless units and may lie outside the EFT range of validity. The positive-real threshold vanishes for $s=0$. For $s>0$, a nonzero horizon sum already gives an upper-half-plane branch point in the exterior problem (Sec.~\ref{subsec:instability_Frobenius}). When the negative-spin threshold lies outside the EFT regime, determining whether the instability persists requires higher-order corrections in the underlying theory-specific coupling parameters. Computing these corrections goes well beyond the scope of this work. Assuming linear QNM shifts and varying one complex $\alpha^{(k)}$ coefficient at a time, Ref.~\cite{Volkel:2026qqz} reported bounds from the ringdown of GW250114. At the inferred remnant spin, the constraints on $\alpha^{(k)}$ are typically of the same order as or smaller than the instability scale found here. Given the approximations used in the ringdown analysis and the dependence of the inferred bounds on the assumed prior for the remnant mass and spin, the comparison with the instability scale should be regarded as qualitative. The complex onset curve in Sec.~\ref{subsec:instability_tortoise} can be used to exclude parameters that produce a growing near-horizon branch contribution from the $\alpha^{(k)}$ prior ranges.

The branch point contribution is also relevant below the threshold~\eqref{omega_threshold}, where the additional solution is not unstable but can mimic the fundamental mode or an overtone. In this regime, it can appear in the waveform as an additional long-lived oscillation and delay the onset of the power-law tail at late times. However, the branch term can be distinguished from a QNM contribution because of the relation with the BH horizon properties and the power-law correction.

The instabilities identified in our work could also be relevant for recent developments around greybody factors. They provide a complementary approach to modeling the ringdown~\cite{Oshita:2023cjz,Okabayashi:2024qbz,Konoplya:2024lir,Konoplya:2024vuj,Rosato:2026apq} and can remain robust under small potential deformations despite substantial QNM spectral shifts~\cite{Rosato:2024arw,Oshita:2024fzf}. Although greybody factors can be reconstructed from sums of QNMs weighted by their excitation factors~\cite{Oshita:2024wgt}, extracting them from ringdown signals requires disentangling the scattering response from source-dependent spectral contributions, but this needs to be revisited in cases with a horizon branch-cut contribution. This complicates theory-agnostic inference compared with fitting QNM frequencies as independent parameters, which would allow for constraining the effective potential from greybody factors as an inverse problem~\cite{Volkel:2019ahb}. 

\section*{Acknowledgments}

The authors are grateful to Nicola Franchini, Adrien Kuntz and Luciano Rezzolla for providing valuable feedback on the manuscript. 
C.D.S. is grateful to the University of T\"ubingen for hospitality during the realization of this work. C.D.S. and S.C. acknowledge the support of INFN, {\it sez. di Napoli}, {\it iniziative specifiche}  QGSKY and MOONLIGHT-2. K.D.K. and S.H.V. acknowledge funding from the European Union’s Horizon MSCA-2022 research and innovation programme
“EinsteinWaves” under grant agreement No. 101131233. A.Z. is supported by NSF Grant No. 2309084 to the University of Maryland. The authors acknowledge support by the High Performance and Cloud Computing Group at the Zentrum für Datenverarbeitung of the University of Tübingen, the state of Baden-Württemberg through bwHPC and the German Research Foundation (DFG) through grant no INST 37/935-1 FUGG. The authors acknowledge the use of Anthropic's Claude (Opus 5.5 and Fable 5.2) to assist in providing feedback on the clarity, structure, and presentation of the manuscript.

\bibliography{literature}

\begin{thebibliography}{105}%
\makeatletter
\providecommand \@ifxundefined [1]{%
 \@ifx{#1\undefined}
}%
\providecommand \@ifnum [1]{%
 \ifnum #1\expandafter \@firstoftwo
 \else \expandafter \@secondoftwo
 \fi
}%
\providecommand \@ifx [1]{%
 \ifx #1\expandafter \@firstoftwo
 \else \expandafter \@secondoftwo
 \fi
}%
\providecommand \natexlab [1]{#1}%
\providecommand \enquote  [1]{``#1''}%
\providecommand \bibnamefont  [1]{#1}%
\providecommand \bibfnamefont [1]{#1}%
\providecommand \citenamefont [1]{#1}%
\providecommand \href@noop [0]{\@secondoftwo}%
\providecommand \href [0]{\begingroup \@sanitize@url \@href}%
\providecommand \@href[1]{\@@startlink{#1}\@@href}%
\providecommand \@@href[1]{\endgroup#1\@@endlink}%
\providecommand \@sanitize@url [0]{\catcode `\\12\catcode `\$12\catcode
  `\&12\catcode `\#12\catcode `\^12\catcode `\_12\catcode `\%12\relax}%
\providecommand \@@startlink[1]{}%
\providecommand \@@endlink[0]{}%
\providecommand \url  [0]{\begingroup\@sanitize@url \@url }%
\providecommand \@url [1]{\endgroup\@href {#1}{\urlprefix }}%
\providecommand \urlprefix  [0]{URL }%
\providecommand \Eprint [0]{\href }%
\providecommand \doibase [0]{https://doi.org/}%
\providecommand \selectlanguage [0]{\@gobble}%
\providecommand \bibinfo  [0]{\@secondoftwo}%
\providecommand \bibfield  [0]{\@secondoftwo}%
\providecommand \translation [1]{[#1]}%
\providecommand \BibitemOpen [0]{}%
\providecommand \bibitemStop [0]{}%
\providecommand \bibitemNoStop [0]{.\EOS\space}%
\providecommand \EOS [0]{\spacefactor3000\relax}%
\providecommand \BibitemShut  [1]{\csname bibitem#1\endcsname}%
\let\auto@bib@innerbib\@empty
\bibitem [{\citenamefont {Leaver}(1986)}]{Leaver:1986gd}%
  \BibitemOpen
  \bibfield  {author} {\bibinfo {author} {\bibfnamefont {E.~W.}\ \bibnamefont
  {Leaver}},\ }\bibfield  {title} {\bibinfo {title} {{Spectral decomposition of
  the perturbation response of the Schwarzschild geometry}},\ }\href
  {https://doi.org/10.1103/PhysRevD.34.384} {\bibfield  {journal} {\bibinfo
  {journal} {Phys. Rev. D}\ }\textbf {\bibinfo {volume} {34}},\ \bibinfo
  {pages} {384} (\bibinfo {year} {1986})}\BibitemShut {NoStop}%
\bibitem [{\citenamefont {Andersson}(1997)}]{Andersson:1996cm}%
  \BibitemOpen
  \bibfield  {author} {\bibinfo {author} {\bibfnamefont {N.}~\bibnamefont
  {Andersson}},\ }\bibfield  {title} {\bibinfo {title} {{Evolving test fields
  in a black hole geometry}},\ }\href {https://doi.org/10.1103/PhysRevD.55.468}
  {\bibfield  {journal} {\bibinfo  {journal} {Phys. Rev. D}\ }\textbf {\bibinfo
  {volume} {55}},\ \bibinfo {pages} {468} (\bibinfo {year} {1997})},\ \Eprint
  {https://arxiv.org/abs/gr-qc/9607064} {arXiv:gr-qc/9607064} \BibitemShut
  {NoStop}%
\bibitem [{\citenamefont {Vishveshwara}(1970)}]{Vishveshwara:1970zz}%
  \BibitemOpen
  \bibfield  {author} {\bibinfo {author} {\bibfnamefont {C.~V.}\ \bibnamefont
  {Vishveshwara}},\ }\bibfield  {title} {\bibinfo {title} {{Scattering of
  Gravitational Radiation by a Schwarzschild Black-hole}},\ }\href
  {https://doi.org/10.1038/227936a0} {\bibfield  {journal} {\bibinfo  {journal}
  {Nature}\ }\textbf {\bibinfo {volume} {227}},\ \bibinfo {pages} {936}
  (\bibinfo {year} {1970})}\BibitemShut {NoStop}%
\bibitem [{\citenamefont {Kokkotas}\ and\ \citenamefont
  {Schmidt}(1999)}]{Kokkotas:1999bd}%
  \BibitemOpen
  \bibfield  {author} {\bibinfo {author} {\bibfnamefont {K.~D.}\ \bibnamefont
  {Kokkotas}}\ and\ \bibinfo {author} {\bibfnamefont {B.~G.}\ \bibnamefont
  {Schmidt}},\ }\bibfield  {title} {\bibinfo {title} {{Quasinormal modes of
  stars and black holes}},\ }\href {https://doi.org/10.12942/lrr-1999-2}
  {\bibfield  {journal} {\bibinfo  {journal} {Living Rev. Rel.}\ }\textbf
  {\bibinfo {volume} {2}},\ \bibinfo {pages} {2} (\bibinfo {year} {1999})},\
  \Eprint {https://arxiv.org/abs/gr-qc/9909058} {arXiv:gr-qc/9909058}
  \BibitemShut {NoStop}%
\bibitem [{\citenamefont {Berti}\ \emph {et~al.}(2009)\citenamefont {Berti},
  \citenamefont {Cardoso},\ and\ \citenamefont {Starinets}}]{Berti:2009kk}%
  \BibitemOpen
  \bibfield  {author} {\bibinfo {author} {\bibfnamefont {E.}~\bibnamefont
  {Berti}}, \bibinfo {author} {\bibfnamefont {V.}~\bibnamefont {Cardoso}},\
  and\ \bibinfo {author} {\bibfnamefont {A.~O.}\ \bibnamefont {Starinets}},\
  }\bibfield  {title} {\bibinfo {title} {{Quasinormal modes of black holes and
  black branes}},\ }\href {https://doi.org/10.1088/0264-9381/26/16/163001}
  {\bibfield  {journal} {\bibinfo  {journal} {Class. Quant. Grav.}\ }\textbf
  {\bibinfo {volume} {26}},\ \bibinfo {pages} {163001} (\bibinfo {year}
  {2009})},\ \Eprint {https://arxiv.org/abs/0905.2975} {arXiv:0905.2975
  [gr-qc]} \BibitemShut {NoStop}%
\bibitem [{\citenamefont {Price}(1972)}]{Price:1971fb}%
  \BibitemOpen
  \bibfield  {author} {\bibinfo {author} {\bibfnamefont {R.~H.}\ \bibnamefont
  {Price}},\ }\bibfield  {title} {\bibinfo {title} {{Nonspherical perturbations
  of relativistic gravitational collapse. 1. Scalar and gravitational
  perturbations}},\ }\href {https://doi.org/10.1103/PhysRevD.5.2419} {\bibfield
   {journal} {\bibinfo  {journal} {Phys. Rev. D}\ }\textbf {\bibinfo {volume}
  {5}},\ \bibinfo {pages} {2419} (\bibinfo {year} {1972})}\BibitemShut
  {NoStop}%
\bibitem [{\citenamefont {Gundlach}\ \emph {et~al.}(1994)\citenamefont
  {Gundlach}, \citenamefont {Price},\ and\ \citenamefont
  {Pullin}}]{Gundlach:1993tp}%
  \BibitemOpen
  \bibfield  {author} {\bibinfo {author} {\bibfnamefont {C.}~\bibnamefont
  {Gundlach}}, \bibinfo {author} {\bibfnamefont {R.~H.}\ \bibnamefont
  {Price}},\ and\ \bibinfo {author} {\bibfnamefont {J.}~\bibnamefont
  {Pullin}},\ }\bibfield  {title} {\bibinfo {title} {{Late time behavior of
  stellar collapse and explosions: 1. Linearized perturbations}},\ }\href
  {https://doi.org/10.1103/PhysRevD.49.883} {\bibfield  {journal} {\bibinfo
  {journal} {Phys. Rev. D}\ }\textbf {\bibinfo {volume} {49}},\ \bibinfo
  {pages} {883} (\bibinfo {year} {1994})},\ \Eprint
  {https://arxiv.org/abs/gr-qc/9307009} {arXiv:gr-qc/9307009} \BibitemShut
  {NoStop}%
\bibitem [{\citenamefont {Ching}\ \emph {et~al.}(1995)\citenamefont {Ching},
  \citenamefont {Leung}, \citenamefont {Suen},\ and\ \citenamefont
  {Young}}]{Ching:1995tj}%
  \BibitemOpen
  \bibfield  {author} {\bibinfo {author} {\bibfnamefont {E.~S.~C.}\
  \bibnamefont {Ching}}, \bibinfo {author} {\bibfnamefont {P.~T.}\ \bibnamefont
  {Leung}}, \bibinfo {author} {\bibfnamefont {W.~M.}\ \bibnamefont {Suen}},\
  and\ \bibinfo {author} {\bibfnamefont {K.}~\bibnamefont {Young}},\ }\bibfield
   {title} {\bibinfo {title} {{Wave propagation in gravitational systems: Late
  time behavior}},\ }\href {https://doi.org/10.1103/PhysRevD.52.2118}
  {\bibfield  {journal} {\bibinfo  {journal} {Phys. Rev. D}\ }\textbf {\bibinfo
  {volume} {52}},\ \bibinfo {pages} {2118} (\bibinfo {year} {1995})},\ \Eprint
  {https://arxiv.org/abs/gr-qc/9507035} {arXiv:gr-qc/9507035} \BibitemShut
  {NoStop}%
\bibitem [{\citenamefont {Su}\ \emph {et~al.}(2026)\citenamefont {Su},
  \citenamefont {Khera}, \citenamefont {Casals}, \citenamefont {Ma},
  \citenamefont {Chowdhuri},\ and\ \citenamefont {Yang}}]{Su:2026fvj}%
  \BibitemOpen
  \bibfield  {author} {\bibinfo {author} {\bibfnamefont {J.}~\bibnamefont
  {Su}}, \bibinfo {author} {\bibfnamefont {N.}~\bibnamefont {Khera}}, \bibinfo
  {author} {\bibfnamefont {M.}~\bibnamefont {Casals}}, \bibinfo {author}
  {\bibfnamefont {S.}~\bibnamefont {Ma}}, \bibinfo {author} {\bibfnamefont
  {A.}~\bibnamefont {Chowdhuri}},\ and\ \bibinfo {author} {\bibfnamefont
  {H.}~\bibnamefont {Yang}},\ }\bibfield  {title} {\bibinfo {title}
  {{Decomposition of the Schwarzschild Green{\textquoteright}s function}},\
  }\href {https://doi.org/10.1103/3n8r-8kbb} {\bibfield  {journal} {\bibinfo
  {journal} {Phys. Rev. D}\ }\textbf {\bibinfo {volume} {113}},\ \bibinfo
  {pages} {104013} (\bibinfo {year} {2026})},\ \Eprint
  {https://arxiv.org/abs/2601.22015} {arXiv:2601.22015 [gr-qc]} \BibitemShut
  {NoStop}%
\bibitem [{\citenamefont {De~Amicis}\ and\ \citenamefont
  {Cannizzaro}(2026)}]{DeAmicis:2026tus}%
  \BibitemOpen
  \bibfield  {author} {\bibinfo {author} {\bibfnamefont {M.}~\bibnamefont
  {De~Amicis}}\ and\ \bibinfo {author} {\bibfnamefont {E.}~\bibnamefont
  {Cannizzaro}},\ }\href@noop {} {\bibinfo {title} {{Post-Minkowskian expansion
  of the Prompt Response in a Schwarzschild background}}} (\bibinfo {year}
  {2026}),\ \Eprint {https://arxiv.org/abs/2601.11706} {arXiv:2601.11706
  [gr-qc]} \BibitemShut {NoStop}%
\bibitem [{\citenamefont {Kuntz}(2026)}]{Kuntz:2025gdq}%
  \BibitemOpen
  \bibfield  {author} {\bibinfo {author} {\bibfnamefont {A.}~\bibnamefont
  {Kuntz}},\ }\bibfield  {title} {\bibinfo {title} {{Green function of the
  P{\"o}schl-Teller potential}},\ }\href
  {https://doi.org/10.21468/SciPostPhys.20.4.120} {\bibfield  {journal}
  {\bibinfo  {journal} {SciPost Phys.}\ }\textbf {\bibinfo {volume} {20}},\
  \bibinfo {pages} {120} (\bibinfo {year} {2026})},\ \Eprint
  {https://arxiv.org/abs/2510.17954} {arXiv:2510.17954 [gr-qc]} \BibitemShut
  {NoStop}%
\bibitem [{\citenamefont {Detweiler}(1980)}]{Detweiler:1980gk}%
  \BibitemOpen
  \bibfield  {author} {\bibinfo {author} {\bibfnamefont {S.~L.}\ \bibnamefont
  {Detweiler}},\ }\bibfield  {title} {\bibinfo {title} {{Black Holes and
  Gravitational Waves. III. The Resonant Frequencies of Rotating Holes}},\
  }\href {https://doi.org/10.1086/158109} {\bibfield  {journal} {\bibinfo
  {journal} {Astrophys. J.}\ }\textbf {\bibinfo {volume} {239}},\ \bibinfo
  {pages} {292} (\bibinfo {year} {1980})}\BibitemShut {NoStop}%
\bibitem [{\citenamefont {Dreyer}\ \emph {et~al.}(2004)\citenamefont {Dreyer},
  \citenamefont {Kelly}, \citenamefont {Krishnan}, \citenamefont {Finn},
  \citenamefont {Garrison},\ and\ \citenamefont
  {Lopez-Aleman}}]{Dreyer:2003bv}%
  \BibitemOpen
  \bibfield  {author} {\bibinfo {author} {\bibfnamefont {O.}~\bibnamefont
  {Dreyer}}, \bibinfo {author} {\bibfnamefont {B.~J.}\ \bibnamefont {Kelly}},
  \bibinfo {author} {\bibfnamefont {B.}~\bibnamefont {Krishnan}}, \bibinfo
  {author} {\bibfnamefont {L.~S.}\ \bibnamefont {Finn}}, \bibinfo {author}
  {\bibfnamefont {D.}~\bibnamefont {Garrison}},\ and\ \bibinfo {author}
  {\bibfnamefont {R.}~\bibnamefont {Lopez-Aleman}},\ }\bibfield  {title}
  {\bibinfo {title} {{Black hole spectroscopy: Testing general relativity
  through gravitational wave observations}},\ }\href
  {https://doi.org/10.1088/0264-9381/21/4/003} {\bibfield  {journal} {\bibinfo
  {journal} {Class. Quant. Grav.}\ }\textbf {\bibinfo {volume} {21}},\ \bibinfo
  {pages} {787} (\bibinfo {year} {2004})},\ \Eprint
  {https://arxiv.org/abs/gr-qc/0309007} {arXiv:gr-qc/0309007} \BibitemShut
  {NoStop}%
\bibitem [{\citenamefont {Berti}\ \emph {et~al.}(2026)\citenamefont {Berti}
  \emph {et~al.}}]{Berti:2025hly}%
  \BibitemOpen
  \bibfield  {author} {\bibinfo {author} {\bibfnamefont {E.}~\bibnamefont
  {Berti}} \emph {et~al.},\ }\bibfield  {title} {\bibinfo {title} {{Black hole
  spectroscopy: from theory to experiment}},\ }\href
  {https://doi.org/10.1088/1361-6382/ae59e2} {\bibfield  {journal} {\bibinfo
  {journal} {Class. Quant. Grav.}\ }\textbf {\bibinfo {volume} {43}},\ \bibinfo
  {pages} {123001} (\bibinfo {year} {2026})},\ \Eprint
  {https://arxiv.org/abs/2505.23895} {arXiv:2505.23895 [gr-qc]} \BibitemShut
  {NoStop}%
\bibitem [{\citenamefont {Destounis}\ and\ \citenamefont
  {Duque}(2023)}]{Destounis:2023ruj}%
  \BibitemOpen
  \bibfield  {author} {\bibinfo {author} {\bibfnamefont {K.}~\bibnamefont
  {Destounis}}\ and\ \bibinfo {author} {\bibfnamefont {F.}~\bibnamefont
  {Duque}},\ }\bibfield  {title} {\bibinfo {title} {{Black-hole spectroscopy:
  quasinormal modes, ringdown stability and the pseudospectrum}}\ }(\bibinfo
  {year} {2023})\ \Eprint {https://arxiv.org/abs/2308.16227} {arXiv:2308.16227
  [gr-qc]} \BibitemShut {NoStop}%
\bibitem [{\citenamefont {Carter}(1971)}]{Carter:1971zc}%
  \BibitemOpen
  \bibfield  {author} {\bibinfo {author} {\bibfnamefont {B.}~\bibnamefont
  {Carter}},\ }\bibfield  {title} {\bibinfo {title} {{Axisymmetric Black Hole
  Has Only Two Degrees of Freedom}},\ }\href
  {https://doi.org/10.1103/PhysRevLett.26.331} {\bibfield  {journal} {\bibinfo
  {journal} {Phys. Rev. Lett.}\ }\textbf {\bibinfo {volume} {26}},\ \bibinfo
  {pages} {331} (\bibinfo {year} {1971})}\BibitemShut {NoStop}%
\bibitem [{\citenamefont {Cardoso}\ and\ \citenamefont
  {Gualtieri}(2016)}]{Cardoso:2016ryw}%
  \BibitemOpen
  \bibfield  {author} {\bibinfo {author} {\bibfnamefont {V.}~\bibnamefont
  {Cardoso}}\ and\ \bibinfo {author} {\bibfnamefont {L.}~\bibnamefont
  {Gualtieri}},\ }\bibfield  {title} {\bibinfo {title} {{Testing the black hole
  {\textquoteleft}no-hair{\textquoteright} hypothesis}},\ }\href
  {https://doi.org/10.1088/0264-9381/33/17/174001} {\bibfield  {journal}
  {\bibinfo  {journal} {Class. Quant. Grav.}\ }\textbf {\bibinfo {volume}
  {33}},\ \bibinfo {pages} {174001} (\bibinfo {year} {2016})},\ \Eprint
  {https://arxiv.org/abs/1607.03133} {arXiv:1607.03133 [gr-qc]} \BibitemShut
  {NoStop}%
\bibitem [{\citenamefont {Berti}\ \emph {et~al.}(2015)\citenamefont {Berti}
  \emph {et~al.}}]{Berti:2015itd}%
  \BibitemOpen
  \bibfield  {author} {\bibinfo {author} {\bibfnamefont {E.}~\bibnamefont
  {Berti}} \emph {et~al.},\ }\bibfield  {title} {\bibinfo {title} {{Testing
  General Relativity with Present and Future Astrophysical Observations}},\
  }\href {https://doi.org/10.1088/0264-9381/32/24/243001} {\bibfield  {journal}
  {\bibinfo  {journal} {Class. Quant. Grav.}\ }\textbf {\bibinfo {volume}
  {32}},\ \bibinfo {pages} {243001} (\bibinfo {year} {2015})},\ \Eprint
  {https://arxiv.org/abs/1501.07274} {arXiv:1501.07274 [gr-qc]} \BibitemShut
  {NoStop}%
\bibitem [{\citenamefont {Cano}\ \emph {et~al.}(2020)\citenamefont {Cano},
  \citenamefont {Fransen},\ and\ \citenamefont {Hertog}}]{Cano:2020cao}%
  \BibitemOpen
  \bibfield  {author} {\bibinfo {author} {\bibfnamefont {P.~A.}\ \bibnamefont
  {Cano}}, \bibinfo {author} {\bibfnamefont {K.}~\bibnamefont {Fransen}},\ and\
  \bibinfo {author} {\bibfnamefont {T.}~\bibnamefont {Hertog}},\ }\bibfield
  {title} {\bibinfo {title} {{Ringing of rotating black holes in
  higher-derivative gravity}},\ }\href
  {https://doi.org/10.1103/PhysRevD.102.044047} {\bibfield  {journal} {\bibinfo
   {journal} {Phys. Rev. D}\ }\textbf {\bibinfo {volume} {102}},\ \bibinfo
  {pages} {044047} (\bibinfo {year} {2020})},\ \Eprint
  {https://arxiv.org/abs/2005.03671} {arXiv:2005.03671 [gr-qc]} \BibitemShut
  {NoStop}%
\bibitem [{\citenamefont {Hussain}\ and\ \citenamefont
  {Zimmerman}(2022)}]{Hussain:2022ins}%
  \BibitemOpen
  \bibfield  {author} {\bibinfo {author} {\bibfnamefont {A.}~\bibnamefont
  {Hussain}}\ and\ \bibinfo {author} {\bibfnamefont {A.}~\bibnamefont
  {Zimmerman}},\ }\bibfield  {title} {\bibinfo {title} {{Approach to computing
  spectral shifts for black holes beyond Kerr}},\ }\href
  {https://doi.org/10.1103/PhysRevD.106.104018} {\bibfield  {journal} {\bibinfo
   {journal} {Phys. Rev. D}\ }\textbf {\bibinfo {volume} {106}},\ \bibinfo
  {pages} {104018} (\bibinfo {year} {2022})},\ \Eprint
  {https://arxiv.org/abs/2206.10653} {arXiv:2206.10653 [gr-qc]} \BibitemShut
  {NoStop}%
\bibitem [{\citenamefont {Li}\ \emph {et~al.}(2023)\citenamefont {Li},
  \citenamefont {Wagle}, \citenamefont {Chen},\ and\ \citenamefont
  {Yunes}}]{Li:2022pcy}%
  \BibitemOpen
  \bibfield  {author} {\bibinfo {author} {\bibfnamefont {D.}~\bibnamefont
  {Li}}, \bibinfo {author} {\bibfnamefont {P.}~\bibnamefont {Wagle}}, \bibinfo
  {author} {\bibfnamefont {Y.}~\bibnamefont {Chen}},\ and\ \bibinfo {author}
  {\bibfnamefont {N.}~\bibnamefont {Yunes}},\ }\bibfield  {title} {\bibinfo
  {title} {{Perturbations of Spinning Black Holes beyond General Relativity:
  Modified Teukolsky Equation}},\ }\href
  {https://doi.org/10.1103/PhysRevX.13.021029} {\bibfield  {journal} {\bibinfo
  {journal} {Phys. Rev. X}\ }\textbf {\bibinfo {volume} {13}},\ \bibinfo
  {pages} {021029} (\bibinfo {year} {2023})},\ \Eprint
  {https://arxiv.org/abs/2206.10652} {arXiv:2206.10652 [gr-qc]} \BibitemShut
  {NoStop}%
\bibitem [{\citenamefont {Cano}\ \emph {et~al.}(2023)\citenamefont {Cano},
  \citenamefont {Fransen}, \citenamefont {Hertog},\ and\ \citenamefont
  {Maenaut}}]{Cano:2023tmv}%
  \BibitemOpen
  \bibfield  {author} {\bibinfo {author} {\bibfnamefont {P.~A.}\ \bibnamefont
  {Cano}}, \bibinfo {author} {\bibfnamefont {K.}~\bibnamefont {Fransen}},
  \bibinfo {author} {\bibfnamefont {T.}~\bibnamefont {Hertog}},\ and\ \bibinfo
  {author} {\bibfnamefont {S.}~\bibnamefont {Maenaut}},\ }\bibfield  {title}
  {\bibinfo {title} {{Universal Teukolsky equations and black hole
  perturbations in higher-derivative gravity}},\ }\href
  {https://doi.org/10.1103/PhysRevD.108.024040} {\bibfield  {journal} {\bibinfo
   {journal} {Phys. Rev. D}\ }\textbf {\bibinfo {volume} {108}},\ \bibinfo
  {pages} {024040} (\bibinfo {year} {2023})},\ \Eprint
  {https://arxiv.org/abs/2304.02663} {arXiv:2304.02663 [gr-qc]} \BibitemShut
  {NoStop}%
\bibitem [{\citenamefont {Cano}\ \emph
  {et~al.}(2024{\natexlab{a}})\citenamefont {Cano}, \citenamefont {Capuano},
  \citenamefont {Franchini}, \citenamefont {Maenaut},\ and\ \citenamefont
  {V{\"o}lkel}}]{Cano:2024ezp}%
  \BibitemOpen
  \bibfield  {author} {\bibinfo {author} {\bibfnamefont {P.~A.}\ \bibnamefont
  {Cano}}, \bibinfo {author} {\bibfnamefont {L.}~\bibnamefont {Capuano}},
  \bibinfo {author} {\bibfnamefont {N.}~\bibnamefont {Franchini}}, \bibinfo
  {author} {\bibfnamefont {S.}~\bibnamefont {Maenaut}},\ and\ \bibinfo {author}
  {\bibfnamefont {S.~H.}\ \bibnamefont {V{\"o}lkel}},\ }\bibfield  {title}
  {\bibinfo {title} {{Higher-derivative corrections to the Kerr quasinormal
  mode spectrum}},\ }\href {https://doi.org/10.1103/PhysRevD.110.124057}
  {\bibfield  {journal} {\bibinfo  {journal} {Phys. Rev. D}\ }\textbf {\bibinfo
  {volume} {110}},\ \bibinfo {pages} {124057} (\bibinfo {year}
  {2024}{\natexlab{a}})},\ \Eprint {https://arxiv.org/abs/2409.04517}
  {arXiv:2409.04517 [gr-qc]} \BibitemShut {NoStop}%
\bibitem [{\citenamefont {Maenaut}\ \emph {et~al.}(2026)\citenamefont
  {Maenaut}, \citenamefont {Carullo}, \citenamefont {Cano}, \citenamefont
  {Liu}, \citenamefont {Cardoso}, \citenamefont {Hertog},\ and\ \citenamefont
  {Li}}]{Maenaut:2024oci}%
  \BibitemOpen
  \bibfield  {author} {\bibinfo {author} {\bibfnamefont {S.}~\bibnamefont
  {Maenaut}}, \bibinfo {author} {\bibfnamefont {G.}~\bibnamefont {Carullo}},
  \bibinfo {author} {\bibfnamefont {P.~A.}\ \bibnamefont {Cano}}, \bibinfo
  {author} {\bibfnamefont {A.}~\bibnamefont {Liu}}, \bibinfo {author}
  {\bibfnamefont {V.}~\bibnamefont {Cardoso}}, \bibinfo {author} {\bibfnamefont
  {T.}~\bibnamefont {Hertog}},\ and\ \bibinfo {author} {\bibfnamefont
  {T.~G.~F.}\ \bibnamefont {Li}},\ }\bibfield  {title} {\bibinfo {title}
  {{Ringdown analysis of rotating black holes in effective field theory
  extensions of general relativity}},\ }\href
  {https://doi.org/10.1103/k3hv-cqfn} {\bibfield  {journal} {\bibinfo
  {journal} {Phys. Rev. D}\ }\textbf {\bibinfo {volume} {113}},\ \bibinfo
  {pages} {044039} (\bibinfo {year} {2026})},\ \Eprint
  {https://arxiv.org/abs/2411.17893} {arXiv:2411.17893 [gr-qc]} \BibitemShut
  {NoStop}%
\bibitem [{\citenamefont {Cano}\ \emph
  {et~al.}(2024{\natexlab{b}})\citenamefont {Cano}, \citenamefont {Capuano},
  \citenamefont {Franchini}, \citenamefont {Maenaut},\ and\ \citenamefont
  {V{\"o}lkel}}]{Cano:2024jkd}%
  \BibitemOpen
  \bibfield  {author} {\bibinfo {author} {\bibfnamefont {P.~A.}\ \bibnamefont
  {Cano}}, \bibinfo {author} {\bibfnamefont {L.}~\bibnamefont {Capuano}},
  \bibinfo {author} {\bibfnamefont {N.}~\bibnamefont {Franchini}}, \bibinfo
  {author} {\bibfnamefont {S.}~\bibnamefont {Maenaut}},\ and\ \bibinfo {author}
  {\bibfnamefont {S.~H.}\ \bibnamefont {V{\"o}lkel}},\ }\bibfield  {title}
  {\bibinfo {title} {{Parametrized quasinormal mode framework for modified
  Teukolsky equations}},\ }\href {https://doi.org/10.1103/PhysRevD.110.104007}
  {\bibfield  {journal} {\bibinfo  {journal} {Phys. Rev. D}\ }\textbf {\bibinfo
  {volume} {110}},\ \bibinfo {pages} {104007} (\bibinfo {year}
  {2024}{\natexlab{b}})},\ \bibinfo {note} {[Erratum: Phys.Rev.D 113, 069902
  (2026)]},\ \Eprint {https://arxiv.org/abs/2407.15947} {arXiv:2407.15947
  [gr-qc]} \BibitemShut {NoStop}%
\bibitem [{\citenamefont {De~Simone}\ \emph
  {et~al.}(2026{\natexlab{a}})\citenamefont {De~Simone}, \citenamefont
  {V{\"o}lkel}, \citenamefont {Kokkotas},\ and\ \citenamefont
  {Capozziello}}]{DeSimone:2026waz}%
  \BibitemOpen
  \bibfield  {author} {\bibinfo {author} {\bibfnamefont {C.}~\bibnamefont
  {De~Simone}}, \bibinfo {author} {\bibfnamefont {S.~H.}\ \bibnamefont
  {V{\"o}lkel}}, \bibinfo {author} {\bibfnamefont {K.~D.}\ \bibnamefont
  {Kokkotas}},\ and\ \bibinfo {author} {\bibfnamefont {S.}~\bibnamefont
  {Capozziello}},\ }\bibfield  {title} {\bibinfo {title} {{Parametrized
  beyond-Teukolsky framework in the time domain}},\ }\href
  {https://doi.org/10.1103/93dw-jlcg} {\bibfield  {journal} {\bibinfo
  {journal} {Phys. Rev. D}\ }\textbf {\bibinfo {volume} {114}},\ \bibinfo
  {pages} {064060} (\bibinfo {year} {2026}{\natexlab{a}})},\ \Eprint
  {https://arxiv.org/abs/2607.25311} {arXiv:2607.25311 [gr-qc]} \BibitemShut
  {NoStop}%
\bibitem [{\citenamefont {Nollert}(1996)}]{Nollert:1996rf}%
  \BibitemOpen
  \bibfield  {author} {\bibinfo {author} {\bibfnamefont {H.-P.}\ \bibnamefont
  {Nollert}},\ }\bibfield  {title} {\bibinfo {title} {{About the significance
  of quasinormal modes of black holes}},\ }\href
  {https://doi.org/10.1103/PhysRevD.53.4397} {\bibfield  {journal} {\bibinfo
  {journal} {Phys. Rev. D}\ }\textbf {\bibinfo {volume} {53}},\ \bibinfo
  {pages} {4397} (\bibinfo {year} {1996})},\ \Eprint
  {https://arxiv.org/abs/gr-qc/9602032} {arXiv:gr-qc/9602032} \BibitemShut
  {NoStop}%
\bibitem [{\citenamefont {Leung}\ \emph {et~al.}(1999)\citenamefont {Leung},
  \citenamefont {Liu}, \citenamefont {Suen}, \citenamefont {Tam},\ and\
  \citenamefont {Young}}]{Leung:1999iq}%
  \BibitemOpen
  \bibfield  {author} {\bibinfo {author} {\bibfnamefont {P.~T.}\ \bibnamefont
  {Leung}}, \bibinfo {author} {\bibfnamefont {Y.~T.}\ \bibnamefont {Liu}},
  \bibinfo {author} {\bibfnamefont {W.~M.}\ \bibnamefont {Suen}}, \bibinfo
  {author} {\bibfnamefont {C.~Y.}\ \bibnamefont {Tam}},\ and\ \bibinfo {author}
  {\bibfnamefont {K.}~\bibnamefont {Young}},\ }\bibfield  {title} {\bibinfo
  {title} {{Perturbative approach to the quasinormal modes of dirty black
  holes}},\ }\href {https://doi.org/10.1103/PhysRevD.59.044034} {\bibfield
  {journal} {\bibinfo  {journal} {Phys. Rev. D}\ }\textbf {\bibinfo {volume}
  {59}},\ \bibinfo {pages} {044034} (\bibinfo {year} {1999})},\ \Eprint
  {https://arxiv.org/abs/gr-qc/9903032} {arXiv:gr-qc/9903032} \BibitemShut
  {NoStop}%
\bibitem [{\citenamefont {Barausse}\ \emph {et~al.}(2014)\citenamefont
  {Barausse}, \citenamefont {Cardoso},\ and\ \citenamefont
  {Pani}}]{Barausse:2014tra}%
  \BibitemOpen
  \bibfield  {author} {\bibinfo {author} {\bibfnamefont {E.}~\bibnamefont
  {Barausse}}, \bibinfo {author} {\bibfnamefont {V.}~\bibnamefont {Cardoso}},\
  and\ \bibinfo {author} {\bibfnamefont {P.}~\bibnamefont {Pani}},\ }\bibfield
  {title} {\bibinfo {title} {{Can environmental effects spoil precision
  gravitational-wave astrophysics?}},\ }\href
  {https://doi.org/10.1103/PhysRevD.89.104059} {\bibfield  {journal} {\bibinfo
  {journal} {Phys. Rev. D}\ }\textbf {\bibinfo {volume} {89}},\ \bibinfo
  {pages} {104059} (\bibinfo {year} {2014})},\ \Eprint
  {https://arxiv.org/abs/1404.7149} {arXiv:1404.7149 [gr-qc]} \BibitemShut
  {NoStop}%
\bibitem [{\citenamefont {Jaramillo}\ \emph {et~al.}(2021)\citenamefont
  {Jaramillo}, \citenamefont {Panosso~Macedo},\ and\ \citenamefont
  {Al~Sheikh}}]{Jaramillo:2020tuu}%
  \BibitemOpen
  \bibfield  {author} {\bibinfo {author} {\bibfnamefont {J.~L.}\ \bibnamefont
  {Jaramillo}}, \bibinfo {author} {\bibfnamefont {R.}~\bibnamefont
  {Panosso~Macedo}},\ and\ \bibinfo {author} {\bibfnamefont {L.}~\bibnamefont
  {Al~Sheikh}},\ }\bibfield  {title} {\bibinfo {title} {{Pseudospectrum and
  Black Hole Quasinormal Mode Instability}},\ }\href
  {https://doi.org/10.1103/PhysRevX.11.031003} {\bibfield  {journal} {\bibinfo
  {journal} {Phys. Rev. X}\ }\textbf {\bibinfo {volume} {11}},\ \bibinfo
  {pages} {031003} (\bibinfo {year} {2021})},\ \Eprint
  {https://arxiv.org/abs/2004.06434} {arXiv:2004.06434 [gr-qc]} \BibitemShut
  {NoStop}%
\bibitem [{\citenamefont {Cheung}\ \emph {et~al.}(2022)\citenamefont {Cheung},
  \citenamefont {Destounis}, \citenamefont {Macedo}, \citenamefont {Berti},\
  and\ \citenamefont {Cardoso}}]{Cheung:2021bol}%
  \BibitemOpen
  \bibfield  {author} {\bibinfo {author} {\bibfnamefont {M.~H.-Y.}\
  \bibnamefont {Cheung}}, \bibinfo {author} {\bibfnamefont {K.}~\bibnamefont
  {Destounis}}, \bibinfo {author} {\bibfnamefont {R.~P.}\ \bibnamefont
  {Macedo}}, \bibinfo {author} {\bibfnamefont {E.}~\bibnamefont {Berti}},\ and\
  \bibinfo {author} {\bibfnamefont {V.}~\bibnamefont {Cardoso}},\ }\bibfield
  {title} {\bibinfo {title} {{Destabilizing the Fundamental Mode of Black
  Holes: The Elephant and the Flea}},\ }\href
  {https://doi.org/10.1103/PhysRevLett.128.111103} {\bibfield  {journal}
  {\bibinfo  {journal} {Phys. Rev. Lett.}\ }\textbf {\bibinfo {volume} {128}},\
  \bibinfo {pages} {111103} (\bibinfo {year} {2022})},\ \Eprint
  {https://arxiv.org/abs/2111.05415} {arXiv:2111.05415 [gr-qc]} \BibitemShut
  {NoStop}%
\bibitem [{\citenamefont {Cardoso}\ \emph {et~al.}(2024)\citenamefont
  {Cardoso}, \citenamefont {Kastha},\ and\ \citenamefont
  {Panosso~Macedo}}]{Cardoso:2024mrw}%
  \BibitemOpen
  \bibfield  {author} {\bibinfo {author} {\bibfnamefont {V.}~\bibnamefont
  {Cardoso}}, \bibinfo {author} {\bibfnamefont {S.}~\bibnamefont {Kastha}},\
  and\ \bibinfo {author} {\bibfnamefont {R.}~\bibnamefont {Panosso~Macedo}},\
  }\bibfield  {title} {\bibinfo {title} {{Physical significance of the black
  hole quasinormal mode spectra instability}},\ }\href
  {https://doi.org/10.1103/PhysRevD.110.024016} {\bibfield  {journal} {\bibinfo
   {journal} {Phys. Rev. D}\ }\textbf {\bibinfo {volume} {110}},\ \bibinfo
  {pages} {024016} (\bibinfo {year} {2024})},\ \Eprint
  {https://arxiv.org/abs/2404.01374} {arXiv:2404.01374 [gr-qc]} \BibitemShut
  {NoStop}%
\bibitem [{\citenamefont {Berti}\ \emph {et~al.}(2022)\citenamefont {Berti},
  \citenamefont {Cardoso}, \citenamefont {Cheung}, \citenamefont {Di~Filippo},
  \citenamefont {Duque}, \citenamefont {Martens},\ and\ \citenamefont
  {Mukohyama}}]{Berti:2022xfj}%
  \BibitemOpen
  \bibfield  {author} {\bibinfo {author} {\bibfnamefont {E.}~\bibnamefont
  {Berti}}, \bibinfo {author} {\bibfnamefont {V.}~\bibnamefont {Cardoso}},
  \bibinfo {author} {\bibfnamefont {M.~H.-Y.}\ \bibnamefont {Cheung}}, \bibinfo
  {author} {\bibfnamefont {F.}~\bibnamefont {Di~Filippo}}, \bibinfo {author}
  {\bibfnamefont {F.}~\bibnamefont {Duque}}, \bibinfo {author} {\bibfnamefont
  {P.}~\bibnamefont {Martens}},\ and\ \bibinfo {author} {\bibfnamefont
  {S.}~\bibnamefont {Mukohyama}},\ }\bibfield  {title} {\bibinfo {title}
  {{Stability of the fundamental quasinormal mode in time-domain observations
  against small perturbations}},\ }\href
  {https://doi.org/10.1103/PhysRevD.106.084011} {\bibfield  {journal} {\bibinfo
   {journal} {Phys. Rev. D}\ }\textbf {\bibinfo {volume} {106}},\ \bibinfo
  {pages} {084011} (\bibinfo {year} {2022})},\ \Eprint
  {https://arxiv.org/abs/2205.08547} {arXiv:2205.08547 [gr-qc]} \BibitemShut
  {NoStop}%
\bibitem [{\citenamefont {Zouros}\ and\ \citenamefont
  {Eardley}(1979)}]{Zouros:1979iw}%
  \BibitemOpen
  \bibfield  {author} {\bibinfo {author} {\bibfnamefont {T.~J.~M.}\
  \bibnamefont {Zouros}}\ and\ \bibinfo {author} {\bibfnamefont {D.~M.}\
  \bibnamefont {Eardley}},\ }\bibfield  {title} {\bibinfo {title}
  {{Instabilities of massive scalar perturbations of a rotating black hole}},\
  }\href {https://doi.org/10.1016/0003-4916(79)90237-9} {\bibfield  {journal}
  {\bibinfo  {journal} {Annals Phys.}\ }\textbf {\bibinfo {volume} {118}},\
  \bibinfo {pages} {139} (\bibinfo {year} {1979})}\BibitemShut {NoStop}%
\bibitem [{\citenamefont {East}\ and\ \citenamefont
  {Siemonsen}(2023)}]{East:2023nsk}%
  \BibitemOpen
  \bibfield  {author} {\bibinfo {author} {\bibfnamefont {W.~E.}\ \bibnamefont
  {East}}\ and\ \bibinfo {author} {\bibfnamefont {N.}~\bibnamefont
  {Siemonsen}},\ }\bibfield  {title} {\bibinfo {title} {{Instability and
  backreaction of massive spin-2 fields around black holes}},\ }\href
  {https://doi.org/10.1103/PhysRevD.108.124048} {\bibfield  {journal} {\bibinfo
   {journal} {Phys. Rev. D}\ }\textbf {\bibinfo {volume} {108}},\ \bibinfo
  {pages} {124048} (\bibinfo {year} {2023})},\ \Eprint
  {https://arxiv.org/abs/2309.05096} {arXiv:2309.05096 [gr-qc]} \BibitemShut
  {NoStop}%
\bibitem [{\citenamefont {Brito}\ \emph {et~al.}(2013)\citenamefont {Brito},
  \citenamefont {Cardoso},\ and\ \citenamefont {Pani}}]{Brito:2013wya}%
  \BibitemOpen
  \bibfield  {author} {\bibinfo {author} {\bibfnamefont {R.}~\bibnamefont
  {Brito}}, \bibinfo {author} {\bibfnamefont {V.}~\bibnamefont {Cardoso}},\
  and\ \bibinfo {author} {\bibfnamefont {P.}~\bibnamefont {Pani}},\ }\bibfield
  {title} {\bibinfo {title} {{Massive spin-2 fields on black hole spacetimes:
  Instability of the Schwarzschild and Kerr solutions and bounds on the
  graviton mass}},\ }\href {https://doi.org/10.1103/PhysRevD.88.023514}
  {\bibfield  {journal} {\bibinfo  {journal} {Phys. Rev. D}\ }\textbf {\bibinfo
  {volume} {88}},\ \bibinfo {pages} {023514} (\bibinfo {year} {2013})},\
  \Eprint {https://arxiv.org/abs/1304.6725} {arXiv:1304.6725 [gr-qc]}
  \BibitemShut {NoStop}%
\bibitem [{\citenamefont {Dima}\ \emph {et~al.}(2020)\citenamefont {Dima},
  \citenamefont {Barausse}, \citenamefont {Franchini},\ and\ \citenamefont
  {Sotiriou}}]{Dima:2020yac}%
  \BibitemOpen
  \bibfield  {author} {\bibinfo {author} {\bibfnamefont {A.}~\bibnamefont
  {Dima}}, \bibinfo {author} {\bibfnamefont {E.}~\bibnamefont {Barausse}},
  \bibinfo {author} {\bibfnamefont {N.}~\bibnamefont {Franchini}},\ and\
  \bibinfo {author} {\bibfnamefont {T.~P.}\ \bibnamefont {Sotiriou}},\
  }\bibfield  {title} {\bibinfo {title} {{Spin-induced black hole spontaneous
  scalarization}},\ }\href {https://doi.org/10.1103/PhysRevLett.125.231101}
  {\bibfield  {journal} {\bibinfo  {journal} {Phys. Rev. Lett.}\ }\textbf
  {\bibinfo {volume} {125}},\ \bibinfo {pages} {231101} (\bibinfo {year}
  {2020})},\ \Eprint {https://arxiv.org/abs/2006.03095} {arXiv:2006.03095
  [gr-qc]} \BibitemShut {NoStop}%
\bibitem [{\citenamefont {Silva}\ \emph {et~al.}(2018)\citenamefont {Silva},
  \citenamefont {Sakstein}, \citenamefont {Gualtieri}, \citenamefont
  {Sotiriou},\ and\ \citenamefont {Berti}}]{Silva:2017uqg}%
  \BibitemOpen
  \bibfield  {author} {\bibinfo {author} {\bibfnamefont {H.~O.}\ \bibnamefont
  {Silva}}, \bibinfo {author} {\bibfnamefont {J.}~\bibnamefont {Sakstein}},
  \bibinfo {author} {\bibfnamefont {L.}~\bibnamefont {Gualtieri}}, \bibinfo
  {author} {\bibfnamefont {T.~P.}\ \bibnamefont {Sotiriou}},\ and\ \bibinfo
  {author} {\bibfnamefont {E.}~\bibnamefont {Berti}},\ }\bibfield  {title}
  {\bibinfo {title} {{Spontaneous scalarization of black holes and compact
  stars from a Gauss-Bonnet coupling}},\ }\href
  {https://doi.org/10.1103/PhysRevLett.120.131104} {\bibfield  {journal}
  {\bibinfo  {journal} {Phys. Rev. Lett.}\ }\textbf {\bibinfo {volume} {120}},\
  \bibinfo {pages} {131104} (\bibinfo {year} {2018})},\ \Eprint
  {https://arxiv.org/abs/1711.02080} {arXiv:1711.02080 [gr-qc]} \BibitemShut
  {NoStop}%
\bibitem [{\citenamefont {Doneva}\ \emph {et~al.}(2020)\citenamefont {Doneva},
  \citenamefont {Collodel}, \citenamefont {Kr{\"u}ger},\ and\ \citenamefont
  {Yazadjiev}}]{Doneva:2020nbb}%
  \BibitemOpen
  \bibfield  {author} {\bibinfo {author} {\bibfnamefont {D.~D.}\ \bibnamefont
  {Doneva}}, \bibinfo {author} {\bibfnamefont {L.~G.}\ \bibnamefont
  {Collodel}}, \bibinfo {author} {\bibfnamefont {C.~J.}\ \bibnamefont
  {Kr{\"u}ger}},\ and\ \bibinfo {author} {\bibfnamefont {S.~S.}\ \bibnamefont
  {Yazadjiev}},\ }\bibfield  {title} {\bibinfo {title} {{Black hole
  scalarization induced by the spin: 2+1 time evolution}},\ }\href
  {https://doi.org/10.1103/PhysRevD.102.104027} {\bibfield  {journal} {\bibinfo
   {journal} {Phys. Rev. D}\ }\textbf {\bibinfo {volume} {102}},\ \bibinfo
  {pages} {104027} (\bibinfo {year} {2020})},\ \Eprint
  {https://arxiv.org/abs/2008.07391} {arXiv:2008.07391 [gr-qc]} \BibitemShut
  {NoStop}%
\bibitem [{\citenamefont {Berti}\ \emph {et~al.}(2021)\citenamefont {Berti},
  \citenamefont {Collodel}, \citenamefont {Kleihaus},\ and\ \citenamefont
  {Kunz}}]{Berti:2020kgk}%
  \BibitemOpen
  \bibfield  {author} {\bibinfo {author} {\bibfnamefont {E.}~\bibnamefont
  {Berti}}, \bibinfo {author} {\bibfnamefont {L.~G.}\ \bibnamefont {Collodel}},
  \bibinfo {author} {\bibfnamefont {B.}~\bibnamefont {Kleihaus}},\ and\
  \bibinfo {author} {\bibfnamefont {J.}~\bibnamefont {Kunz}},\ }\bibfield
  {title} {\bibinfo {title} {{Spin-induced black-hole scalarization in
  Einstein-scalar-Gauss-Bonnet theory}},\ }\href
  {https://doi.org/10.1103/PhysRevLett.126.011104} {\bibfield  {journal}
  {\bibinfo  {journal} {Phys. Rev. Lett.}\ }\textbf {\bibinfo {volume} {126}},\
  \bibinfo {pages} {011104} (\bibinfo {year} {2021})},\ \Eprint
  {https://arxiv.org/abs/2009.03905} {arXiv:2009.03905 [gr-qc]} \BibitemShut
  {NoStop}%
\bibitem [{\citenamefont {Herdeiro}\ \emph {et~al.}(2021)\citenamefont
  {Herdeiro}, \citenamefont {Radu}, \citenamefont {Silva}, \citenamefont
  {Sotiriou},\ and\ \citenamefont {Yunes}}]{Herdeiro:2020wei}%
  \BibitemOpen
  \bibfield  {author} {\bibinfo {author} {\bibfnamefont {C.~A.~R.}\
  \bibnamefont {Herdeiro}}, \bibinfo {author} {\bibfnamefont {E.}~\bibnamefont
  {Radu}}, \bibinfo {author} {\bibfnamefont {H.~O.}\ \bibnamefont {Silva}},
  \bibinfo {author} {\bibfnamefont {T.~P.}\ \bibnamefont {Sotiriou}},\ and\
  \bibinfo {author} {\bibfnamefont {N.}~\bibnamefont {Yunes}},\ }\bibfield
  {title} {\bibinfo {title} {{Spin-induced scalarized black holes}},\ }\href
  {https://doi.org/10.1103/PhysRevLett.126.011103} {\bibfield  {journal}
  {\bibinfo  {journal} {Phys. Rev. Lett.}\ }\textbf {\bibinfo {volume} {126}},\
  \bibinfo {pages} {011103} (\bibinfo {year} {2021})},\ \Eprint
  {https://arxiv.org/abs/2009.03904} {arXiv:2009.03904 [gr-qc]} \BibitemShut
  {NoStop}%
\bibitem [{\citenamefont {Press}\ and\ \citenamefont
  {Teukolsky}(1972)}]{Press:1972zz}%
  \BibitemOpen
  \bibfield  {author} {\bibinfo {author} {\bibfnamefont {W.~H.}\ \bibnamefont
  {Press}}\ and\ \bibinfo {author} {\bibfnamefont {S.~A.}\ \bibnamefont
  {Teukolsky}},\ }\bibfield  {title} {\bibinfo {title} {{Floating Orbits,
  Superradiant Scattering and the Black-hole Bomb}},\ }\href
  {https://doi.org/10.1038/238211a0} {\bibfield  {journal} {\bibinfo  {journal}
  {Nature}\ }\textbf {\bibinfo {volume} {238}},\ \bibinfo {pages} {211}
  (\bibinfo {year} {1972})}\BibitemShut {NoStop}%
\bibitem [{\citenamefont {Dolan}(2013)}]{Dolan:2012yt}%
  \BibitemOpen
  \bibfield  {author} {\bibinfo {author} {\bibfnamefont {S.~R.}\ \bibnamefont
  {Dolan}},\ }\bibfield  {title} {\bibinfo {title} {{Superradiant instabilities
  of rotating black holes in the time domain}},\ }\href
  {https://doi.org/10.1103/PhysRevD.87.124026} {\bibfield  {journal} {\bibinfo
  {journal} {Phys. Rev. D}\ }\textbf {\bibinfo {volume} {87}},\ \bibinfo
  {pages} {124026} (\bibinfo {year} {2013})},\ \Eprint
  {https://arxiv.org/abs/1212.1477} {arXiv:1212.1477 [gr-qc]} \BibitemShut
  {NoStop}%
\bibitem [{\citenamefont {East}\ and\ \citenamefont
  {Pretorius}(2017)}]{East:2017ovw}%
  \BibitemOpen
  \bibfield  {author} {\bibinfo {author} {\bibfnamefont {W.~E.}\ \bibnamefont
  {East}}\ and\ \bibinfo {author} {\bibfnamefont {F.}~\bibnamefont
  {Pretorius}},\ }\bibfield  {title} {\bibinfo {title} {{Superradiant
  Instability and Backreaction of Massive Vector Fields around Kerr Black
  Holes}},\ }\href {https://doi.org/10.1103/PhysRevLett.119.041101} {\bibfield
  {journal} {\bibinfo  {journal} {Phys. Rev. Lett.}\ }\textbf {\bibinfo
  {volume} {119}},\ \bibinfo {pages} {041101} (\bibinfo {year} {2017})},\
  \Eprint {https://arxiv.org/abs/1704.04791} {arXiv:1704.04791 [gr-qc]}
  \BibitemShut {NoStop}%
\bibitem [{\citenamefont {Lan}\ \emph {et~al.}(2026)\citenamefont {Lan},
  \citenamefont {Tian}, \citenamefont {Yang}, \citenamefont {Zhang},\ and\
  \citenamefont {Miao}}]{Lan:2025brn}%
  \BibitemOpen
  \bibfield  {author} {\bibinfo {author} {\bibfnamefont {C.}~\bibnamefont
  {Lan}}, \bibinfo {author} {\bibfnamefont {Y.-L.}\ \bibnamefont {Tian}},
  \bibinfo {author} {\bibfnamefont {H.}~\bibnamefont {Yang}}, \bibinfo {author}
  {\bibfnamefont {Z.-X.}\ \bibnamefont {Zhang}},\ and\ \bibinfo {author}
  {\bibfnamefont {Y.-G.}\ \bibnamefont {Miao}},\ }\bibfield  {title} {\bibinfo
  {title} {{Quasinormal modes of regular black holes surrounded by skewed dark
  matter distributions}},\ }\href
  {https://doi.org/10.1016/j.nuclphysb.2025.117264} {\bibfield  {journal}
  {\bibinfo  {journal} {Nucl. Phys. B}\ }\textbf {\bibinfo {volume} {1022}},\
  \bibinfo {pages} {117264} (\bibinfo {year} {2026})},\ \Eprint
  {https://arxiv.org/abs/2507.21414} {arXiv:2507.21414 [gr-qc]} \BibitemShut
  {NoStop}%
\bibitem [{\citenamefont {Ma}\ \emph {et~al.}(2026)\citenamefont {Ma},
  \citenamefont {Mai},\ and\ \citenamefont {Yang}}]{Ma:2026eaf}%
  \BibitemOpen
  \bibfield  {author} {\bibinfo {author} {\bibfnamefont {S.-J.}\ \bibnamefont
  {Ma}}, \bibinfo {author} {\bibfnamefont {Z.-F.}\ \bibnamefont {Mai}},\ and\
  \bibinfo {author} {\bibfnamefont {R.-Q.}\ \bibnamefont {Yang}},\ }\bibfield
  {title} {\bibinfo {title} {{Near-Horizon Deformation of Metric and the Black
  Hole Instability}},\ }\href@noop {} {\bibfield  {journal} {\bibinfo
  {journal} {{}}\ } (\bibinfo {year} {2026})},\ \Eprint
  {https://arxiv.org/abs/2606.02066} {arXiv:2606.02066 [gr-qc]} \BibitemShut
  {NoStop}%
\bibitem [{\citenamefont {Ma}\ and\ \citenamefont {Yang}(2026)}]{Ma:2026qgw}%
  \BibitemOpen
  \bibfield  {author} {\bibinfo {author} {\bibfnamefont {S.-J.}\ \bibnamefont
  {Ma}}\ and\ \bibinfo {author} {\bibfnamefont {R.-Q.}\ \bibnamefont {Yang}},\
  }\bibfield  {title} {\bibinfo {title} {{Stability of a black hole under the
  deformation of an extended periodic potential}},\ }\href@noop {} {\bibfield
  {journal} {\bibinfo  {journal} {{}}\ } (\bibinfo {year} {2026})},\ \Eprint
  {https://arxiv.org/abs/2608.06798} {arXiv:2608.06798 [gr-qc]} \BibitemShut
  {NoStop}%
\bibitem [{\citenamefont {Mai}\ and\ \citenamefont {Yang}(2026)}]{Mai:2025mim}%
  \BibitemOpen
  \bibfield  {author} {\bibinfo {author} {\bibfnamefont {Z.-F.}\ \bibnamefont
  {Mai}}\ and\ \bibinfo {author} {\bibfnamefont {R.-Q.}\ \bibnamefont {Yang}},\
  }\bibfield  {title} {\bibinfo {title} {{Numerical study on the robustness of
  the stability for stable black holes}},\ }\href
  {https://doi.org/10.1007/s11433-026-2993-x} {\bibfield  {journal} {\bibinfo
  {journal} {Sci. China Phys. Mech. Astron.}\ }\textbf {\bibinfo {volume}
  {69}},\ \bibinfo {pages} {280412} (\bibinfo {year} {2026})},\ \Eprint
  {https://arxiv.org/abs/2506.07562} {arXiv:2506.07562 [gr-qc]} \BibitemShut
  {NoStop}%
\bibitem [{\citenamefont {Konoplya}\ and\ \citenamefont
  {Zhidenko}(2008)}]{Konoplya:2008ix}%
  \BibitemOpen
  \bibfield  {author} {\bibinfo {author} {\bibfnamefont {R.~A.}\ \bibnamefont
  {Konoplya}}\ and\ \bibinfo {author} {\bibfnamefont {A.}~\bibnamefont
  {Zhidenko}},\ }\bibfield  {title} {\bibinfo {title} {{(In)stability of
  D-dimensional black holes in Gauss-Bonnet theory}},\ }\href
  {https://doi.org/10.1103/PhysRevD.77.104004} {\bibfield  {journal} {\bibinfo
  {journal} {Phys. Rev. D}\ }\textbf {\bibinfo {volume} {77}},\ \bibinfo
  {pages} {104004} (\bibinfo {year} {2008})},\ \Eprint
  {https://arxiv.org/abs/0802.0267} {arXiv:0802.0267 [hep-th]} \BibitemShut
  {NoStop}%
\bibitem [{\citenamefont {Cuyubamba}\ \emph {et~al.}(2016)\citenamefont
  {Cuyubamba}, \citenamefont {Konoplya},\ and\ \citenamefont
  {Zhidenko}}]{Cuyubamba:2016cug}%
  \BibitemOpen
  \bibfield  {author} {\bibinfo {author} {\bibfnamefont {M.~A.}\ \bibnamefont
  {Cuyubamba}}, \bibinfo {author} {\bibfnamefont {R.~A.}\ \bibnamefont
  {Konoplya}},\ and\ \bibinfo {author} {\bibfnamefont {A.}~\bibnamefont
  {Zhidenko}},\ }\bibfield  {title} {\bibinfo {title} {{Quasinormal modes and a
  new instability of Einstein-Gauss-Bonnet black holes in the de Sitter
  world}},\ }\href {https://doi.org/10.1103/PhysRevD.93.104053} {\bibfield
  {journal} {\bibinfo  {journal} {Phys. Rev. D}\ }\textbf {\bibinfo {volume}
  {93}},\ \bibinfo {pages} {104053} (\bibinfo {year} {2016})},\ \Eprint
  {https://arxiv.org/abs/1604.03604} {arXiv:1604.03604 [gr-qc]} \BibitemShut
  {NoStop}%
\bibitem [{\citenamefont {Chandrasekhar}(1985)}]{Chandrasekhar:1985kt}%
  \BibitemOpen
  \bibfield  {author} {\bibinfo {author} {\bibfnamefont {S.}~\bibnamefont
  {Chandrasekhar}},\ }\href@noop {} {\emph {\bibinfo {title} {{The mathematical
  theory of black holes}}}}\ (\bibinfo  {publisher} {Clarendon Press},\
  \bibinfo {address} {Oxford, UK},\ \bibinfo {year} {1985})\BibitemShut
  {NoStop}%
\bibitem [{\citenamefont {Whiting}(1989)}]{Whiting:1988vc}%
  \BibitemOpen
  \bibfield  {author} {\bibinfo {author} {\bibfnamefont {B.~F.}\ \bibnamefont
  {Whiting}},\ }\bibfield  {title} {\bibinfo {title} {{Mode Stability of the
  Kerr Black Hole}},\ }\href {https://doi.org/10.1063/1.528308} {\bibfield
  {journal} {\bibinfo  {journal} {J. Math. Phys.}\ }\textbf {\bibinfo {volume}
  {30}},\ \bibinfo {pages} {1301} (\bibinfo {year} {1989})}\BibitemShut
  {NoStop}%
\bibitem [{\citenamefont {Teukolsky}(1972)}]{Teukolsky1972}%
  \BibitemOpen
  \bibfield  {author} {\bibinfo {author} {\bibfnamefont {S.~A.}\ \bibnamefont
  {Teukolsky}},\ }\bibfield  {title} {\bibinfo {title} {{Rotating black holes -
  separable wave equations for gravitational and electromagnetic
  perturbations}},\ }\href {https://doi.org/10.1103/PhysRevLett.29.1114}
  {\bibfield  {journal} {\bibinfo  {journal} {Phys. Rev. Lett.}\ }\textbf
  {\bibinfo {volume} {29}},\ \bibinfo {pages} {1114} (\bibinfo {year}
  {1972})}\BibitemShut {NoStop}%
\bibitem [{\citenamefont {Krivan}\ \emph {et~al.}(1997)\citenamefont {Krivan},
  \citenamefont {Laguna}, \citenamefont {Papadopoulos},\ and\ \citenamefont
  {Andersson}}]{Krivan:1997hc}%
  \BibitemOpen
  \bibfield  {author} {\bibinfo {author} {\bibfnamefont {W.}~\bibnamefont
  {Krivan}}, \bibinfo {author} {\bibfnamefont {P.}~\bibnamefont {Laguna}},
  \bibinfo {author} {\bibfnamefont {P.}~\bibnamefont {Papadopoulos}},\ and\
  \bibinfo {author} {\bibfnamefont {N.}~\bibnamefont {Andersson}},\ }\bibfield
  {title} {\bibinfo {title} {{Dynamics of perturbations of rotating black
  holes}},\ }\href {https://doi.org/10.1103/PhysRevD.56.3395} {\bibfield
  {journal} {\bibinfo  {journal} {Phys. Rev. D}\ }\textbf {\bibinfo {volume}
  {56}},\ \bibinfo {pages} {3395} (\bibinfo {year} {1997})},\ \Eprint
  {https://arxiv.org/abs/gr-qc/9702048} {arXiv:gr-qc/9702048} \BibitemShut
  {NoStop}%
\bibitem [{\citenamefont {Zengino{\u{g}}lu}(2008)}]{Zenginoglu:2007jw}%
  \BibitemOpen
  \bibfield  {author} {\bibinfo {author} {\bibfnamefont {A.}~\bibnamefont
  {Zengino{\u{g}}lu}},\ }\bibfield  {title} {\bibinfo {title} {{Hyperboloidal
  foliations and scri-fixing}},\ }\href
  {https://doi.org/10.1088/0264-9381/25/14/145002} {\bibfield  {journal}
  {\bibinfo  {journal} {Class. Quant. Grav.}\ }\textbf {\bibinfo {volume}
  {25}},\ \bibinfo {pages} {145002} (\bibinfo {year} {2008})},\ \Eprint
  {https://arxiv.org/abs/0712.4333} {arXiv:0712.4333 [gr-qc]} \BibitemShut
  {NoStop}%
\bibitem [{\citenamefont
  {Zengino{\u{g}}lu}(2011{\natexlab{a}})}]{Zenginoglu:2010cq}%
  \BibitemOpen
  \bibfield  {author} {\bibinfo {author} {\bibfnamefont {A.}~\bibnamefont
  {Zengino{\u{g}}lu}},\ }\bibfield  {title} {\bibinfo {title} {{Hyperboloidal
  layers for hyperbolic equations on unbounded domains}},\ }\href
  {https://doi.org/10.1016/j.jcp.2010.12.016} {\bibfield  {journal} {\bibinfo
  {journal} {J. Comput. Phys.}\ }\textbf {\bibinfo {volume} {230}},\ \bibinfo
  {pages} {2286} (\bibinfo {year} {2011}{\natexlab{a}})},\ \Eprint
  {https://arxiv.org/abs/1008.3809} {arXiv:1008.3809 [math.NA]} \BibitemShut
  {NoStop}%
\bibitem [{\citenamefont {Zengino{\u{g}}lu}\ \emph {et~al.}(2009)\citenamefont
  {Zengino{\u{g}}lu}, \citenamefont {Nunez},\ and\ \citenamefont
  {Husa}}]{Zenginoglu:2008uc}%
  \BibitemOpen
  \bibfield  {author} {\bibinfo {author} {\bibfnamefont {A.}~\bibnamefont
  {Zengino{\u{g}}lu}}, \bibinfo {author} {\bibfnamefont {D.}~\bibnamefont
  {Nunez}},\ and\ \bibinfo {author} {\bibfnamefont {S.}~\bibnamefont {Husa}},\
  }\bibfield  {title} {\bibinfo {title} {{Gravitational perturbations of
  Schwarzschild spacetime at null infinity and the hyperboloidal initial value
  problem}},\ }\href {https://doi.org/10.1088/0264-9381/26/3/035009} {\bibfield
   {journal} {\bibinfo  {journal} {Class. Quant. Grav.}\ }\textbf {\bibinfo
  {volume} {26}},\ \bibinfo {pages} {035009} (\bibinfo {year} {2009})},\
  \Eprint {https://arxiv.org/abs/0810.1929} {arXiv:0810.1929 [gr-qc]}
  \BibitemShut {NoStop}%
\bibitem [{\citenamefont {Bernuzzi}\ \emph {et~al.}(2011)\citenamefont
  {Bernuzzi}, \citenamefont {Nagar},\ and\ \citenamefont
  {Zengino{\u{g}}lu}}]{Bernuzzi:2011aj}%
  \BibitemOpen
  \bibfield  {author} {\bibinfo {author} {\bibfnamefont {S.}~\bibnamefont
  {Bernuzzi}}, \bibinfo {author} {\bibfnamefont {A.}~\bibnamefont {Nagar}},\
  and\ \bibinfo {author} {\bibfnamefont {A.}~\bibnamefont {Zengino{\u{g}}lu}},\
  }\bibfield  {title} {\bibinfo {title} {{Binary black hole coalescence in the
  large-mass-ratio limit: the hyperboloidal layer method and waveforms at null
  infinity}},\ }\href {https://doi.org/10.1103/PhysRevD.84.084026} {\bibfield
  {journal} {\bibinfo  {journal} {Phys. Rev. D}\ }\textbf {\bibinfo {volume}
  {84}},\ \bibinfo {pages} {084026} (\bibinfo {year} {2011})},\ \Eprint
  {https://arxiv.org/abs/1107.5402} {arXiv:1107.5402 [gr-qc]} \BibitemShut
  {NoStop}%
\bibitem [{\citenamefont {Zengino{\u{g}}lu}\ and\ \citenamefont
  {Khanna}(2011)}]{Zenginoglu:2011zz}%
  \BibitemOpen
  \bibfield  {author} {\bibinfo {author} {\bibfnamefont {A.}~\bibnamefont
  {Zengino{\u{g}}lu}}\ and\ \bibinfo {author} {\bibfnamefont {G.}~\bibnamefont
  {Khanna}},\ }\bibfield  {title} {\bibinfo {title} {{Null infinity waveforms
  from extreme-mass-ratio inspirals in Kerr spacetime}},\ }\href
  {https://doi.org/10.1103/PhysRevX.1.021017} {\bibfield  {journal} {\bibinfo
  {journal} {Phys. Rev. X}\ }\textbf {\bibinfo {volume} {1}},\ \bibinfo {pages}
  {021017} (\bibinfo {year} {2011})},\ \Eprint
  {https://arxiv.org/abs/1108.1816} {arXiv:1108.1816 [gr-qc]} \BibitemShut
  {NoStop}%
\bibitem [{\citenamefont {Harms}\ \emph {et~al.}(2013)\citenamefont {Harms},
  \citenamefont {Bernuzzi},\ and\ \citenamefont {Br{\"u}gmann}}]{Harms:2013ib}%
  \BibitemOpen
  \bibfield  {author} {\bibinfo {author} {\bibfnamefont {E.}~\bibnamefont
  {Harms}}, \bibinfo {author} {\bibfnamefont {S.}~\bibnamefont {Bernuzzi}},\
  and\ \bibinfo {author} {\bibfnamefont {B.}~\bibnamefont {Br{\"u}gmann}},\
  }\bibfield  {title} {\bibinfo {title} {{Numerical solution of the 2+1
  Teukolsky equation on a hyperboloidal and horizon penetrating foliation of
  Kerr and application to late-time decays}},\ }\href
  {https://doi.org/10.1088/0264-9381/30/11/115013} {\bibfield  {journal}
  {\bibinfo  {journal} {Class. Quant. Grav.}\ }\textbf {\bibinfo {volume}
  {30}},\ \bibinfo {pages} {115013} (\bibinfo {year} {2013})},\ \Eprint
  {https://arxiv.org/abs/1301.1591} {arXiv:1301.1591 [gr-qc]} \BibitemShut
  {NoStop}%
\bibitem [{\citenamefont {Harms}\ \emph {et~al.}(2014)\citenamefont {Harms},
  \citenamefont {Bernuzzi}, \citenamefont {Nagar},\ and\ \citenamefont
  {Zengino{\u{g}}lu}}]{Harms:2014dqa}%
  \BibitemOpen
  \bibfield  {author} {\bibinfo {author} {\bibfnamefont {E.}~\bibnamefont
  {Harms}}, \bibinfo {author} {\bibfnamefont {S.}~\bibnamefont {Bernuzzi}},
  \bibinfo {author} {\bibfnamefont {A.}~\bibnamefont {Nagar}},\ and\ \bibinfo
  {author} {\bibfnamefont {A.}~\bibnamefont {Zengino{\u{g}}lu}},\ }\bibfield
  {title} {\bibinfo {title} {{A new gravitational wave generation algorithm for
  particle perturbations of the Kerr spacetime}},\ }\href
  {https://doi.org/10.1088/0264-9381/31/24/245004} {\bibfield  {journal}
  {\bibinfo  {journal} {Class. Quant. Grav.}\ }\textbf {\bibinfo {volume}
  {31}},\ \bibinfo {pages} {245004} (\bibinfo {year} {2014})},\ \Eprint
  {https://arxiv.org/abs/1406.5983} {arXiv:1406.5983 [gr-qc]} \BibitemShut
  {NoStop}%
\bibitem [{\citenamefont {Panosso~Macedo}(2020)}]{PanossoMacedo:2019npm}%
  \BibitemOpen
  \bibfield  {author} {\bibinfo {author} {\bibfnamefont {R.}~\bibnamefont
  {Panosso~Macedo}},\ }\bibfield  {title} {\bibinfo {title} {{Hyperboloidal
  framework for the Kerr spacetime}},\ }\href
  {https://doi.org/10.1088/1361-6382/ab6e3e} {\bibfield  {journal} {\bibinfo
  {journal} {Class. Quant. Grav.}\ }\textbf {\bibinfo {volume} {37}},\ \bibinfo
  {pages} {065019} (\bibinfo {year} {2020})},\ \Eprint
  {https://arxiv.org/abs/1910.13452} {arXiv:1910.13452 [gr-qc]} \BibitemShut
  {NoStop}%
\bibitem [{\citenamefont {Regge}\ and\ \citenamefont
  {Wheeler}(1957)}]{Regge:1957td}%
  \BibitemOpen
  \bibfield  {author} {\bibinfo {author} {\bibfnamefont {T.}~\bibnamefont
  {Regge}}\ and\ \bibinfo {author} {\bibfnamefont {J.~A.}\ \bibnamefont
  {Wheeler}},\ }\bibfield  {title} {\bibinfo {title} {{Stability of a
  Schwarzschild singularity}},\ }\href
  {https://doi.org/10.1103/PhysRev.108.1063} {\bibfield  {journal} {\bibinfo
  {journal} {Phys. Rev.}\ }\textbf {\bibinfo {volume} {108}},\ \bibinfo {pages}
  {1063} (\bibinfo {year} {1957})}\BibitemShut {NoStop}%
\bibitem [{\citenamefont {Thomopoulos}\ \emph {et~al.}(2025)\citenamefont
  {Thomopoulos}, \citenamefont {V{\"o}lkel},\ and\ \citenamefont
  {Pfeiffer}}]{Thomopoulos:2025}%
  \BibitemOpen
  \bibfield  {author} {\bibinfo {author} {\bibfnamefont {S.}~\bibnamefont
  {Thomopoulos}}, \bibinfo {author} {\bibfnamefont {S.~H.}\ \bibnamefont
  {V{\"o}lkel}},\ and\ \bibinfo {author} {\bibfnamefont {H.~P.}\ \bibnamefont
  {Pfeiffer}},\ }\bibfield  {title} {\bibinfo {title} {{Ringdown spectroscopy
  of phenomenologically modified black holes}},\ }\href
  {https://doi.org/10.1103/xtzl-lyn6} {\bibfield  {journal} {\bibinfo
  {journal} {Phys. Rev. D}\ }\textbf {\bibinfo {volume} {112}},\ \bibinfo
  {pages} {064054} (\bibinfo {year} {2025})},\ \Eprint
  {https://arxiv.org/abs/2504.17848} {arXiv:2504.17848 [gr-qc]} \BibitemShut
  {NoStop}%
\bibitem [{\citenamefont {Berti}\ \emph {et~al.}(2007)\citenamefont {Berti},
  \citenamefont {Cardoso}, \citenamefont {Gonzalez},\ and\ \citenamefont
  {Sperhake}}]{Berti:2007dg}%
  \BibitemOpen
  \bibfield  {author} {\bibinfo {author} {\bibfnamefont {E.}~\bibnamefont
  {Berti}}, \bibinfo {author} {\bibfnamefont {V.}~\bibnamefont {Cardoso}},
  \bibinfo {author} {\bibfnamefont {J.~A.}\ \bibnamefont {Gonzalez}},\ and\
  \bibinfo {author} {\bibfnamefont {U.}~\bibnamefont {Sperhake}},\ }\bibfield
  {title} {\bibinfo {title} {{Mining information from binary black hole
  mergers: A Comparison of estimation methods for complex exponentials in
  noise}},\ }\href {https://doi.org/10.1103/PhysRevD.75.124017} {\bibfield
  {journal} {\bibinfo  {journal} {Phys. Rev. D}\ }\textbf {\bibinfo {volume}
  {75}},\ \bibinfo {pages} {124017} (\bibinfo {year} {2007})},\ \Eprint
  {https://arxiv.org/abs/gr-qc/0701086} {arXiv:gr-qc/0701086} \BibitemShut
  {NoStop}%
\bibitem [{\citenamefont {Courant}\ and\ \citenamefont
  {Hilbert}(1962)}]{courant1962methods2}%
  \BibitemOpen
  \bibfield  {author} {\bibinfo {author} {\bibfnamefont {R.}~\bibnamefont
  {Courant}}\ and\ \bibinfo {author} {\bibfnamefont {D.}~\bibnamefont
  {Hilbert}},\ }\href@noop {} {\emph {\bibinfo {title} {Methods of Mathematical
  Physics, Volume II: Partial Differential Equations}}}\ (\bibinfo  {publisher}
  {Interscience Publishers},\ \bibinfo {year} {1962})\BibitemShut {NoStop}%
\bibitem [{\citenamefont {Jackson}(1998)}]{Jackson:1998nia}%
  \BibitemOpen
  \bibfield  {author} {\bibinfo {author} {\bibfnamefont {J.~D.}\ \bibnamefont
  {Jackson}},\ }\href@noop {} {\emph {\bibinfo {title} {{Classical
  Electrodynamics}}}}\ (\bibinfo  {publisher} {Wiley},\ \bibinfo {year}
  {1998})\BibitemShut {NoStop}%
\bibitem [{\citenamefont {Leaver}(1985)}]{Leaver1985}%
  \BibitemOpen
  \bibfield  {author} {\bibinfo {author} {\bibfnamefont {E.~W.}\ \bibnamefont
  {Leaver}},\ }\bibfield  {title} {\bibinfo {title} {{An Analytic
  representation for the quasi normal modes of Kerr black holes}},\ }\href
  {https://doi.org/10.1098/rspa.1985.0119} {\bibfield  {journal} {\bibinfo
  {journal} {Proc. Roy. Soc. Lond. A}\ }\textbf {\bibinfo {volume} {402}},\
  \bibinfo {pages} {285} (\bibinfo {year} {1985})}\BibitemShut {NoStop}%
\bibitem [{\citenamefont {Tang}\ \emph {et~al.}(2026)\citenamefont {Tang},
  \citenamefont {Franchini}, \citenamefont {V{\"o}lkel},\ and\ \citenamefont
  {Berti}}]{Tang:2025qaq}%
  \BibitemOpen
  \bibfield  {author} {\bibinfo {author} {\bibfnamefont {R.}~\bibnamefont
  {Tang}}, \bibinfo {author} {\bibfnamefont {N.}~\bibnamefont {Franchini}},
  \bibinfo {author} {\bibfnamefont {S.~H.}\ \bibnamefont {V{\"o}lkel}},\ and\
  \bibinfo {author} {\bibfnamefont {E.}~\bibnamefont {Berti}},\ }\bibfield
  {title} {\bibinfo {title} {{Quasinormal modes of rotating black holes beyond
  general relativity in the WKB approximation}},\ }\href
  {https://doi.org/10.1103/dvv2-sw54} {\bibfield  {journal} {\bibinfo
  {journal} {Phys. Rev. D}\ }\textbf {\bibinfo {volume} {113}},\ \bibinfo
  {pages} {104052} (\bibinfo {year} {2026})},\ \Eprint
  {https://arxiv.org/abs/2512.17786} {arXiv:2512.17786 [gr-qc]} \BibitemShut
  {NoStop}%
\bibitem [{\citenamefont {Chandrasekhar}(1975)}]{Chandrasekhar:1975nkd}%
  \BibitemOpen
  \bibfield  {author} {\bibinfo {author} {\bibfnamefont {S.}~\bibnamefont
  {Chandrasekhar}},\ }\bibfield  {title} {\bibinfo {title} {{On the equations
  governing the perturbations of the Schwarzschild black hole}},\ }\href
  {https://doi.org/10.1098/rspa.1975.0066} {\bibfield  {journal} {\bibinfo
  {journal} {Proc. Roy. Soc. Lond. A}\ }\textbf {\bibinfo {volume} {343}},\
  \bibinfo {pages} {289} (\bibinfo {year} {1975})}\BibitemShut {NoStop}%
\bibitem [{\citenamefont {De~Simone}(2026)}]{DeSimone:2026xnz}%
  \BibitemOpen
  \bibfield  {author} {\bibinfo {author} {\bibfnamefont {C.}~\bibnamefont
  {De~Simone}},\ }\bibfield  {title} {\bibinfo {title} {{Discrete symmetries of
  modified Teukolsky equations}},\ }\href {https://doi.org/10.1103/dbzz-jhjb}
  {\bibfield  {journal} {\bibinfo  {journal} {Phys. Rev. D}\ }\textbf {\bibinfo
  {volume} {114}},\ \bibinfo {pages} {084063} (\bibinfo {year} {2026})},\
  \Eprint {https://arxiv.org/abs/2607.27053} {arXiv:2607.27053 [gr-qc]}
  \BibitemShut {NoStop}%
\bibitem [{\citenamefont {Campbell}(1971)}]{Campbell:1971rm}%
  \BibitemOpen
  \bibfield  {author} {\bibinfo {author} {\bibfnamefont {W.~B.}\ \bibnamefont
  {Campbell}},\ }\bibfield  {title} {\bibinfo {title} {{Tensor and spinor
  spherical harmonics and the spin-$s$ harmonics ${}_sY_{\ell
  m}(\theta,\phi)$}},\ }\href {https://doi.org/10.1063/1.1665802} {\bibfield
  {journal} {\bibinfo  {journal} {J. Math. Phys.}\ }\textbf {\bibinfo {volume}
  {12}},\ \bibinfo {pages} {1763} (\bibinfo {year} {1971})}\BibitemShut
  {NoStop}%
\bibitem [{\citenamefont {Zhu}\ \emph {et~al.}(2024)\citenamefont {Zhu},
  \citenamefont {Ripley}, \citenamefont {C{\'a}rdenas-Avenda{\~n}o},\ and\
  \citenamefont {Pretorius}}]{Zhu:2023mzv}%
  \BibitemOpen
  \bibfield  {author} {\bibinfo {author} {\bibfnamefont {H.}~\bibnamefont
  {Zhu}}, \bibinfo {author} {\bibfnamefont {J.~L.}\ \bibnamefont {Ripley}},
  \bibinfo {author} {\bibfnamefont {A.}~\bibnamefont
  {C{\'a}rdenas-Avenda{\~n}o}},\ and\ \bibinfo {author} {\bibfnamefont
  {F.}~\bibnamefont {Pretorius}},\ }\bibfield  {title} {\bibinfo {title}
  {{Challenges in quasinormal mode extraction: Perspectives from numerical
  solutions to the Teukolsky equation}},\ }\href
  {https://doi.org/10.1103/PhysRevD.109.044010} {\bibfield  {journal} {\bibinfo
   {journal} {Phys. Rev. D}\ }\textbf {\bibinfo {volume} {109}},\ \bibinfo
  {pages} {044010} (\bibinfo {year} {2024})},\ \Eprint
  {https://arxiv.org/abs/2309.13204} {arXiv:2309.13204 [gr-qc]} \BibitemShut
  {NoStop}%
\bibitem [{\citenamefont {Bernuzzi}\ \emph {et~al.}(2025)\citenamefont
  {Bernuzzi}, \citenamefont {Fontbut{\'e}}, \citenamefont {Albanesi},\ and\
  \citenamefont {Zengino{\u{g}}lu}}]{Bernuzzi:2025hhu}%
  \BibitemOpen
  \bibfield  {author} {\bibinfo {author} {\bibfnamefont {S.}~\bibnamefont
  {Bernuzzi}}, \bibinfo {author} {\bibfnamefont {J.}~\bibnamefont
  {Fontbut{\'e}}}, \bibinfo {author} {\bibfnamefont {S.}~\bibnamefont
  {Albanesi}},\ and\ \bibinfo {author} {\bibfnamefont {A.}~\bibnamefont
  {Zengino{\u{g}}lu}},\ }\bibfield  {title} {\bibinfo {title} {{Perturbative
  hyperboloidal extraction of gravitational waves in 3+1 numerical
  relativity}},\ }\href {https://doi.org/10.1103/g5cp-lzgw} {\bibfield
  {journal} {\bibinfo  {journal} {Phys. Rev. D}\ }\textbf {\bibinfo {volume}
  {112}},\ \bibinfo {pages} {084036} (\bibinfo {year} {2025})},\ \Eprint
  {https://arxiv.org/abs/2508.05743} {arXiv:2508.05743 [gr-qc]} \BibitemShut
  {NoStop}%
\bibitem [{\citenamefont {He}(2026)}]{He:2026mio}%
  \BibitemOpen
  \bibfield  {author} {\bibinfo {author} {\bibfnamefont {J.-h.}\ \bibnamefont
  {He}},\ }\href@noop {} {\bibinfo {title} {{Gravitational lensing of
  gravitational waves by a Kerr black hole}}} (\bibinfo {year} {2026}),\
  \Eprint {https://arxiv.org/abs/2610.39181} {arXiv:2610.39181 [gr-qc]}
  \BibitemShut {NoStop}%
\bibitem [{\citenamefont {Cownden}\ \emph {et~al.}(2026)\citenamefont
  {Cownden}, \citenamefont {Panosso~Macedo}, \citenamefont {Pantelidou},
  \citenamefont {Upton},\ and\ \citenamefont {Wardell}}]{Cownden:2026msq}%
  \BibitemOpen
  \bibfield  {author} {\bibinfo {author} {\bibfnamefont {B.}~\bibnamefont
  {Cownden}}, \bibinfo {author} {\bibfnamefont {R.}~\bibnamefont
  {Panosso~Macedo}}, \bibinfo {author} {\bibfnamefont {C.}~\bibnamefont
  {Pantelidou}}, \bibinfo {author} {\bibfnamefont {S.~D.}\ \bibnamefont
  {Upton}},\ and\ \bibinfo {author} {\bibfnamefont {B.}~\bibnamefont
  {Wardell}},\ }\href@noop {} {\bibinfo {title} {{Multi-domain spectral method
  for Kerr spacetimes: a hyperboloidal Teukolsky $m$-mode solver for self-force
  computations}}} (\bibinfo {year} {2026}),\ \Eprint
  {https://arxiv.org/abs/2611.03870} {arXiv:2611.03870 [gr-qc]} \BibitemShut
  {NoStop}%
\bibitem [{\citenamefont {Pedrotti}\ and\ \citenamefont
  {Vagnozzi}(2024)}]{Pedrotti:2024znu}%
  \BibitemOpen
  \bibfield  {author} {\bibinfo {author} {\bibfnamefont {D.}~\bibnamefont
  {Pedrotti}}\ and\ \bibinfo {author} {\bibfnamefont {S.}~\bibnamefont
  {Vagnozzi}},\ }\bibfield  {title} {\bibinfo {title} {{Quasinormal
  modes-shadow correspondence for rotating regular black holes}},\ }\href
  {https://doi.org/10.1103/PhysRevD.110.084075} {\bibfield  {journal} {\bibinfo
   {journal} {Phys. Rev. D}\ }\textbf {\bibinfo {volume} {110}},\ \bibinfo
  {pages} {084075} (\bibinfo {year} {2024})},\ \Eprint
  {https://arxiv.org/abs/2404.07589} {arXiv:2404.07589 [gr-qc]} \BibitemShut
  {NoStop}%
\bibitem [{\citenamefont {De~Simone}\ \emph
  {et~al.}(2026{\natexlab{b}})\citenamefont {De~Simone}, \citenamefont
  {V{\"o}lkel}, \citenamefont {Kokkotas}, \citenamefont {De~Falco},\ and\
  \citenamefont {Capozziello}}]{DeSimone:2026mkz}%
  \BibitemOpen
  \bibfield  {author} {\bibinfo {author} {\bibfnamefont {C.}~\bibnamefont
  {De~Simone}}, \bibinfo {author} {\bibfnamefont {S.~H.}\ \bibnamefont
  {V{\"o}lkel}}, \bibinfo {author} {\bibfnamefont {K.~D.}\ \bibnamefont
  {Kokkotas}}, \bibinfo {author} {\bibfnamefont {V.}~\bibnamefont {De~Falco}},\
  and\ \bibinfo {author} {\bibfnamefont {S.}~\bibnamefont {Capozziello}},\
  }\bibfield  {title} {\bibinfo {title} {{Confronting eikonal and post-Kerr
  methods with numerical evolution of scalar field perturbations in spacetimes
  beyond Kerr}},\ }\href {https://doi.org/10.1103/ym27-xbz2} {\bibfield
  {journal} {\bibinfo  {journal} {Phys. Rev. D}\ }\textbf {\bibinfo {volume}
  {113}},\ \bibinfo {pages} {104004} (\bibinfo {year} {2026}{\natexlab{b}})},\
  \Eprint {https://arxiv.org/abs/2601.09607} {arXiv:2601.09607 [gr-qc]}
  \BibitemShut {NoStop}%
\bibitem [{\citenamefont {Pazos-Avalos}\ and\ \citenamefont
  {Lousto}(2005)}]{Pazos-Avalos2004}%
  \BibitemOpen
  \bibfield  {author} {\bibinfo {author} {\bibfnamefont {E.}~\bibnamefont
  {Pazos-Avalos}}\ and\ \bibinfo {author} {\bibfnamefont {C.~O.}\ \bibnamefont
  {Lousto}},\ }\bibfield  {title} {\bibinfo {title} {{Numerical integration of
  the Teukolsky equation in the time domain}},\ }\href
  {https://doi.org/10.1103/PhysRevD.72.084022} {\bibfield  {journal} {\bibinfo
  {journal} {Phys. Rev. D}\ }\textbf {\bibinfo {volume} {72}},\ \bibinfo
  {pages} {084022} (\bibinfo {year} {2005})},\ \Eprint
  {https://arxiv.org/abs/gr-qc/0409065} {arXiv:gr-qc/0409065} \BibitemShut
  {NoStop}%
\bibitem [{\citenamefont {Teukolsky}(1973)}]{Teukolsky:1973ha}%
  \BibitemOpen
  \bibfield  {author} {\bibinfo {author} {\bibfnamefont {S.~A.}\ \bibnamefont
  {Teukolsky}},\ }\bibfield  {title} {\bibinfo {title} {{Perturbations of a
  rotating black hole. 1. Fundamental equations for gravitational
  electromagnetic and neutrino field perturbations}},\ }\href
  {https://doi.org/10.1086/152444} {\bibfield  {journal} {\bibinfo  {journal}
  {Astrophys. J.}\ }\textbf {\bibinfo {volume} {185}},\ \bibinfo {pages} {635}
  (\bibinfo {year} {1973})}\BibitemShut {NoStop}%
\bibitem [{\citenamefont {Zimmerman}\ and\ \citenamefont
  {Chen}(2011)}]{Zimmerman:2011dx}%
  \BibitemOpen
  \bibfield  {author} {\bibinfo {author} {\bibfnamefont {A.}~\bibnamefont
  {Zimmerman}}\ and\ \bibinfo {author} {\bibfnamefont {Y.}~\bibnamefont
  {Chen}},\ }\bibfield  {title} {\bibinfo {title} {{New Generic Ringdown
  Frequencies at the Birth of a Kerr Black Hole}},\ }\href
  {https://doi.org/10.1103/PhysRevD.84.084012} {\bibfield  {journal} {\bibinfo
  {journal} {Phys. Rev. D}\ }\textbf {\bibinfo {volume} {84}},\ \bibinfo
  {pages} {084012} (\bibinfo {year} {2011})},\ \Eprint
  {https://arxiv.org/abs/1106.0782} {arXiv:1106.0782 [gr-qc]} \BibitemShut
  {NoStop}%
\bibitem [{\citenamefont {Konoplya}\ and\ \citenamefont
  {Zhidenko}(2011)}]{Konoplya:2011qq}%
  \BibitemOpen
  \bibfield  {author} {\bibinfo {author} {\bibfnamefont {R.~A.}\ \bibnamefont
  {Konoplya}}\ and\ \bibinfo {author} {\bibfnamefont {A.}~\bibnamefont
  {Zhidenko}},\ }\bibfield  {title} {\bibinfo {title} {{Quasinormal modes of
  black holes: From astrophysics to string theory}},\ }\href
  {https://doi.org/10.1103/RevModPhys.83.793} {\bibfield  {journal} {\bibinfo
  {journal} {Rev. Mod. Phys.}\ }\textbf {\bibinfo {volume} {83}},\ \bibinfo
  {pages} {793} (\bibinfo {year} {2011})},\ \Eprint
  {https://arxiv.org/abs/1102.4014} {arXiv:1102.4014 [gr-qc]} \BibitemShut
  {NoStop}%
\bibitem [{\citenamefont {Zengino{\u{g}}lu}(2025)}]{Zenginoglu:2025sft}%
  \BibitemOpen
  \bibfield  {author} {\bibinfo {author} {\bibfnamefont {A.}~\bibnamefont
  {Zengino{\u{g}}lu}},\ }\bibfield  {title} {\bibinfo {title} {{Bridging time
  across null horizons}},\ }\href {https://doi.org/10.1007/s10714-025-03410-4}
  {\bibfield  {journal} {\bibinfo  {journal} {Gen. Rel. Grav.}\ }\textbf
  {\bibinfo {volume} {57}},\ \bibinfo {pages} {75} (\bibinfo {year} {2025})},\
  \Eprint {https://arxiv.org/abs/2502.08581} {arXiv:2502.08581 [gr-qc]}
  \BibitemShut {NoStop}%
\bibitem [{\citenamefont
  {Zengino{\u{g}}lu}(2011{\natexlab{b}})}]{Zenginoglu:2011jz}%
  \BibitemOpen
  \bibfield  {author} {\bibinfo {author} {\bibfnamefont {A.}~\bibnamefont
  {Zengino{\u{g}}lu}},\ }\bibfield  {title} {\bibinfo {title} {{A Geometric
  framework for black hole perturbations}},\ }\href
  {https://doi.org/10.1103/PhysRevD.83.127502} {\bibfield  {journal} {\bibinfo
  {journal} {Phys. Rev. D}\ }\textbf {\bibinfo {volume} {83}},\ \bibinfo
  {pages} {127502} (\bibinfo {year} {2011}{\natexlab{b}})},\ \Eprint
  {https://arxiv.org/abs/1102.2451} {arXiv:1102.2451 [gr-qc]} \BibitemShut
  {NoStop}%
\bibitem [{\citenamefont {Kubota}\ \emph {et~al.}(2026)\citenamefont {Kubota},
  \citenamefont {Manita}, \citenamefont {Motohashi},\ and\ \citenamefont
  {Watarai}}]{Kubota:2026qjh}%
  \BibitemOpen
  \bibfield  {author} {\bibinfo {author} {\bibfnamefont {K.-i.}\ \bibnamefont
  {Kubota}}, \bibinfo {author} {\bibfnamefont {Y.}~\bibnamefont {Manita}},
  \bibinfo {author} {\bibfnamefont {H.}~\bibnamefont {Motohashi}},\ and\
  \bibinfo {author} {\bibfnamefont {D.}~\bibnamefont {Watarai}},\ }\bibfield
  {title} {\bibinfo {title} {{Exact Cancellation of Horizon Modes in Kerr
  Ringdown}},\ }\href@noop {} {\bibfield  {journal} {\bibinfo  {journal} {{}}\
  } (\bibinfo {year} {2026})},\ \Eprint {https://arxiv.org/abs/2609.07326}
  {arXiv:2609.07326 [gr-qc]} \BibitemShut {NoStop}%
\bibitem [{\citenamefont {Oshita}\ \emph {et~al.}(2025)\citenamefont {Oshita},
  \citenamefont {Ma}, \citenamefont {Chen},\ and\ \citenamefont
  {Yang}}]{Oshita:2025qmn}%
  \BibitemOpen
  \bibfield  {author} {\bibinfo {author} {\bibfnamefont {N.}~\bibnamefont
  {Oshita}}, \bibinfo {author} {\bibfnamefont {S.}~\bibnamefont {Ma}}, \bibinfo
  {author} {\bibfnamefont {Y.}~\bibnamefont {Chen}},\ and\ \bibinfo {author}
  {\bibfnamefont {H.}~\bibnamefont {Yang}},\ }\bibfield  {title} {\bibinfo
  {title} {{Probing Direct Waves in Black Hole Ringdowns}},\ }\href@noop {}
  {\bibfield  {journal} {\bibinfo  {journal} {{}}\ } (\bibinfo {year}
  {2025})},\ \Eprint {https://arxiv.org/abs/2509.09165} {arXiv:2509.09165
  [gr-qc]} \BibitemShut {NoStop}%
\bibitem [{\citenamefont {Kuntz}\ and\ \citenamefont
  {Della~Rocca}(2026)}]{Kuntz:2026xep}%
  \BibitemOpen
  \bibfield  {author} {\bibinfo {author} {\bibfnamefont {A.}~\bibnamefont
  {Kuntz}}\ and\ \bibinfo {author} {\bibfnamefont {M.}~\bibnamefont
  {Della~Rocca}},\ }\bibfield  {title} {\bibinfo {title} {{Vanishing of all
  redshift modes in Schwarzschild ringdown}},\ }\href@noop {} {\bibfield
  {journal} {\bibinfo  {journal} {{}}\ } (\bibinfo {year} {2026})},\ \Eprint
  {https://arxiv.org/abs/2606.07173} {arXiv:2606.07173 [gr-qc]} \BibitemShut
  {NoStop}%
\bibitem [{\citenamefont {Della~Rocca}\ and\ \citenamefont
  {Kuntz}(2026)}]{DellaRocca:2026tvd}%
  \BibitemOpen
  \bibfield  {author} {\bibinfo {author} {\bibfnamefont {M.}~\bibnamefont
  {Della~Rocca}}\ and\ \bibinfo {author} {\bibfnamefont {A.}~\bibnamefont
  {Kuntz}},\ }\bibfield  {title} {\bibinfo {title} {{No horizon frequencies in
  linear Kerr ringdown}},\ }\href@noop {} {\  (\bibinfo {year} {2026})},\
  \Eprint {https://arxiv.org/abs/2612.02615} {arXiv:2612.02615 [gr-qc]}
  \BibitemShut {NoStop}%
\bibitem [{\citenamefont {Flanagan}\ and\ \citenamefont
  {Hughes}(1998)}]{Flanagan:1997kp}%
  \BibitemOpen
  \bibfield  {author} {\bibinfo {author} {\bibfnamefont {E.~E.}\ \bibnamefont
  {Flanagan}}\ and\ \bibinfo {author} {\bibfnamefont {S.~A.}\ \bibnamefont
  {Hughes}},\ }\bibfield  {title} {\bibinfo {title} {{Measuring gravitational
  waves from binary black hole coalescences: 2. The Waves' information and its
  extraction, with and without templates}},\ }\href
  {https://doi.org/10.1103/PhysRevD.57.4566} {\bibfield  {journal} {\bibinfo
  {journal} {Phys. Rev. D}\ }\textbf {\bibinfo {volume} {57}},\ \bibinfo
  {pages} {4566} (\bibinfo {year} {1998})},\ \Eprint
  {https://arxiv.org/abs/gr-qc/9710129} {arXiv:gr-qc/9710129} \BibitemShut
  {NoStop}%
\bibitem [{\citenamefont {Cutler}\ and\ \citenamefont
  {Vallisneri}(2007)}]{Cutler:2007mi}%
  \BibitemOpen
  \bibfield  {author} {\bibinfo {author} {\bibfnamefont {C.}~\bibnamefont
  {Cutler}}\ and\ \bibinfo {author} {\bibfnamefont {M.}~\bibnamefont
  {Vallisneri}},\ }\bibfield  {title} {\bibinfo {title} {{LISA detections of
  massive black hole inspirals: Parameter extraction errors due to inaccurate
  template waveforms}},\ }\href {https://doi.org/10.1103/PhysRevD.76.104018}
  {\bibfield  {journal} {\bibinfo  {journal} {Phys. Rev. D}\ }\textbf {\bibinfo
  {volume} {76}},\ \bibinfo {pages} {104018} (\bibinfo {year} {2007})},\
  \Eprint {https://arxiv.org/abs/0707.2982} {arXiv:0707.2982 [gr-qc]}
  \BibitemShut {NoStop}%
\bibitem [{\citenamefont {V{\"o}lkel}\ and\ \citenamefont
  {Dhani}(2025)}]{Volkel:2025jdx}%
  \BibitemOpen
  \bibfield  {author} {\bibinfo {author} {\bibfnamefont {S.~H.}\ \bibnamefont
  {V{\"o}lkel}}\ and\ \bibinfo {author} {\bibfnamefont {A.}~\bibnamefont
  {Dhani}},\ }\bibfield  {title} {\bibinfo {title} {{Quantifying systematic
  biases in black hole spectroscopy}},\ }\href
  {https://doi.org/10.1103/g6sz-dw28} {\bibfield  {journal} {\bibinfo
  {journal} {Phys. Rev. D}\ }\textbf {\bibinfo {volume} {112}},\ \bibinfo
  {pages} {084076} (\bibinfo {year} {2025})},\ \Eprint
  {https://arxiv.org/abs/2507.22122} {arXiv:2507.22122 [gr-qc]} \BibitemShut
  {NoStop}%
\bibitem [{\citenamefont {Burko}\ and\ \citenamefont
  {Khanna}(2016)}]{Burko:2016sfi}%
  \BibitemOpen
  \bibfield  {author} {\bibinfo {author} {\bibfnamefont {L.~M.}\ \bibnamefont
  {Burko}}\ and\ \bibinfo {author} {\bibfnamefont {G.}~\bibnamefont {Khanna}},\
  }\bibfield  {title} {\bibinfo {title} {{Gravitational waves from a plunge
  into a nearly extremal Kerr black hole}},\ }\href
  {https://doi.org/10.1103/PhysRevD.94.084049} {\bibfield  {journal} {\bibinfo
  {journal} {Phys. Rev. D}\ }\textbf {\bibinfo {volume} {94}},\ \bibinfo
  {pages} {084049} (\bibinfo {year} {2016})},\ \Eprint
  {https://arxiv.org/abs/1608.02244} {arXiv:1608.02244 [gr-qc]} \BibitemShut
  {NoStop}%
\bibitem [{\citenamefont {Sundararajan}\ \emph {et~al.}(2007)\citenamefont
  {Sundararajan}, \citenamefont {Khanna},\ and\ \citenamefont
  {Hughes}}]{Sundararajan:2007jg}%
  \BibitemOpen
  \bibfield  {author} {\bibinfo {author} {\bibfnamefont {P.~A.}\ \bibnamefont
  {Sundararajan}}, \bibinfo {author} {\bibfnamefont {G.}~\bibnamefont
  {Khanna}},\ and\ \bibinfo {author} {\bibfnamefont {S.~A.}\ \bibnamefont
  {Hughes}},\ }\bibfield  {title} {\bibinfo {title} {{Towards adiabatic
  waveforms for inspiral into Kerr black holes. I. A New model of the source
  for the time domain perturbation equation}},\ }\href
  {https://doi.org/10.1103/PhysRevD.76.104005} {\bibfield  {journal} {\bibinfo
  {journal} {Phys. Rev. D}\ }\textbf {\bibinfo {volume} {76}},\ \bibinfo
  {pages} {104005} (\bibinfo {year} {2007})},\ \Eprint
  {https://arxiv.org/abs/gr-qc/0703028} {arXiv:gr-qc/0703028} \BibitemShut
  {NoStop}%
\bibitem [{\citenamefont {V{\"o}lkel}\ and\ \citenamefont
  {Franchini}(2026)}]{Volkel:2026qqz}%
  \BibitemOpen
  \bibfield  {author} {\bibinfo {author} {\bibfnamefont {S.~H.}\ \bibnamefont
  {V{\"o}lkel}}\ and\ \bibinfo {author} {\bibfnamefont {N.}~\bibnamefont
  {Franchini}},\ }\bibfield  {title} {\bibinfo {title} {{Constraining
  deviations from the Teukolsky equation with GW250114}},\ }\href
  {https://doi.org/10.1103/zzzw-vpgx} {\bibfield  {journal} {\bibinfo
  {journal} {Phys. Rev. D}\ }\textbf {\bibinfo {volume} {114}},\ \bibinfo
  {pages} {104038} (\bibinfo {year} {2026})},\ \Eprint
  {https://arxiv.org/abs/2607.26561} {arXiv:2607.26561 [gr-qc]} \BibitemShut
  {NoStop}%
\bibitem [{\citenamefont {Oshita}(2024)}]{Oshita:2023cjz}%
  \BibitemOpen
  \bibfield  {author} {\bibinfo {author} {\bibfnamefont {N.}~\bibnamefont
  {Oshita}},\ }\bibfield  {title} {\bibinfo {title} {{Greybody factors
  imprinted on black hole ringdowns: An alternative to superposed quasinormal
  modes}},\ }\href {https://doi.org/10.1103/PhysRevD.109.104028} {\bibfield
  {journal} {\bibinfo  {journal} {Phys. Rev. D}\ }\textbf {\bibinfo {volume}
  {109}},\ \bibinfo {pages} {104028} (\bibinfo {year} {2024})},\ \Eprint
  {https://arxiv.org/abs/2309.05725} {arXiv:2309.05725 [gr-qc]} \BibitemShut
  {NoStop}%
\bibitem [{\citenamefont {Okabayashi}\ and\ \citenamefont
  {Oshita}(2024)}]{Okabayashi:2024qbz}%
  \BibitemOpen
  \bibfield  {author} {\bibinfo {author} {\bibfnamefont {K.}~\bibnamefont
  {Okabayashi}}\ and\ \bibinfo {author} {\bibfnamefont {N.}~\bibnamefont
  {Oshita}},\ }\bibfield  {title} {\bibinfo {title} {{Greybody factors
  imprinted on black hole ringdowns. II. Merging binary black holes}},\ }\href
  {https://doi.org/10.1103/PhysRevD.110.064086} {\bibfield  {journal} {\bibinfo
   {journal} {Phys. Rev. D}\ }\textbf {\bibinfo {volume} {110}},\ \bibinfo
  {pages} {064086} (\bibinfo {year} {2024})},\ \Eprint
  {https://arxiv.org/abs/2403.17487} {arXiv:2403.17487 [gr-qc]} \BibitemShut
  {NoStop}%
\bibitem [{\citenamefont {Konoplya}\ and\ \citenamefont
  {Zhidenko}(2024)}]{Konoplya:2024lir}%
  \BibitemOpen
  \bibfield  {author} {\bibinfo {author} {\bibfnamefont {R.~A.}\ \bibnamefont
  {Konoplya}}\ and\ \bibinfo {author} {\bibfnamefont {A.}~\bibnamefont
  {Zhidenko}},\ }\bibfield  {title} {\bibinfo {title} {{Correspondence between
  grey-body factors and quasinormal modes}},\ }\href
  {https://doi.org/10.1088/1475-7516/2024/09/068} {\bibfield  {journal}
  {\bibinfo  {journal} {JCAP}\ }\textbf {\bibinfo {volume} {2024}}\bibfield
  {number} {\bibinfo  {number} { (09)},\ \bibinfo {pages} {068}},\ }\Eprint
  {https://arxiv.org/abs/2406.11694} {arXiv:2406.11694 [gr-qc]} \BibitemShut
  {NoStop}%
\bibitem [{\citenamefont {Konoplya}\ and\ \citenamefont
  {Zhidenko}(2025)}]{Konoplya:2024vuj}%
  \BibitemOpen
  \bibfield  {author} {\bibinfo {author} {\bibfnamefont {R.~A.}\ \bibnamefont
  {Konoplya}}\ and\ \bibinfo {author} {\bibfnamefont {A.}~\bibnamefont
  {Zhidenko}},\ }\bibfield  {title} {\bibinfo {title} {{Correspondence between
  grey-body factors and quasinormal frequencies for rotating black holes}},\
  }\href {https://doi.org/10.1016/j.physletb.2025.139288} {\bibfield  {journal}
  {\bibinfo  {journal} {Phys. Lett. B}\ }\textbf {\bibinfo {volume} {861}},\
  \bibinfo {pages} {139288} (\bibinfo {year} {2025})},\ \Eprint
  {https://arxiv.org/abs/2408.11162} {arXiv:2408.11162 [gr-qc]} \BibitemShut
  {NoStop}%
\bibitem [{\citenamefont {Rosato}\ \emph {et~al.}(2026)\citenamefont {Rosato},
  \citenamefont {Crescimbeni}, \citenamefont {Yi}, \citenamefont {Berti},\ and\
  \citenamefont {Pani}}]{Rosato:2026apq}%
  \BibitemOpen
  \bibfield  {author} {\bibinfo {author} {\bibfnamefont {R.~F.}\ \bibnamefont
  {Rosato}}, \bibinfo {author} {\bibfnamefont {F.}~\bibnamefont {Crescimbeni}},
  \bibinfo {author} {\bibfnamefont {S.}~\bibnamefont {Yi}}, \bibinfo {author}
  {\bibfnamefont {E.}~\bibnamefont {Berti}},\ and\ \bibinfo {author}
  {\bibfnamefont {P.}~\bibnamefont {Pani}},\ }\bibfield  {title} {\bibinfo
  {title} {{Novel Ringdown Tests of General Relativity with Black Hole Graybody
  Factors}},\ }\href {https://doi.org/10.1103/37g5-r3k8} {\bibfield  {journal}
  {\bibinfo  {journal} {Phys. Rev. Lett.}\ }\textbf {\bibinfo {volume} {137}},\
  \bibinfo {pages} {121402} (\bibinfo {year} {2026})},\ \Eprint
  {https://arxiv.org/abs/2604.11895} {arXiv:2604.11895 [gr-qc]} \BibitemShut
  {NoStop}%
\bibitem [{\citenamefont {Rosato}\ \emph {et~al.}(2024)\citenamefont {Rosato},
  \citenamefont {Destounis},\ and\ \citenamefont {Pani}}]{Rosato:2024arw}%
  \BibitemOpen
  \bibfield  {author} {\bibinfo {author} {\bibfnamefont {R.~F.}\ \bibnamefont
  {Rosato}}, \bibinfo {author} {\bibfnamefont {K.}~\bibnamefont {Destounis}},\
  and\ \bibinfo {author} {\bibfnamefont {P.}~\bibnamefont {Pani}},\ }\bibfield
  {title} {\bibinfo {title} {{Ringdown stability: Graybody factors as stable
  gravitational-wave observables}},\ }\href
  {https://doi.org/10.1103/PhysRevD.110.L121501} {\bibfield  {journal}
  {\bibinfo  {journal} {Phys. Rev. D}\ }\textbf {\bibinfo {volume} {110}},\
  \bibinfo {pages} {L121501} (\bibinfo {year} {2024})},\ \Eprint
  {https://arxiv.org/abs/2406.01692} {arXiv:2406.01692 [gr-qc]} \BibitemShut
  {NoStop}%
\bibitem [{\citenamefont {Oshita}\ \emph {et~al.}(2024)\citenamefont {Oshita},
  \citenamefont {Takahashi},\ and\ \citenamefont {Mukohyama}}]{Oshita:2024fzf}%
  \BibitemOpen
  \bibfield  {author} {\bibinfo {author} {\bibfnamefont {N.}~\bibnamefont
  {Oshita}}, \bibinfo {author} {\bibfnamefont {K.}~\bibnamefont {Takahashi}},\
  and\ \bibinfo {author} {\bibfnamefont {S.}~\bibnamefont {Mukohyama}},\
  }\bibfield  {title} {\bibinfo {title} {{Stability and instability of the
  black hole greybody factors and ringdowns against a small-bump correction}},\
  }\href {https://doi.org/10.1103/PhysRevD.110.084070} {\bibfield  {journal}
  {\bibinfo  {journal} {Phys. Rev. D}\ }\textbf {\bibinfo {volume} {110}},\
  \bibinfo {pages} {084070} (\bibinfo {year} {2024})},\ \Eprint
  {https://arxiv.org/abs/2406.04525} {arXiv:2406.04525 [gr-qc]} \BibitemShut
  {NoStop}%
\bibitem [{\citenamefont {Oshita}\ and\ \citenamefont
  {Cardoso}(2025)}]{Oshita:2024wgt}%
  \BibitemOpen
  \bibfield  {author} {\bibinfo {author} {\bibfnamefont {N.}~\bibnamefont
  {Oshita}}\ and\ \bibinfo {author} {\bibfnamefont {V.}~\bibnamefont
  {Cardoso}},\ }\bibfield  {title} {\bibinfo {title} {{Reconstruction of
  ringdown with excitation factors}},\ }\href
  {https://doi.org/10.1103/PhysRevD.111.104043} {\bibfield  {journal} {\bibinfo
   {journal} {Phys. Rev. D}\ }\textbf {\bibinfo {volume} {111}},\ \bibinfo
  {pages} {104043} (\bibinfo {year} {2025})},\ \Eprint
  {https://arxiv.org/abs/2407.02563} {arXiv:2407.02563 [gr-qc]} \BibitemShut
  {NoStop}%
\bibitem [{\citenamefont {V{\"o}lkel}\ \emph {et~al.}(2019)\citenamefont
  {V{\"o}lkel}, \citenamefont {Konoplya},\ and\ \citenamefont
  {Kokkotas}}]{Volkel:2019ahb}%
  \BibitemOpen
  \bibfield  {author} {\bibinfo {author} {\bibfnamefont {S.~H.}\ \bibnamefont
  {V{\"o}lkel}}, \bibinfo {author} {\bibfnamefont {R.}~\bibnamefont
  {Konoplya}},\ and\ \bibinfo {author} {\bibfnamefont {K.~D.}\ \bibnamefont
  {Kokkotas}},\ }\bibfield  {title} {\bibinfo {title} {{Inverse problem for
  Hawking radiation}},\ }\href {https://doi.org/10.1103/PhysRevD.99.104025}
  {\bibfield  {journal} {\bibinfo  {journal} {Phys. Rev. D}\ }\textbf {\bibinfo
  {volume} {99}},\ \bibinfo {pages} {104025} (\bibinfo {year} {2019})},\
  \Eprint {https://arxiv.org/abs/1902.07611} {arXiv:1902.07611 [gr-qc]}
  \BibitemShut {NoStop}%
\bibitem [{\citenamefont {Zerilli}(1970)}]{Zerilli:1970wzz}%
  \BibitemOpen
  \bibfield  {author} {\bibinfo {author} {\bibfnamefont {F.~J.}\ \bibnamefont
  {Zerilli}},\ }\bibfield  {title} {\bibinfo {title} {{Gravitational field of a
  particle falling in a {Schwarzschild} geometry analyzed in tensor
  harmonics}},\ }\href {https://doi.org/10.1103/PhysRevD.2.2141} {\bibfield
  {journal} {\bibinfo  {journal} {Phys. Rev. D}\ }\textbf {\bibinfo {volume}
  {2}},\ \bibinfo {pages} {2141} (\bibinfo {year} {1970})}\BibitemShut
  {NoStop}%
\bibitem [{\citenamefont {Bardeen}\ and\ \citenamefont
  {Press}(1973)}]{Bardeen:1973xb}%
  \BibitemOpen
  \bibfield  {author} {\bibinfo {author} {\bibfnamefont {J.~M.}\ \bibnamefont
  {Bardeen}}\ and\ \bibinfo {author} {\bibfnamefont {W.~H.}\ \bibnamefont
  {Press}},\ }\bibfield  {title} {\bibinfo {title} {{Radiation fields in the
  {Schwarzschild} background}},\ }\href {https://doi.org/10.1063/1.1666175}
  {\bibfield  {journal} {\bibinfo  {journal} {J. Math. Phys.}\ }\textbf
  {\bibinfo {volume} {14}},\ \bibinfo {pages} {7} (\bibinfo {year}
  {1973})}\BibitemShut {NoStop}%
\end{thebibliography}%

\appendix

\section{From Zerilli to Bardeen-Press}
\label{AppendixA}

In this appendix, we connect the near-horizon field obtained in the curvature formalism of the Teukolsky equation with the metric approach underlying the perturbation theory of spherically symmetric BHs. Applying the procedure of Sec.~\ref{subsec:instability_tortoise} to the Zerilli~\cite{Zerilli:1970wzz} (or Regge-Wheeler) equation
\begin{equation}
        \frac{d^2\Psi_Z}{dr_*^2}+(\omega^2-V_Z(r))\,\Psi_Z=0
\end{equation}
gives $\tilde\omega=0$, since the potential approaches zero near the horizon, and thus the field behaves as $\Psi_Z(t,r_*)\sim \rm{const}$ if we assume regularity of the field at the horizon.

For $a=0$ and $s=-2$, the Teukolsky equation reduces to the Bardeen-Press equation~\cite{Bardeen:1973xb}
    \begin{equation}\label{BPequation}
        \frac{d^2\bar\psi}{dr_*^2}+(\omega^2-V_{BP}(r,\omega))\,\bar\psi=0\,,
    \end{equation}
whose potential
    \begin{align}
        V_{BP}(r,\omega)&=\frac{2M+2(r-2M)(1+(\ell-1)(\ell+2)/2)}{r^3}\nonumber\\&+\frac{4i\omega (r-3M)}{r^2}
    \end{align}
does not approach zero for $r\to 2M$. Applying the same procedure, we obtain
    \begin{equation}
        \tilde\omega=-\frac{i}{2M}\,.
    \end{equation}

Since Eq.~\eqref{BPequation} is the $a=0$, $s=-2$ limit of Eq.~\eqref{Teukolsky_tort}, the Frobenius analysis of Sec.~\ref{subsec:instability_Frobenius} applies, and the two near-horizon solutions are
    \begin{equation}
        \bar\psi_{\rm in}\simeq \Delta\, e^{-i\omega r_*},\qquad
        \bar\psi_{\rm out}\simeq \Delta^{-1} e^{i\omega r_*}\,,
    \end{equation}
with $\Delta\,\propto \, e^{r_*/(2M)}$. At $\omega=\tilde\omega$ both reduce to a constant, i.e., the two exponents coincide, and $\bar\psi\sim e^{-t/(2M)}$. The Zerilli solutions instead behave as $\Psi_Z\simeq e^{\mp i\omega r_*}$ and coincide only at $\omega=0$. The transformation of Ref.~\cite{Chandrasekhar:1975nkd} involves only $r_*$-derivatives and coefficients rational in $r$, so it preserves the exponential factor and, for generic $\omega$, maps
    \begin{equation}
        e^{-i\omega r_*}\to \Delta\,e^{-i\omega r_*}\,,\qquad
        e^{i\omega r_*}\to \Delta^{-1}e^{i\omega r_*}\,.
    \end{equation}
Since the two solutions acquire opposite powers of $\Delta$, the frequency at which they coincide changes: at $\omega=-i/(2M)$, the Zerilli solutions $\Psi_Z\,\propto\,\Delta^{\mp1}$ remain distinct.

The near-horizon frequency is therefore a property of the field variable, shifted by the spin weight of the curvature perturbation, i.e., by the term $-s$ in Eq.~\eqref{rho2}. In the deformed case, a near-horizon shift of the potential splits the double root around $\omega=0$ in the Regge--Wheeler toy model of Sec.~\ref{Sec: II}, which is unstable for any $h>0$ (see Eq.~\eqref{inst_toy}); and around $m\Omega_H+is\kappa$ in the Teukolsky equation, which leads to the threshold~\eqref{omega_threshold}. 

Finally, the most direct connection between the rotating and non-rotating cases is provided by massless scalar perturbations ($s=0$). In this case, the field $Y$ in Eq.~\eqref{YR_map} reduces for $a\to0$ to the Regge-Wheeler variable with $s=0$, and the near-horizon frequency is the same in both descriptions. Moreover, the $s=0$ Teukolsky equation is the Klein-Gordon equation $\Box\Phi=0$, which can be derived from an action principle. For real $\alpha^{(k)}$, the deformation enters this action as an additional potential term, so that a conserved energy analogous to Eq.~\eqref{energy_integral} can be defined for $a=0$. Its near-horizon potential contribution is negative and constant in $r_*$ for $\alpha^{(k)}>0$, so the energy is not positive definite, consistently with the vanishing threshold~\eqref{omega_threshold} for $s=0$ and with Fig.~\ref{fig:slope_instability}.

\section{Convergence of the Prony estimates}
\label{AppendixB}

In order to extract the growth rate from the waveforms, we apply the Prony method in a time window $[t_i,t_f]$ where the instability is present. This allows to estimate the real and imaginary part of the unstable mode as well as its amplitude and phase. Note, however, that those estimates are sensitive to the starting and ending time of the fit. In particular, we find that longer time evolutions lead to better extractions for the imaginary part of Eq.~\eqref{omega_unstable}, while it is not very sensitive to the choice of $t_i$.

\begin{figure}[!t]
\includegraphics[width=\linewidth]{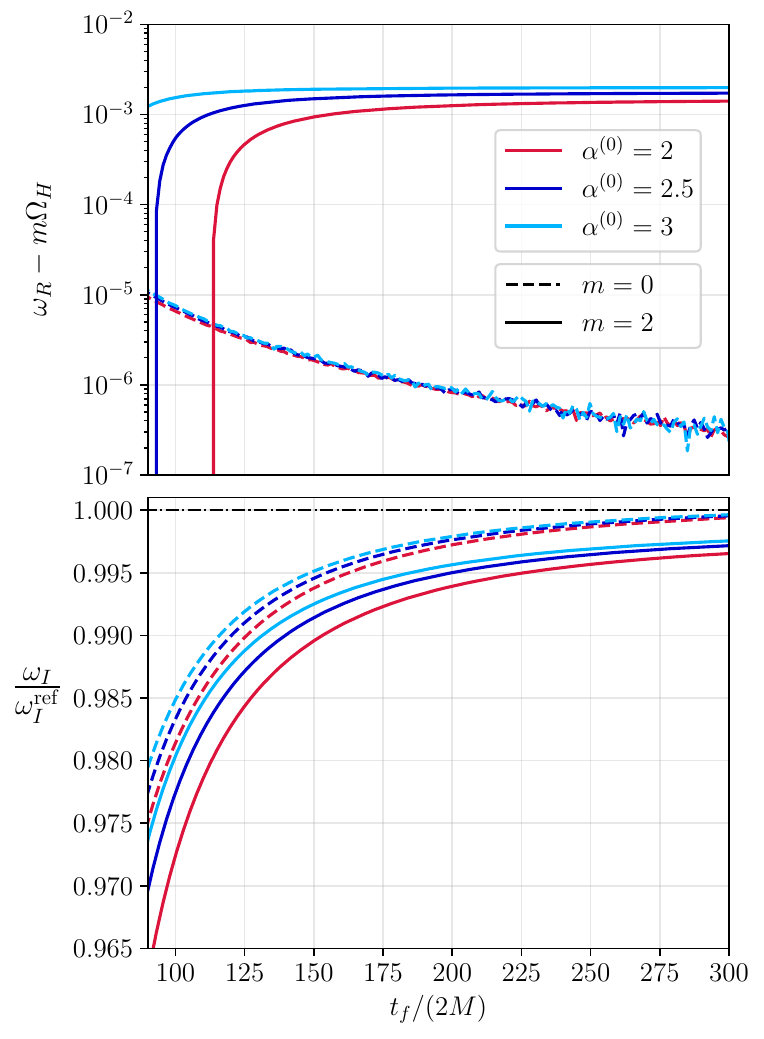}
\centering
\caption{Convergence of the Prony estimates for $\omega_R$ and $\omega_I$ as a function of the fit end time $t_f/(2M)$, for three values of $\alpha^{(0)}$ and $a=0.35,\,M=0.5,\,k=0,\,\ell=2,\,m=0,2$ and waveforms extracted at $r_*/(2M)=30$. The reference $\omega_I^{\rm{ref}}$ is Eq.~\eqref{local_rate} through order $\mathcal{O}(1/t)$, evaluated at $t=t_f$. For both the real and imaginary part, the convergence is faster in the case $m=0$.}
\label{fig:Prony_convergence}
\end{figure}

This effect can be quantified by fixing the starting time $t_i/(2M)\approx50$, close to where the peak lies in the unperturbed Kerr case, and changing the ending time $t_f$ over a wide range of values. The results of this procedure are shown in Fig.~\ref{fig:Prony_convergence} for multiple values of $\alpha^{(0)}$ and $m$ over the range $t_f/(2M)\in[125,300]$.

The top panel clearly shows that $\omega_R$ agrees very well with the Prony extraction already at $t_f/(2M)=125$, especially for $m=0$ where the profile is steadily decreasing. In contrast, for $m=2$ (the same also for $m=1$) it appears that there is a small constant offset. This effect is mainly due to the Lax-Wendroff method employed in the finite-domain evolutions. 

The bottom panel suggests that the Prony estimates converge toward the correct values, with similar profiles for the three values of deformation parameter. The amplitude at $t_i$ also approaches a constant value at late time consistently with the fact that the signal is growing almost exponentially and $\omega_I$ approaches a constant.

\raggedbottom
\makeatletter
\@booleantrue\raggedcolumn@sw
\makeatother
\section{Field evolution}
\label{AppendixC}

\begin{figure*}[t]
  \centering
  \includegraphics[width=0.44\textwidth]{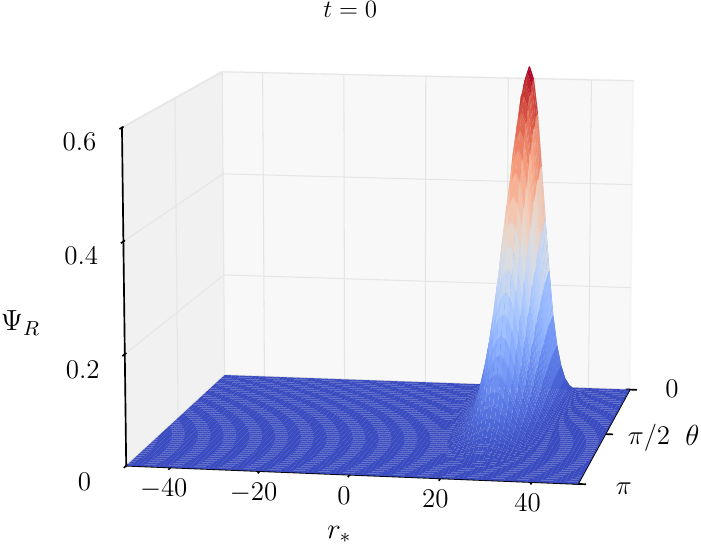}\hfill
  \includegraphics[width=0.44\textwidth]{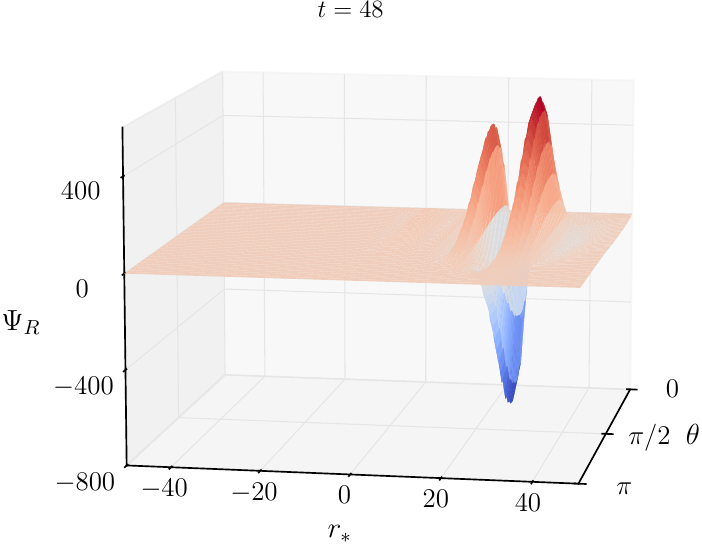}\\[1ex]
  \includegraphics[width=0.44\textwidth]{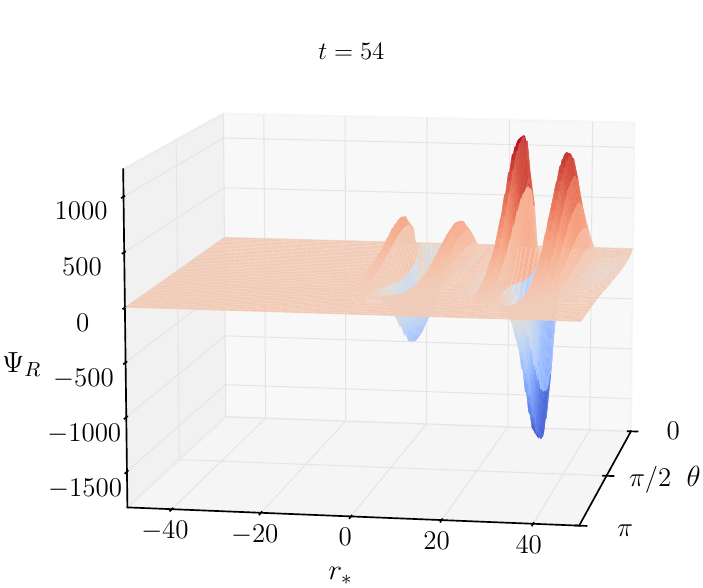}\hfill
  \includegraphics[width=0.44\textwidth]{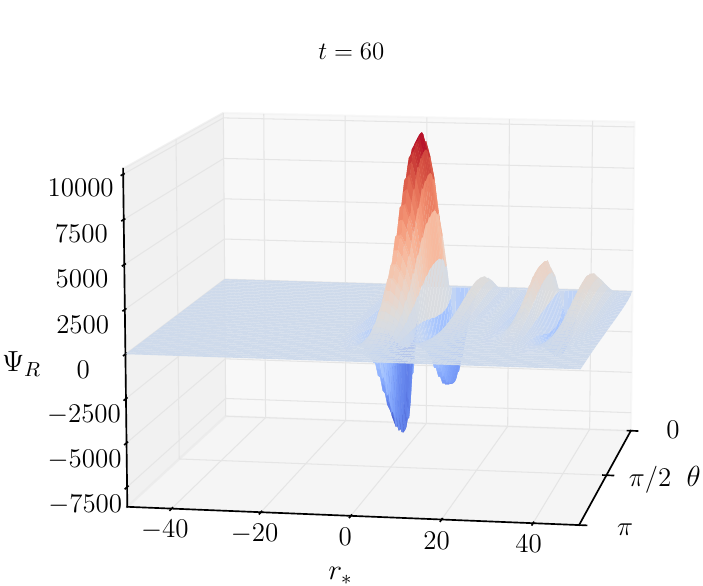}
  \caption{Snapshots of the unrescaled field $\Psi_R=\operatorname{Re}\Psi$
  for $a=0.25$, $\ell=m=2$ and $\alpha^{(0)}=2$, in units $2M=1$. Left to
  right, top to bottom: the initial ingoing Gaussian centered at
  $r_*^0=25$ ($t=0$), the reflected signal ($t=48$), the growing signal
  becoming visible near $r_*=0$ ($t=54$), and its subsequent dominance
  ($t=60$). The radial weights suppress the signal toward the horizon and
  enhance it at large radius (see Appendix~\ref{AppendixC}).}
  \label{fig:snapshots}
\end{figure*}

Figure~\ref{fig:snapshots} shows the real part of the field at four stages of an illustrative evolution. The initial ingoing Gaussian is centered at $r_*^0=25$, farther from the potential peak than the survey center $r_*^0=12$ in Sec.~\ref{subsec:finite-domain}. The larger separation leaves the incident packet well outside the scattering region in the first panel. The growing signal becomes visible near $r_*=0$ at $t\simeq54$ and spreads in both directions. 

This is an important diagnostic to distinguish between near-horizon and large distance deformations of the Teukolsky potential. Indeed, for $k<3$ all the simulations are similar to Fig.~\ref{fig:snapshots}. The instabilities for $k=3$ and $k=4$, instead, are centered at large positive values of $r_*$, suggesting that they are triggered by a different mechanism. 

At the branch point, the ingoing radial solution $Y$ approaches a constant toward the horizon. Equation~\eqref{YR_map} then gives $|\Psi|\propto\Delta$ there for $s=-2$, suppressing the signal in the snapshots. At large radius, the outgoing field carries an $r^3$ factor~\cite{Krivan:1997hc,Pazos-Avalos2004}, which the rescaling $U=\Psi/r^3$ in Sec.~\ref{subsec:hyperboloidal-layer} removes.
    
\end{document}